\documentclass[aps,prx,reprint,superscriptaddress,nofootinbib,floatfix,raggedbottom]{revtex4-2}

\usepackage[T1]{fontenc}
\usepackage{lmodern}
\usepackage{amsmath,amssymb,amsfonts,mathtools,bm}
\usepackage{amsthm}
\usepackage{graphicx}
\usepackage{placeins}
\usepackage{xcolor}
\usepackage{microtype}
\usepackage{xurl}
\usepackage{hyperref}
\usepackage[nameinlink,capitalize]{cleveref}
\hypersetup{
  colorlinks=true,
  linkcolor=blue!45!black,
  citecolor=blue!45!black,
  urlcolor=blue!45!black,
  pdftitle={Quantum Memory and Classicality during Inflation},
  pdfauthor={Kazuki Ikeda and Yaron Oz},
  pdfcreator={},
  pdfproducer={},
  pdfsubject={Quantum information and the classicalization of inflationary perturbations},
  pdfkeywords={inflation; Mukhanov--Sasaki modes; Gaussian channels; entanglement breaking; stochastic inflation}
}

\ifdefined\pdfinfoomitdate\pdfinfoomitdate=1\fi
\ifdefined\pdfsuppressptexinfo\pdfsuppressptexinfo=15\fi
\graphicspath{{figures/}}

\newcommand{\R}{\bm R}
\newcommand{\Id}{\mathbb I}
\newcommand{\id}{\operatorname{id}}
\newcommand{\Tr}{\operatorname{Tr}}
\newcommand{\diag}{\operatorname{diag}}
\newcommand{\order}{\mathcal O}
\newcommand{\dd}{\mathrm d}
\newcommand{\e}{\mathrm e}
\newcommand{\ii}{\mathrm i}
\newcommand{\transpose}{\mathsf T}
\newcommand{\pure}{\mathrm{pure}}
\newcommand{\sgn}{\operatorname{sgn}}

\newtheorem{theorem}{Theorem}
\newtheorem{proposition}{Proposition}

\begin{document}

\title{
Quantum Memory and Classicality during Inflation}

\author{Kazuki Ikeda}
\affiliation{Department of Physics, University of Massachusetts Boston, Boston, Massachusetts 02125, USA}
\affiliation{Center for Nuclear Theory, Department of Physics and Astronomy, Stony Brook University, Stony Brook, New York 11794, USA}

\author{Yaron Oz}
\affiliation{School of Physics and Astronomy, Tel-Aviv University, Tel-Aviv 69978, Israel}

\begin{abstract}
We compare the evolution of inflationary states, entanglement preservation by their reduced dynamics, and the accuracy of stochastic descriptions using Gaussian quantum channels. In constant-turn de Sitter space, convergence to the coupled Bunch--Davies covariance coexists with persistent dependence of the channel on the preparation time, detectable by a fixed thermal input. The same mode mixing produces an exact asymptotic modulation law for the envelope of a localized curvature feature. Its relative amplitude is independent of the bare entropy mass, and we quantify its physical range of applicability. During a finite turn, the entropy mode retains entanglement with an isolated reference through an entanglement-breaking interval of the curvature channel. Subsequent recovery of curvature--reference entanglement establishes failure of completely positive divisibility. The continuously evolved curvature state loses purity throughout this recovery. The final joint output retains substantially more entanglement with the reference than either mode alone. In quantum stochastic inflation, a scalar approximation attains a prescribed accuracy before entanglement breaking in some regimes. In other regimes, explicit Gaussian probes show that the prescribed tolerance is not satisfied uniformly over the observation interval beginning at entanglement breaking.
\end{abstract}

\maketitle

\section{Introduction}
\label{sec:intro}

The emergence of classical inflationary perturbations is assessed through squeezing, decoherence, quantum discord, and stochastic descriptions \cite{Mukhanov:1981xt,Mukhanov:1992tj,Albrecht:1993hk,Polarski:1995jg,Kiefer:1998qe,Kiefer:1998jk,Martin:2023criteria}. These criteria constrain different aspects of the evolving system, raising the question of whether they select the same regime. We show that covariance convergence, entanglement breaking, and accuracy of a scalar stochastic description obey different dynamical conditions.

We describe a gauge-invariant curvature mode $S$ by the reduced map $\Phi$ obtained by evolving it with an entropy mode in an independently prepared Gaussian state and tracing out that mode. At quadratic order, the coupled Mukhanov--Sasaki equations yield a Gaussian channel. The channel is entanglement breaking (EB) if
\begin{equation}
 (\Phi\otimes\id_R)(\rho_{SR})\quad\text{is separable}
 \label{eq:eb_definition}
\end{equation}
for every isolated reference $R$ and every joint input $\rho_{SR}$. Such a channel admits a measure-and-prepare realization \cite{Holevo:2008eb}, so its dependence on the input passes through a classical measurement record.

We study constant-turn de Sitter space, a finite-turn background, and quantum stochastic inflation to compare properties of the reduced dynamics with those of the evolving state. The constant-turn model relates preparation-time dependence to the modulation of a localized curvature feature. The finite-turn model tests whether entanglement with a reference can recover after an EB interval, and the stochastic model permits a quantitative comparison between approximation error and entanglement breaking.

Isocurvature perturbations can decohere the curvature mode \cite{Prokopec:2007decoherence}. We track both the channel response and the correlations between the curvature mode and an isolated reference. In our finite-turn example, curvature--reference entanglement recovers while the continuously evolved curvature state loses purity, reversing the purity trend associated with cosmological recoherence \cite{Colas:2022hlq,Kranas:2025recoherence}. This recovery establishes failure of completely positive (CP) divisibility. Studies of discord and decoherence assess quantum correlations in inflationary states \cite{Martin:2015qta,Martin:2021znx,Martin:2023criteria}. Our comparison also requires criteria for the reduced evolution and quantitative error bounds for scalar field distributions. For turns and localized features, effective-theory restrictions on the interaction \cite{Achucarro:2010heavy,Cannone:2014unitarity,Adshead:2014bounds} must be combined with finite-time error estimates and the available scale range when applying the asymptotic modulation law.

Section~\ref{sec:operational} constructs the channel, and Sec.~\ref{sec:uv} derives ultraviolet memory and feature modulation. Sections~\ref{sec:finite_turn} and~\ref{sec:qsi} examine entanglement recovery and scalar stochastic accuracy, respectively. Section~\ref{sec:discussion} discusses the implications, with proofs and numerical methods in the appendices.

\section{Mukhanov--Sasaki curvature modes as Gaussian channels}
\label{sec:operational}

\subsection{Curvature and entropy modes}

In a two-field inflationary background, the adiabatic perturbation follows the background field trajectory and the entropy perturbation is orthogonal to it. For one real standing-wave sector, their canonical fields $v_{\zeta,k}$ and $v_{s,k}$ and conjugate momenta $\pi_{\zeta,k}$ and $\pi_{s,k}$ form two bosonic modes, denoted by $S$ and $E$. We place the fields in a periodic comoving box of volume $V_c=L^3$. For $\bm k=2\pi\bm n/L$, $\bm n\in\mathbb Z^3\setminus\{\bm0\}$, and $k=|\bm k|$, the normalized cosine mode is
\begin{equation}
 f_{\bm k}(\bm x)=\sqrt{\frac{2}{V_c}}\cos(\bm k\cdot\bm x).
 \label{eq:box_mode}
\end{equation}
The sine sector obeys the same equations. The complex $(\bm k,-\bm k)$ sector contains both real sectors.

We use dimensionless canonical quadratures
\begin{equation}
 \begin{aligned}
 (q_\zeta,p_\zeta)&=(\sqrt{k}\,v_{\zeta,k},\pi_{\zeta,k}/\sqrt{k}),\\
 (q_s,p_s)&=(\sqrt{k}\,v_{s,k},\pi_{s,k}/\sqrt{k}),\\
 \R&=(q_\zeta,p_\zeta,q_s,p_s)^\transpose,\\
 [R_j,R_\ell]&=\ii(\Omega_4)_{j\ell},
 \end{aligned}
 \label{eq:R_vector}
\end{equation}
with
\begin{equation}
 \begin{aligned}
 \Omega&=\begin{pmatrix}0&1\\-1&0\end{pmatrix},
 \qquad \Omega_4=\Omega\oplus\Omega,\\
 \R_S&=(q_\zeta,p_\zeta)^\transpose,\qquad
 \R_E=(q_s,p_s)^\transpose.
 \end{aligned}
 \label{eq:one_mode_symplectic_form}
\end{equation}
The selected sector has a four-dimensional phase space. At quadratic order the joint curvature--entropy system evolves unitarily, and $E$ serves as the environment of the reduced curvature mode. Gaussian channels also describe communication between localized probes in expanding spacetimes~\cite{Lapponi:2025communication}.

For states with finite second moments, define the mean and covariance by
\[
 \bm d=\langle\R\rangle,\qquad
 \sigma_{ij}=\frac12\langle\{\Delta R_i,\Delta R_j\}\rangle,
 \qquad \Delta\R=\R-\bm d.
\]
In the $S\oplus E$ decomposition,
\[
 \sigma=\begin{pmatrix}\sigma_S&C_{SE}\\C_{SE}^\transpose&\sigma_E\end{pmatrix}.
\]
We write $\|\cdot\|$ for the Euclidean vector norm and its induced matrix operator norm, and $\|\cdot\|_F$ for the Frobenius norm. Canonical transformations within $S$ or $E$ preserve the EB property. Transformations mixing the two sectors change the subsystem on which the channel acts.

\subsection{Coupled dynamics and curvature response}
\label{sec:ms_to_channel}

Let $a(\eta)$ be the scale factor, with a prime denoting conformal-time differentiation and a dot denoting cosmic-time differentiation. We use $\mathcal H=a'/a$, $H=\dot a/a$, and $\epsilon=-\dot H/H^2$. The gauge-invariant curvature perturbation $\zeta_k$ is related to its Mukhanov--Sasaki variable by
\begin{equation}
 v_{\zeta,k}=z\zeta_k,
 \qquad z=a\sqrt{2\epsilon}\,M_{\rm Pl},
 \label{eq:ms_variable}
\end{equation}
where $M_{\rm Pl}$ is the reduced Planck mass. For a single field, one real sector has the quadratic action
\begin{equation}
 S_\zeta^{(2)}=\frac12\int\!\dd\eta\,
 \left[(v_{\zeta,k}')^2-
 \left(k^2-\frac{z''}{z}\right)v_{\zeta,k}^2\right],
 \label{eq:single_ms_action}
\end{equation}
and obeys
\begin{equation}
 v_{\zeta,k}''+\left(k^2-\frac{z''}{z}\right)v_{\zeta,k}=0.
 \label{eq:standard_ms_equation}
\end{equation}
The associated complex positive-frequency mode function satisfies the Bunch--Davies condition
\begin{equation}
 v_{\zeta,k}(\eta)\longrightarrow
 \frac{\e^{-\ii k\eta}}{\sqrt{2k}}
 \qquad (-k\eta\longrightarrow\infty).
 \label{eq:bd_condition}
\end{equation}
In the dimensionless quadratures of \cref{eq:R_vector}, the leading ultraviolet vacuum covariance is $\Id_2/2$.

For two fields, $v_{s,k}=aQ_{s,k}$, where $Q_{s,k}$ is the gauge-invariant entropy perturbation. We suppress $k$ below, denote the background turn rate by $\omega_{\rm turn}$, and set $\varrho=2\omega_{\rm turn}$. On the constant-$\epsilon$ backgrounds used here, $z'/z=\mathcal H$, and the coupled action is \cite{Mukhanov:1992tj,Colas:2022hlq}
\begin{align}
 S_2=\frac12\int\!\dd\eta\,\big[&
 (v_\zeta'-\mathcal H v_\zeta+a\varrho v_s)^2
 +(v_s'-\mathcal H v_s)^2
 \nonumber\\
 &-k^2v_\zeta^2-(k^2+a^2M_s^2)v_s^2\big].
 \label{eq:coupled_ms_action}
\end{align}
Here $M_s$ is the superhorizon entropy mass. The canonical momenta are
\begin{equation}
 \begin{aligned}
 \pi_\zeta&=v_\zeta'-\mathcal H v_\zeta+a\varrho v_s,\\
 \pi_s&=v_s'-\mathcal H v_s,
 \end{aligned}
 \label{eq:ms_canonical_momenta}
\end{equation}
and the Hamiltonian is
\begin{align}
 H_2={}&\frac12(\pi_\zeta^2+\pi_s^2)
 +\mathcal H(v_\zeta\pi_\zeta+v_s\pi_s)-a\varrho v_s\pi_\zeta
 \nonumber\\
 &+\frac12k^2v_\zeta^2+\frac12(k^2+a^2M_s^2)v_s^2.
 \label{eq:coupled_ms_hamiltonian}
\end{align}
Coordinate--momentum products are symmetrically ordered. In dimensionful variables,
\begin{equation}
 \R_k=(v_{\zeta,k},\pi_{\zeta,k},v_{s,k},\pi_{s,k})^\transpose,
 \label{eq:ms_quadrature_vector}
\end{equation}
the quadratic form $H_2=\R_k^\transpose\mathsf H_k\R_k/2$ has a real symmetric matrix $\mathsf H_k$, and Hamilton's equations read
\begin{equation}
 \R_k'(\eta)=\Omega_4\mathsf H_k(\eta)\R_k(\eta).
 \label{eq:ms_first_order_system}
\end{equation}
The associated fundamental solution is symplectic. We also use the number of e-folds, $N-N_*=\ln(a/a_*)$, with $a_*=a(N_*)$. If preparation occurs at $N_\Lambda$, its conformal time is $\eta_\Lambda=\eta(N_\Lambda)$. After the rescaling in \cref{eq:R_vector}, propagation to $N>N_\Lambda$ takes the form
\begin{equation}
 \R(N)=\mathsf S_{N,N_\Lambda}\R(N_\Lambda),
 \qquad
 \mathsf S_{N,N_\Lambda}=\begin{pmatrix}A&B\\C&D\end{pmatrix},
 \label{eq:symplectic_blocks}
\end{equation}
where the blocks are real $2\times2$ matrices and $\mathsf S\Omega_4\mathsf S^\transpose=\Omega_4$.

An impulsive source in the generator of evolution in $N$ produces a curvature displacement,
\[
 \begin{aligned}
 \delta H_{\rm imp}
 &=\delta(N-N_\Lambda)\bm J^\transpose\Omega\R_S,\\
 \R_S(N_\Lambda^+)-\R_S(N_\Lambda^-)&=\bm J.
 \end{aligned}
\]
Its propagated effect defines the retarded response
\begin{align}
 X(N,N_\Lambda)
 &\equiv
 \left.\frac{\partial\langle\R_S(N)\rangle}
 {\partial\bm J^\transpose}\right|_{\bm J=0}
 \nonumber\\
 &=-\ii\langle[\R_S(N),\R_S^\transpose(N_\Lambda)]\rangle
 \Omega^{-1}=A.
 \label{eq:response_identity}
\end{align}
The commutator is independent of the input state.

For $\varrho=0$, eliminating $\pi_\zeta$ gives
\begin{equation}
 v_{\zeta,k}''+
 \left[k^2-(\mathcal H'+\mathcal H^2)\right]v_{\zeta,k}=0.
 \label{eq:ms_single_field_check}
\end{equation}
At constant $\epsilon$, $z''/z=\mathcal H'+\mathcal H^2$. With $a\propto(-\eta)^{-\alpha}$ and $\alpha=(1-\epsilon)^{-1}$, this is $\alpha(\alpha+1)/\eta^2$. The calculation for constant turn uses the leading de Sitter value $2/\eta^2$.

\subsection{Environment preparation and channel criteria}

We define the channel by fixing the entropy state independently of the variable curvature input. Let $\rho^{\rm ref}_{SE}(N)$ denote a continuously evolved Gaussian curvature--entropy state, used to set the entropy preparation
\[
 \rho_E^{\rm marg}(N_\Lambda)
 =\Tr_S\rho^{\rm ref}_{SE}(N_\Lambda).
\]
Its covariance is $\sigma_E^{\rm marg}$. We also write $\rho_S^{\rm ref}(N)=\Tr_E\rho_{SE}^{\rm ref}(N)$ for the curvature marginal. The joint state follows the coupled Bunch--Davies evolution in Sec.~\ref{sec:uv} and begins with a vacuum covariance at the finite initial conformal time $\eta_i$, with $x_i=-k\eta_i$, in Sec.~\ref{sec:finite_turn}. The reference system $R$ used to test entanglement is an additional, isolated system.

Let $U_{N,N_\Lambda}$ implement the symplectic evolution. We use the entropy marginal above or a pure one-mode Gaussian vacuum $|0_E\rangle$ to prepare
\begin{align}
 \Phi^{\rm marg}_{N,N_\Lambda}(\rho_S)
 &=\Tr_E\!\left[U_{N,N_\Lambda}
 (\rho_S\otimes\rho_E^{\rm marg})U_{N,N_\Lambda}^\dagger\right],
 \label{eq:replacement_channel}\\
 \Phi^{\pure}_{N,N_\Lambda}(\rho_S)
 &=\Tr_E\!\left[U_{N,N_\Lambda}
 (\rho_S\otimes|0_E\rangle\langle0_E|)U_{N,N_\Lambda}^\dagger\right].
 \label{eq:pure_channel}
\end{align}
Both channels use a product of an arbitrary curvature input and the prescribed entropy state. A joint preparation with cross covariance $C_{SE}$ would add
\begin{equation}
 A C_{SE}B^\transpose+B C_{SE}^\transpose A^\transpose
 \label{eq:initial_cross_covariance}
\end{equation}
to the curvature output covariance. Such correlations can be retained explicitly in the joint evolution or described with a process tensor \cite{Pollock:2018operational,Pollock:2018process,Milz:2019cp}.

For a centered Gaussian entropy state with covariance $\sigma_E$, define the curvature Weyl characteristic function
\begin{equation}
 \chi_\rho(\bm\xi)=\Tr[\rho\,\e^{\ii\bm\xi^\transpose\R_S}],
 \qquad \bm\xi\in\mathbb R^2.
 \label{eq:channel_characteristic_definition}
\end{equation}
The Heisenberg relation $\R_S^{\rm out}=A\R_S^{\rm in}+B\R_E^{\rm in}$ gives
\begin{equation}
 \chi_{\Phi(\rho)}(\bm\xi)
 =\chi_\rho(A^\transpose\bm\xi)
 \exp\!\left[-\frac12\bm\xi^\transpose B\sigma_EB^\transpose\bm\xi\right].
 \label{eq:ms_channel_characteristic}
\end{equation}
This specifies the map on every curvature density operator, including non-Gaussian inputs \cite{Weedbrook:2011fla}. For inputs with finite second moments, write $\bm d=(\bm d_S^\transpose,\bm d_E^\transpose)^\transpose$. The curvature mean and covariance transform as
\begin{equation}
 \bm d_S\longmapsto X\bm d_S,\qquad
 \sigma_S\longmapsto X\sigma_SX^\transpose+Y,
 \label{eq:gaussian_channel}
\end{equation}
where
\begin{equation}
 X=A,\qquad Y=B\sigma_EB^\transpose.
 \label{eq:ms_channel_dictionary}
\end{equation}
The first matrix propagates the curvature input, and the second is the covariance of the noise contributed by the entropy preparation. For $\bm d_E\ne0$, the output mean also contains $B\bm d_E$.

The symplectic identity $A\Omega A^\transpose+B\Omega B^\transpose=\Omega$ and the entropy uncertainty relation imply
\begin{equation}
 Y+\frac{\ii}{2}(\Omega-X\Omega X^\transpose)
 =B\left(\sigma_E+\frac{\ii}{2}\Omega\right)B^\transpose\succeq0,
 \label{eq:ms_channel_cp_factorization}
\end{equation}
where $\succeq0$ denotes positive semidefiniteness. This proves complete positivity. Trace preservation follows from the unitary dilation and partial trace. For $B=0$, the curvature channel is unitary with $Y=0$.

In the convention $\sigma_{\rm vac}=\Id_2/2$, define
\begin{equation}
 \tau=\det X,\qquad y=\sqrt{\det Y}.
 \label{eq:invariants}
\end{equation}
Positive $\tau$ preserves phase-space orientation, and negative $\tau$ describes a phase-conjugating response. For real $X$ and symmetric $Y\succeq0$, the one-mode complete-positivity and entanglement-breaking conditions are, respectively,
\begin{equation}
 y\geq\frac{|1-\tau|}{2},\qquad
 y\geq\frac{1+|\tau|}{2}.
 \label{eq:cp_eb_scalar}
\end{equation}
The following proposition is a consequence of the one-mode classification \cite{Caruso:2006am,Holevo:2008eb}.
\begin{proposition}
\label{thm:phase_conjugating_eb}
A physical one-mode Gaussian channel with $\tau\leq0$ is entanglement breaking.
\end{proposition}
\begin{proof}
For $\tau\leq0$, $|1-\tau|=1+|\tau|$, so the two bounds in \cref{eq:cp_eb_scalar} coincide.
\end{proof}
The measure-and-prepare representation takes the form
\begin{equation}
 \Phi(\rho)=\int\Tr[\rho M(\dd\lambda)]\,\rho_\lambda,
 \label{eq:measure_prepare}
\end{equation}
where $M$ is a positive operator-valued measure (POVM) with $\int M(\dd\lambda)=\Id_S$ and $\rho_\lambda$ are output states. Appendix~\ref{app:gaussian} constructs a Gaussian realization from $X$ and $Y$.

For the one-mode environment used here, symplecticity gives $\det B=1-\det A$, hence
\begin{equation}
 y=\nu_E|1-\tau|,\qquad
 \nu_E=\sqrt{\det\sigma_E}\geq\frac12.
 \label{eq:dilation_identity}
\end{equation}
For a pure Gaussian state of the entropy mode, $\nu_E=1/2$, so the noise invariant $y$ saturates the complete-positivity bound and
\begin{equation}
 \Phi^{\pure}\text{ is EB}
 \quad\Longleftrightarrow\quad\tau\leq0.
 \label{eq:pure_eb}
\end{equation}
A mixed entropy state can extend the EB region into $\tau>0$.

We impose the input-energy constraint using a positive quadratic Hamiltonian $H_S=\R_S^\transpose h_S\R_S/2$, with $h_S$ real symmetric and positive definite. Its symplectic frequency is
\begin{equation}
 \omega_S=\sqrt{\det h_S}.
 \label{eq:hamiltonian_frequency}
\end{equation}
Allowed inputs satisfy $\Tr(H_S\rho_S)-\omega_S/2\leq\mathcal E$. Prepare a two-mode squeezed vacuum (TMSV) $\rho_{\rm TMSV}(n)$ of the curvature mode and an isolated reference system, with $n=\mathcal E/\omega_S$, in local symplectic coordinates that put $H_S$ in isotropic oscillator form. For this test, express the channel matrices in the same canonical coordinates. The curvature marginal then has excitation energy $n\omega_S$. For the two-mode Gaussian output, the logarithmic negativity is
\begin{equation}
 E_{\mathcal N}=\max\{0,-\ln(2\widetilde\nu_-)\},
 \label{eq:logarithmic_negativity}
\end{equation}
where $\widetilde\nu_-$ is the smallest symplectic eigenvalue after partial transposition of the reference mode. For every physical one-mode Gaussian channel and every fixed $0<n<\infty$,
\begin{equation}
 \begin{gathered}
 \Phi\text{ is EB}\quad
 \Longleftrightarrow\quad
 E_{\mathcal N}\!\left((\Phi\otimes\id_R)[\rho_{\rm TMSV}(n)]\right)=0.
 \end{gathered}
 \label{eq:finite_energy_eb_equivalence}
\end{equation}
For this Gaussian output state with one system mode and one reference mode, positivity under partial transposition is equivalent to separability \cite{Simon:2000ppt}. Equation~\eqref{eq:finite_energy_eb_equivalence} follows from the one-sided Gaussian-channel separability criterion \cite{HoelscherObermaier:2010separability} and the Gaussian EB condition \cite{Holevo:2008eb}. Appendix~\ref{app:gaussian} gives a Schur-complement proof. Finite $n>0$ suffices for the exact test. The detectable negativity approaches zero near the EB boundary and as $n\to0$.

\section{Covariance and channel response in the ultraviolet limit}
\label{sec:uv}

\subsection{Mukhanov--Sasaki dynamics with persistent coupling}
\label{sec:constant_turn_ms}

Let $x=-k\eta$ be the dimensionless time variable and $x_0=-k\eta_0$ its value at the initial conformal time $\eta_0$. We vary $x_0$ at fixed $x$ in a model whose curvature--entropy coupling persists into the ultraviolet. A constant nonzero dimensionless turn coupling $r=\varrho/H=2\omega_{\rm turn}/H$ produces mixing of order $1/x$, which accumulates logarithmically with $x_0$.

In the leading de Sitter approximation on a constant-$\epsilon$ slow-roll background, $x\gg1$ corresponds to the ultraviolet (UV) regime, well inside the horizon. In the dimensionless quadratures of \cref{eq:R_vector}, the Hamiltonian system \cref{eq:ms_first_order_system} becomes
\begin{equation}
 \begin{aligned}
 \frac{\dd\R}{\dd x}&=\mathsf G(x)\R,\\[-0.2ex]
 \mathsf G(x)&=
 \left(
 \begin{smallmatrix}
 -x^{-1}&-1&r x^{-1}&0\\
 1&x^{-1}&0&0\\
 0&0&-x^{-1}&-1\\
 0&-r x^{-1}&1+(M_s^2/H^2)x^{-2}&x^{-1}
 \end{smallmatrix}
 \right).
 \end{aligned}
 \label{eq:ms_generator}
\end{equation}
The coefficient $m_{\rm bare}^2$ is the entropy mass squared in the quadratic action with explicit derivative coupling, and $M_s^2=m_{\rm bare}^2+4\omega_{\rm turn}^2$ is the superhorizon mass squared. Its relation to the covariant mass conventions is derived in Appendix~\ref{app:covariant_action}. In the second-order equations below, the derivative couplings scale as $x^{-1}$, and the mass and gravitational terms scale as $x^{-2}$.
 Eliminating the momenta gives
\begin{align}
 \frac{\dd^2q_\zeta}{\dd x^2}+\left(1-\frac{2}{x^2}\right)q_\zeta
 &=\frac{r}{x}\frac{\dd q_s}{\dd x}-\frac{2r}{x^2}q_s,
 \nonumber\\
 \frac{\dd^2q_s}{\dd x^2}
 +\left[1+\frac{m_{\rm bare}^2/H^2-2}{x^2}\right]q_s
 &=-\frac{r}{x}\frac{\dd q_\zeta}{\dd x}-\frac{r}{x^2}q_\zeta.
 \label{eq:coupled_ms_second_order}
\end{align}
Setting $r=0$ recovers the leading de Sitter Mukhanov--Sasaki equation.  Slow-roll corrections of order $\epsilon$ modify these coefficients and the frequency governing the accumulated ultraviolet phase, as derived in Appendix~\ref{app:uv}. The calculation for a finite turn retains the constant-$\epsilon$ factors throughout.

At fixed $x$, abbreviate $\tau(x;x_0)$ as $\tau(x_0)$. Removing the rapid free rotations and averaging their phase leaves the resonant beam-splitter generator
\begin{equation}
 \mathsf K_{\rm BS}=\begin{pmatrix}0&\Id_2\\-\Id_2&0\end{pmatrix}.
 \label{eq:beam_splitter_generator}
\end{equation}
Its coefficient is $r/(2x)$, as shown in \cref{eq:resonant_average}, so, for an arbitrary $x_*>0$ fixing the phase origin, the accumulated mixing angle is
\[
 \Theta(x_0;x_*)=\frac r2\ln\frac{x_0}{x_*}.
\]
The response determinant has the form
\begin{equation}
 \tau(x_0)=a_0+a_c\cos(r\ln x_0)+a_s\sin(r\ln x_0)
 +\order(x_0^{-1}).
 \label{eq:tau_cycle}
\end{equation}
The coefficients $a_0,a_c,a_s$ depend on $x$ and the background parameters and are independent of $x_0$. For nonzero $(a_c,a_s)$, the leading response determinant is a nonconstant periodic function of $\ln x_0$.

The accumulated rotation
\begin{equation}
 \mathsf U_{\rm BS}(x_0)=\exp[\Theta(x_0;x_*)\mathsf K_{\rm BS}]
 \label{eq:beam_splitter_rotation_main}
\end{equation}
leaves the isotropic ultraviolet vacuum covariance unchanged,
\begin{equation}
 \mathsf U_{\rm BS}^{-1}(x_0)\frac{\Id_4}{2}
 \mathsf U_{\rm BS}^{-\transpose}(x_0)=\frac{\Id_4}{2}.
 \label{eq:vacuum_invariance}
\end{equation}
A generic curvature input is rotated between the two sectors. The invariance of the ultraviolet vacuum under this rotation allows the evolved covariance to converge. The accumulated mixing angle produces the leading periodic dependence of the response determinant on $\ln x_0$.

The curvature and entropy variables are selected by the background trajectory. Local rotations of either mode preserve $(\tau,y)$. A basis that follows their accumulated mixing gives a convergent transformed response, as described in Appendix~\ref{app:uv}. The response in \cref{eq:tau_cycle} uses the original curvature and entropy variables. A localized change in the adiabatic mass probes the same coupled propagator through the quadratic interaction introduced in Sec.~\ref{sec:uv_observable}.

The ultraviolet cutoff $\Lambda_{\rm EFT}$ of the inflationary effective field theory (EFT) imposes $Hx_0\lesssim\Lambda_{\rm EFT}$ in the de Sitter approximation. The effective theory thus restricts the range of scales accessible to the ultraviolet analysis.

\begin{figure*}[!t]
 \centering
 \includegraphics[width=\textwidth]{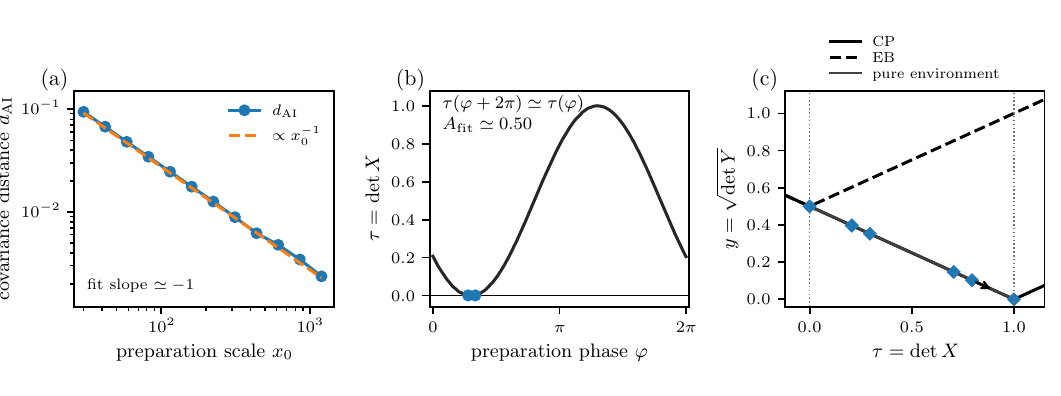}
 \caption{Covariance and channel response for constant turn at $x=10$, with $r=2$, $m_{\rm bare}/H=0.3$, and $\sigma_{\rm in}(x_0)=\Id_4/2$. (a) The affine-invariant distance to a numerical approximation of the limiting covariance decreases approximately as $x_0^{-1}$. (b) The response determinant $\tau$ is approximately periodic in $\varphi=r\ln(x_0/x_{\rm ref})\pmod{2\pi}$, where $x_{\rm ref}$ fixes the phase origin. The fitted amplitude is $A_{\rm fit}\simeq0.5$. Circles mark sign-changing zeros, and shading marks the narrow interval with $\tau<0$. (c) The channel $\Phi^{\pure}$, with a pure one-mode entropy environment, in the plane of invariants $(\tau,y)$. Diamonds mark successive preparation phases along the direction of the arrow. Solid and dashed curves are the CP and EB boundaries. Dotted lines mark $\tau=0,1$. The channel lies on the CP boundary. Initial values and the covariance used for comparison are specified in Appendix~\ref{app:uv_numerics}.}
 \label{fig:state_process}
\end{figure*}

\subsection{Asymptotic bounds}
\label{sec:uv_bounds}
For constant turn, the correction to the periodic response is of order $x_0^{-1}$. Covariance convergence also depends on how rapidly the initial covariance approaches that of the ultraviolet vacuum. Appendix~\ref{app:uv} proves the following result and extends it to couplings that approach a nonzero ultraviolet limit.

\begin{theorem}
\label{thm:uv_state_channel}
For the generator \eqref{eq:ms_generator}, fix $r\neq0$, finite $m_{\rm bare}/H$, and $x>0$. Let the initial covariance of the joint system satisfy
\begin{equation}
 \left\|\sigma_{\rm in}(x_0)-\frac{\Id_4}{2}\right\|
 \leq\epsilon_{\rm in}(x_0),
 \qquad \epsilon_{\rm in}(x_0)\longrightarrow0.
 \label{eq:initialization_tail}
\end{equation}
Let $\sigma_{\rm BD}(x)$ denote the covariance of the coupled Bunch--Davies state. Then $\sigma(x;x_0)=\mathsf S(x,x_0)\sigma_{\rm in}(x_0)\mathsf S(x,x_0)^\transpose$ obeys
\begin{equation}
 \|\sigma(x;x_0)-\sigma_{\rm BD}(x)\|
 \leq C_\sigma[x_0^{-1}+\epsilon_{\rm in}(x_0)].
 \label{eq:uv_constant_state}
\end{equation}
The response determinant has the asymptotic form \eqref{eq:tau_cycle}. For a fixed one-mode Gaussian entropy environment and $T=2\pi/|r|$,
\begin{equation}
 \begin{aligned}
 &|\tau(x;x_0\e^T)-\tau(x;x_0)|\\[-0.3ex]
 &\quad+|y(x;x_0\e^T)-y(x;x_0)|\leq C/x_0.
 \end{aligned}
 \label{eq:uv_constant_period}
\end{equation}
The estimates hold uniformly in $x_0$ for sufficiently large $x_0$. The noise bound holds for all ranks of $X$ and $Y$.
\end{theorem}
For the exact Bunch--Davies trajectory, propagation from any initial time satisfies the identity
\begin{equation}
 \mathsf S(x,x_0)\sigma_{\rm BD}(x_0)\mathsf S(x,x_0)^\transpose
 =\sigma_{\rm BD}(x).
 \label{eq:exact_bd_surface_consistency}
\end{equation}
The bound \eqref{eq:uv_constant_state} quantifies the covariance error at the chosen observation time for states initialized at finite $x_0$.

To establish that the asymptotic response determinant is nonconstant, let $F(x)$ denote the fundamental matrix after removal of the free and beam-splitter rotations, normalized by $F(x)\to\Id_4$ as $x\to\infty$, and set $d(x)=\|F(x)-\Id_4\|$.  The asymptotic curvature response block $A_x(\phi)$, defined in \cref{eq:asymptotic_phase_family}, obeys
\begin{equation}
 \det A_x(0)-\det A_x(\pi/2)\geq1-2d(x)>0
 \label{eq:nontrivial_orbit_main}
\end{equation}
whenever $d(x)<1/2$.  Since $F(x)\to\Id_4$, this condition holds for sufficiently large $x$. For such a fixed $x$, two sequences of initial times give different limiting response determinants and the same limiting Bunch--Davies covariance. Appendix~\ref{app:uv} proves \cref{eq:nontrivial_orbit_main}.

For $\Phi^{\rm marg}$, the entropy preparation is $\sigma_E^{\rm marg}(x_0)=[\sigma_{\rm BD}(x_0)]_{EE}$. It varies with $x_0$ and remains independent of the curvature input. With $\nu_E^{\rm marg}=\sqrt{\det\sigma_E^{\rm marg}}$, its noise invariant is
\begin{equation}
 y^{\rm marg}(x;x_0)
 =\nu_E^{\rm marg}(x_0)|1-\tau(x;x_0)|.
 \label{eq:marginal_environment_invariant}
\end{equation}
For constant turn, the ultraviolet covariance estimate and purity of the joint Bunch--Davies state give $\nu_E^{\rm marg}(x_0)-1/2=\order(x_0^{-2})$. Equations~\eqref{eq:marginal_environment_invariant} and~\eqref{eq:uv_constant_period} imply that the changes in $\tau$ and $y^{\rm marg}$ over one logarithmic period are $\order(x_0^{-1})$. Appendix~\ref{app:uv} gives the general estimate \eqref{eq:uv_marginal_environment_main}.

\begin{samepage}
\subsection{A finite-energy test of ultraviolet memory}
\label{sec:uv_memory}

We test the dependence on preparation time with a fixed Gaussian input. Choose an observation time with $d(x)<1/2$, set the phase origin to $x_*=x$, and prepare the entropy mode in its vacuum. Let $A$ and $B$ be the upper blocks of $F(x)$. Appendix~\ref{app:uv_memory} constructs two explicit sequences of preparation times for which the channel matrices approach
\begin{equation}
 \begin{aligned}
 (X_0,Y_0)&=(A,BB^\transpose/2),\\
 (X_{\pi/2},Y_{\pi/2})&=(B,AA^\transpose/2).
 \end{aligned}
 \label{eq:uv_limiting_channels}
\end{equation}
\end{samepage}
The sequences fix the rapid free phase as well as the accumulated mixing angle, so these limits use the original canonical quadratures.

Use the same zero-mean thermal curvature state with covariance $(n+1/2)\Id_2$ for both preparations. Its excitation energy is $nk$ with respect to $H_S=k(q_\zeta^2+p_\zeta^2)/2$, with $0<n<\infty$. The limiting output states $\rho_0$ and $\rho_{\pi/2}$ have covariances
\begin{equation}
 \begin{aligned}
 \sigma_0&=\sigma_{{\rm BD},S}+nAA^\transpose,\\
 \sigma_{\pi/2}&=\sigma_{{\rm BD},S}+nBB^\transpose,\\
 \sigma_0-\sigma_{\pi/2}&\succeq n[1-2d(x)]\Id_2>0,
 \end{aligned}
 \label{eq:uv_thermal_covariance_gap}
\end{equation}
where $\sigma_{{\rm BD},S}=(AA^\transpose+BB^\transpose)/2$ is the curvature block of the limiting vacuum covariance.

The outcomes of measuring $q_\zeta$ follow centered normal distributions with variances $v_0=(\sigma_0)_{11}>v_1=(\sigma_{\pi/2})_{11}$. Writing $\kappa=v_0/v_1>1$, their total variation distance is
\begin{equation}
 \begin{aligned}
 D_{\rm hom}(\kappa)=
 \operatorname{erf}\!\sqrt{\frac{\kappa\ln\kappa}{2(\kappa-1)}}-\operatorname{erf}\!\sqrt{\frac{\ln\kappa}{2(\kappa-1)}}>0,
 \end{aligned}
 \label{eq:uv_homodyne_distance}
\end{equation}
where $\operatorname{erf}$ is the error function. For the trace norm $\|\cdot\|_1$, this gives
$\|\rho_0-\rho_{\pi/2}\|_1/2\geq D_{\rm hom}(\kappa)$ and an attainable discrimination probability $[1+D_{\rm hom}(\kappa)]/2$ for equally likely preparations. For $n=1$ and $d(x)\leq1/4$, the analytic bound in Appendix~\ref{app:uv_memory} gives $\kappa\geq11/7$ and hence $D_{\rm hom}(\kappa)\geq D_{\rm hom}(11/7)\simeq0.11$.

For $r=2$, $m_{\rm bare}/H=0.3$, $x=10$, and $n=1$, the $j=1,2$ members of the sequences in \cref{eq:uv_phase_locked_sequences} give $D_{\rm hom}\simeq0.26$. Increasing $j$ from 1 to 2 reduces the operator-norm difference between the two joint output covariances for vacuum inputs by more than an order of magnitude. The preparation times and output covariances are tabulated with the numerical data.

The fixed excitation bound $nk$ is expressed in conformal-time units. At preparation, the corresponding free-oscillator excitation energy measured in proper time is $nHx_0$. Within the effective theory, the preparation times are restricted to finite members of the sequences satisfying $Hx_0<\Lambda_{\rm EFT}$.

\subsection{Numerical results}

Figure~\ref{fig:state_process} compares the convergence of the covariance with the periodic variation of the response for the parameters in its caption. Each initial state is evolved to a common observation time. For positive-definite covariances we use the affine-invariant distance
\begin{equation}
 d_{\rm AI}(\sigma_1,\sigma_2)
 =\left\|\log\!\left(\sigma_1^{-1/2}\sigma_2\sigma_1^{-1/2}\right)\right\|_{F}.
 \label{eq:affine_invariant_distance}
\end{equation}
The ranges of $x_0$ and the fitting procedure are given in Appendix~\ref{app:uv_numerics}.

\subsection{Response to a localized curvature feature}
\label{sec:uv_observable}

We connect the curvature response to the power spectrum through a localized quadratic interaction at \mbox{conformal} time $\eta_{\rm feat}$,
\begin{equation}
 \delta H_{\rm feat}=\frac{\lambda}{2}\,\delta(\eta-\eta_{\rm feat})\,v_{\zeta,k}^{2}.
 \label{eq:sharp_feature}
\end{equation}

The interaction perturbs the curvature mass in the quadratic Mukhanov--Sasaki action. We assume a duration $\Delta\eta\ll k^{-1}$, an unchanged turn rate and entropy mass, and a perturbation weak enough that its effect on the background evolution can be neglected. We apply this impulsive interaction to the full coupled Bunch--Davies covariance, including the cross covariance between curvature and entropy modes. The feature scale is
\begin{equation}
 x_{\rm feat}=k|\eta_{\rm feat}|,
\end{equation}
which plays the role of the initial value $x_0$ in the preceding subsections. Varying the wavenumber $k$ at fixed $\eta_{\rm feat}$ changes $x_{\rm feat}$. We denote the observation scale by $x_{\rm late}$ and first evaluate the modulation at fixed $x_{\rm late}$. When all modes are evaluated at a common late conformal time $\eta_{\rm late}$, $x_{\rm late}=k|\eta_{\rm late}|$ varies with $k$. Equation~\eqref{eq:sech_finite_scale_bound} controls the correction to the relative modulation amplitude for modes well inside the horizon at the feature time and sufficiently far outside it at observation.

In the dimensionless variables of \cref{eq:R_vector}, the interaction generates the symplectic transformation
\begin{equation}
 \begin{gathered}
 \R_{\rm after}=K_{\rm feat}\R_{\rm before},\\
 K_{\rm feat}=\Id_4-g\,\bm e_p\bm e_q^\transpose,
 \qquad g=\frac{\lambda}{k},
 \end{gathered}
 \label{eq:feature_kick}
\end{equation}
where $\bm e_q=(1,0,0,0)^\transpose$ and $\bm e_p=(0,1,0,0)^\transpose$. The subscripts indicate chronological order, since $x=-k\eta$ decreases with time. We hold $g$ fixed to isolate the modulation generated by mixing. For fixed $\lambda$ at the common feature time, the factor $g=\lambda/k$ supplies additional scale dependence.

Write $\mathsf S\equiv\mathsf S(x_{\rm late},x_{\rm feat})$ and $\sigma_{\rm feat}\equiv\sigma_{\rm BD}(x_{\rm feat})$, and define the two-component response vectors $\bm\alpha,\bm\beta$ by
\begin{equation}
 \bm e_q^\transpose\mathsf S
 =\bigl(\bm\alpha^\transpose,\bm\beta^\transpose\bigr),
 \qquad \bm\alpha=(\alpha_q,\alpha_p)^\transpose.
\end{equation}
The unperturbed late variance is
\begin{equation}
 V_\zeta\equiv\operatorname{Var}\!\left[q_\zeta(x_{\rm late})\right]
 =\bm e_q^\transpose\mathsf S\sigma_{\rm feat}\mathsf S^\transpose\bm e_q.
\end{equation}
The interaction changes the covariance by
\begin{equation}
 \delta\sigma(x_{\rm late})=\mathsf S\bigl[K_{\rm feat}\sigma_{\rm feat}K_{\rm feat}^\transpose-\sigma_{\rm feat}\bigr]\mathsf S^\transpose,
\end{equation}
and the curvature variance changes by
\begin{equation}
 \boxed{\delta V_\zeta=-2g\,\alpha_p b_{\rm feat}+g^2\alpha_p^2V_{\rm feat},}
 \label{eq:feature_exact}
\end{equation}
where
\begin{equation}
 \begin{aligned}
 b_{\rm feat}&=\bm e_q^\transpose\mathsf S\sigma_{\rm feat}\bm e_q,\\
 V_{\rm feat}&=\bm e_q^\transpose\sigma_{\rm feat}\bm e_q.
 \end{aligned}
\end{equation}
\Cref{eq:feature_exact} is exact for the quadratic impulsive interaction. Let $P_\zeta$ denote the curvature power spectrum. At the chosen observation time, $q_\zeta=\sqrt{k}\,z\zeta_k$, so the common conversion factor cancels in its fractional change, $\delta P_\zeta/P_\zeta=\delta V_\zeta/V_\zeta$.

\emph{Ultraviolet form of the response.} For $\bm\alpha\neq0$, write $\bm\alpha=\|\bm\alpha\|(\cos\vartheta,\sin\vartheta)^\transpose$. The coefficients of \cref{eq:feature_exact} satisfy
\begin{equation}
 \begin{aligned}
 b_{\rm feat}&=\tfrac12\alpha_q+\bm e_q^\transpose\mathsf S\,\delta\sigma_{\rm feat}\bm e_q,\\
 V_{\rm feat}&=\tfrac12+\bm e_q^\transpose\delta\sigma_{\rm feat}\bm e_q,
 \end{aligned}
\end{equation}
where $\delta\sigma_{\rm feat}=\sigma_{\rm feat}-\Id_4/2$.  By \cref{eq:bd_tail_rate_proof}, $\|\delta\sigma_{\rm feat}\|=\order(x_{\rm feat}^{-1})$.  The unperturbed late variance is likewise $V_\zeta=\tfrac12(\|\bm\alpha\|^2+\|\bm\beta\|^2)$ up to a relative correction of order $x_{\rm feat}^{-1}$.  Substituting into \cref{eq:feature_exact} gives
\begin{align}
 \begin{aligned}
 \frac{\delta P_\zeta}{P_\zeta}
 &=f(x_{\rm feat})\bigl[-g\sin2\vartheta+g^2\sin^2\vartheta\bigr]+\order\!\left(\frac{|g|+g^2}{x_{\rm feat}}\right),\\
 f&\equiv\frac{\|\bm\alpha\|^2}{\|\bm\alpha\|^2+\|\bm\beta\|^2}.
 \end{aligned}
 \label{eq:feature_signal}
\end{align}
In the leading ultraviolet approximation, $f\in[0,1]$ is the fraction of the final curvature variance contributed by the curvature quadratures at the feature time. The phase varies rapidly with $x_{\rm feat}$ and receives a logarithmic correction. At leading order as $x_{\rm feat}\to\infty$, the term linear in $g$ has envelope $|g|f$. Appendix~\ref{app:sech} gives the uniform error bound and specifies the phase at zeros of the curvature response.

The logarithmic dependence of $f$ follows from \cref{eq:dressed_convergence}.  After the free rotations are removed, the beam-splitter rotation by $\Theta(x_{\rm feat})=(r/2)\ln(x_{\rm feat}/x_*)$ gives
\begin{equation}
 \bm\alpha\simeq\bm u_S\cos\Theta+\bm u_E\sin\Theta,
 \qquad
 \bm\beta\simeq-\bm u_S\sin\Theta+\bm u_E\cos\Theta,
\end{equation}
up to the common free rotation. Here $(\bm u_S^\transpose,\bm u_E^\transpose)=\bm e_q^\transpose W(x_{\rm late})$ with $W=\mathsf U_0\mathsf U_{\rm BS}F$. This fundamental matrix is normalized in the ultraviolet and expressed in the original quadratures. The factor $\mathsf U_0$ describes the free rotations defined in Appendix~\ref{app:uv}. For fixed $x_{\rm late}$, the response vectors at finite $x_{\rm feat}$ satisfy
\begin{equation}
 \begin{aligned}
 \|\bm\alpha\|^2={}&\frac{\|\bm u_S\|^2+\|\bm u_E\|^2}{2}
 +\frac{\|\bm u_S\|^2-\|\bm u_E\|^2}{2}\cos2\Theta\\
 &+(\bm u_S\!\cdot\!\bm u_E)\sin2\Theta+\order(x_{\rm feat}^{-1}),
 \end{aligned}
 \label{eq:response_amplitude}
\end{equation}
and their total squared norm is $\|\bm u_S\|^2+\|\bm u_E\|^2+\order(x_{\rm feat}^{-1})$. Hence, at fixed $x_{\rm late}>0$,
\begin{equation}
 \begin{aligned}
 f(x_{\rm feat})={}&\frac12+A_f^\infty(x_{\rm late})
 \cos(r\ln x_{\rm feat}+\psi_{x_{\rm late}})\\
 &+\order(x_{\rm feat}^{-1}).
 \end{aligned}
 \label{eq:feature_uv_envelope}
\end{equation}
The modulation amplitude $A_f^\infty$ is determined by $(\bm u_S,\bm u_E)$ and can depend on the bare entropy mass at finite $x_{\rm late}$. The leading mean is $\bar f=1/2$, and the logarithmic period in wavenumber is $\Delta\ln k=2\pi/|r|$. The same factor $f$ multiplies the term quadratic in $g$. For constant dimensionless background parameters, the unperturbed spectrum is scale invariant in the de Sitter approximation. Its independence from the arbitrary initial time follows from the Bunch--Davies trajectory identity \eqref{eq:exact_bd_surface_consistency}.

\begin{figure}[!t]
 \centering
 \includegraphics[width=\columnwidth]{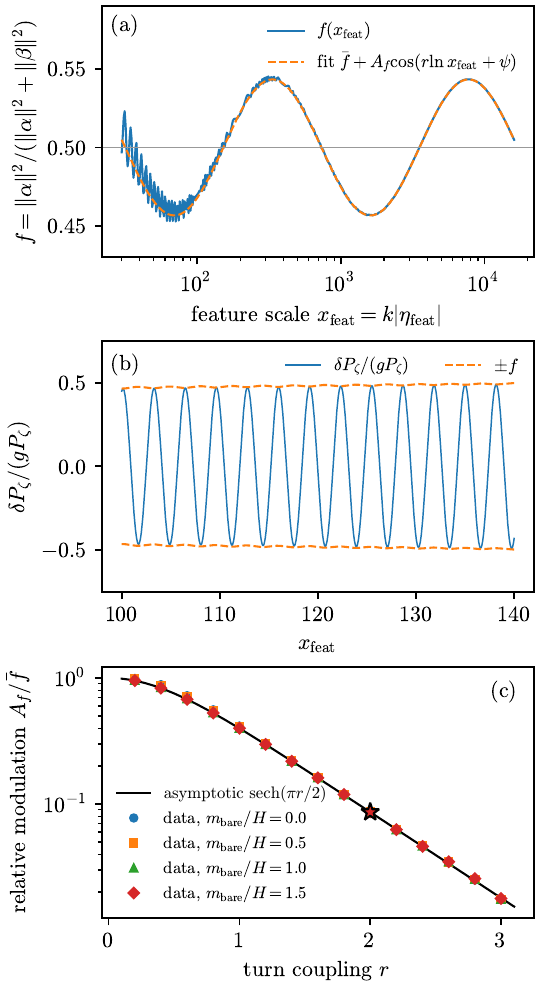}
 \caption{Power-spectrum modulation from a localized interaction. Panels (a,b) use $r=2$, $m_{\rm bare}/H=0.3$, and $x_{\rm late}=10^{-2}$. (a) Envelope factor $f$ in \cref{eq:feature_signal} (solid) and harmonic fit (dashed). Rapid oscillations are $\order(x_{\rm feat}^{-1})$ corrections. (b) First-order fractional change normalized by $g$, $\delta P_\zeta/(gP_\zeta)$, with leading envelope $\pm f$ (dashed). The covariance is evolved from a finite initial time. (c) Relative modulation $A_f/\bar f$ for four entropy masses (symbols) and the asymptotic result $\operatorname{sech}(\pi r/2)$ in \cref{thm:sech_modulation} (solid). Filled symbols mark changes in $A_f$ below $10^{-3}$ between the observation times specified in Appendix~\ref{app:uv_numerics}, and open symbols mark the remaining points. All symbols are evaluated at finite $x_{\rm feat}$ and $x_{\rm late}$. The star shows twice the fitted harmonic amplitude of the sampled signal maxima.}
 \label{fig:response}
\end{figure}

\emph{Numerical results.} Figure~\ref{fig:response} illustrates the predicted logarithmic modulation. A harmonic fit to the sampled maxima of the first-order signal from the localized feature estimates the envelope modulation. The fitted coefficients and the initial conditions, observation times, and sampling procedure are specified in Appendix~\ref{app:uv_numerics}.

\emph{Parameter dependence.} Using the response vectors, define
\begin{equation}
 A_f=\frac{\sqrt{\tfrac14(\|\bm\alpha\|^2-\|\bm\beta\|^2)^2+(\bm\alpha\!\cdot\!\bm\beta)^2}}{\|\bm\alpha\|^2+\|\bm\beta\|^2},
 \label{eq:Af_single}
\end{equation}
whose ultraviolet limit at fixed positive $x_{\rm late}$ is $A_f^\infty(x_{\rm late})$. Its further late-time limit follows analytically.

\begin{samepage}
\begin{theorem}
\label{thm:sech_modulation}
For the constant-turn de Sitter generator \eqref{eq:ms_generator}, fix $r\in\mathbb R\setminus\{0\}$ and a finite $m_{\rm bare}/H\geq0$. The ultraviolet limit of $A_f(x_{\rm late},x_{\rm feat})$ exists at every fixed $x_{\rm late}>0$, and
\begin{equation}
 \begin{aligned}
 &\lim_{x_{\rm late}\to0^+}\lim_{x_{\rm feat}\to\infty}
 2A_f(x_{\rm late},x_{\rm feat})\\
 &\qquad=\operatorname{sech}\!\left(\frac{\pi|r|}{2}\right).
 \end{aligned}
 \label{eq:sech_law}
\end{equation}
The limiting relative amplitude is independent of the bare entropy mass.
\end{theorem}
\end{samepage}

The proof in Appendix~\ref{app:sech} constructs the late-time curvature response from a convergent Fourier integral of a real, odd solution of the associated Legendre equation. The Frobenius indices $\pm\ii r/2$ at the endpoints fix the ratio of the two ultraviolet connection amplitudes to $\e^{\pi r/2}$. The mass dependence enters a common factor and cancels from the normalized modulation. In \cref{eq:sech_law}, we first take the ultraviolet limit at fixed $x_{\rm late}$ and then the superhorizon limit.

The finite-scale correction is $\order(x_{\rm feat}^{-1})+\order(x_{\rm late}^{\gamma})$ for every $0<\gamma<\delta$, where
\[
 \delta=\frac32-\operatorname{Re}\sqrt{\frac94-\frac{M_s^2}{H^2}}>0.
\]
Appendix~\ref{app:sech} gives a bound uniform in both scales. For light entropy modes, the modulation amplitude approaches its asymptotic value more slowly, with $\delta\simeq M_s^2/(3H^2)$ for small positive $M_s^2/H^2$.

Figure~\ref{fig:response}(c) compares the response amplitude at finite scales with \cref{eq:sech_law}. The scan ranges, comparison of amplitudes at two observation times, and checks under changes of the feature scale are given in Appendix~\ref{app:uv_numerics}.

\subsection{Physical range of the modulation law}
\label{sec:modulation_regime}

A finite range of scales restricts both the number of logarithmic periods and their modulation amplitude. Let $x_{\min}=k_{\min}|\eta_{\rm feat}|$ and $x_{\max}=k_{\max}|\eta_{\rm feat}|$ correspond to the endpoints of the wavenumber interval used for a feature search. If observation occurs $\Delta N$ e-folds after the feature in de Sitter space, every mode in this interval has
\begin{equation}
 x_{\rm late}=\e^{-\Delta N}x_{\rm feat}.
 \label{eq:feature_common_observation}
\end{equation}
For an allowed absolute error $\varepsilon_A$ in the relative amplitude $2A_f$, the finite-scale bound gives the sufficient condition
\begin{equation}
 \frac{C_1}{x_{\min}}+C_2(\e^{-\Delta N}x_{\max})^\gamma
 \leq\varepsilon_A,
 \qquad 0<\gamma<\delta.
 \label{eq:feature_uniform_accuracy}
\end{equation}
This bound applies within the ranges specified in \cref{eq:sech_finite_scale_bound}, with constants that depend on the background parameters. A small entropy decay exponent requires a longer interval of superhorizon evolution. Numerical integration below evaluates the error over a specified range of scales.

For a feature of physical duration $\Delta t$, the impulse approximation and the separation from the EFT cutoff require
\begin{equation}
 \begin{gathered}
 Hx_{\max}\Delta t\ll1,\\
 \max\{H,|\varrho|,M_s,Hx_{\max},\Delta t^{-1}\}
 \ll\Lambda_{\rm EFT}.
 \end{gathered}
 \label{eq:feature_scale_requirements}
\end{equation}
Here $\Lambda_{\rm EFT}$ is the cutoff of a specified nonlinear completion. Sharp features can lower the perturbative cutoff through their interactions, as demonstrated in single-field inflation \cite{Cannone:2014unitarity,Adshead:2014bounds}. The feature frequency and the momenta it excites must therefore remain below the cutoff. For a completion that supports these scales, the quadratic model determines the linear response.

Write $a_\infty(r)=\operatorname{sech}(\pi|r|/2)$. The number of logarithmic periods across the usable interval is
\begin{equation}
 N_{\log}=\frac{|r|}{2\pi}\ln\frac{x_{\max}}{x_{\min}}.
 \label{eq:feature_period_count}
\end{equation}
Requiring at least $n_{\rm per}$ complete periods imposes
\begin{equation}
 a_\infty(r)\leq
 \operatorname{sech}\!\left(
 \frac{\pi^2 n_{\rm per}}{\ln(x_{\max}/x_{\min})}\right).
 \label{eq:feature_period_contrast}
\end{equation}
For one period across two decades in wavenumber, this bound is approximately $0.23$. A larger turn rate increases the number of cycles within the interval and suppresses their contrast exponentially.

For a feature with fixed $\lambda$, the envelope of $\delta P_\zeta/P_\zeta$ has a logarithmic modulation with leading amplitude $|\lambda|a_\infty(r)/(2k)$. Allowing an error $\varepsilon_A<a_\infty(r)$ in $2A_f$ gives the following estimate for the amplitude at $k_{\max}$
\begin{equation}
 \frac{|g(k_{\max})|}{2}[a_\infty(r)-\varepsilon_A].
 \label{eq:feature_absolute_harmonic}
\end{equation}
A fit to the power spectrum uses this leading approximation along with the covariance normalization and phase corrections at finite scales in \cref{eq:feature_signal}. The transfer to late cosmological observables, the resolution of the rapid oscillation, and experimental averaging determine the usable wavenumber interval.

The scale dependence $g=\lambda/k$ produces a further restriction. If $|g(k_{\min})|\leq g_{\max}$ and the interval contains at least $n_{\rm per}$ logarithmic periods, the asymptotic modulation amplitude at $k_{\max}$ obeys
\begin{equation}
 \frac{|g(k_{\max})|a_\infty(r)}2
 \leq \frac{g_{\max}}2\operatorname{sech}\!\left(\frac{\pi|r|}{2}\right)
 \exp\!\left(-\frac{2\pi n_{\rm per}}{|r|}\right).
 \label{eq:feature_absolute_period_bound}
\end{equation}
Optimizing the right-hand side over $|r|$ gives at most $9.32\times10^{-5}$ for one period and $6.92\times10^{-6}$ for two periods when $g_{\max}=0.05$. These bounds place the amplitude of the envelope modulation at $k_{\max}$ below the percent-level sensitivity of current searches for standard oscillatory features in the primordial power spectrum~\cite{Beutler:2019features,Peng:2026oscillations}. They quantify the combined effects of weak feature strength, period length, and suppression caused by the turn at leading asymptotic order. The optimization is given in Appendix~\ref{app:modulation_regime}.

For a numerical example, take $r=1.5$, $m_{\rm bare}/H=0.3$, $100\leq x_{\rm feat}\leq10^4$, and $x_{\rm late}=10^{-7}x_{\rm feat}$. The common observation time is $16.1$ e-folds after the feature, and the interval contains approximately $1.1$ logarithmic periods with $a_\infty(r)\simeq0.188$. On the sampling grid described in Appendix~\ref{app:modulation_regime}, the largest absolute deviation of $2A_f$ from $a_\infty(r)$ is approximately $0.018$. The harmonic fit and convergence checks are included in the accompanying numerical data.

For $g(k_{\min})=0.05$, the asymptotic modulation amplitudes at the two ends of the interval are $4.70\times10^{-3}$ and $4.70\times10^{-5}$. A Gaussian feature with $H\Delta t=10^{-5}$ changes the amplitude of the rapid oscillation by at most $2\%$ in the leading ultraviolet approximation. Its characteristic frequency, $10^5H$, must remain below the cutoff.

This calculation demonstrates convergence over a finite range of scales. The exact law in Theorem~\ref{thm:sech_modulation} supplies a template for the primordial spectrum. Its application to observations requires a nonlinear completion that supports the stated feature frequency and background duration, as well as the transfer functions and covariance of a specified measurement.

\section{Entanglement loss and recovery with a finite turn}
\label{sec:finite_turn}

We fix the initial time at $N_\Lambda$ and follow the reduced curvature channel $\Phi_N\equiv\Phi^{\rm marg}_{N,N_\Lambda}$ through a finite turn. In the numerical example below, the channel loses and subsequently recovers its ability to preserve entanglement with an isolated reference. During this recovery, the purity of the curvature marginal $\rho_S^{\rm ref}(N)$ decreases along the sampled trajectory.

\begin{figure*}[!t]
 \centering
 \includegraphics[width=\textwidth]{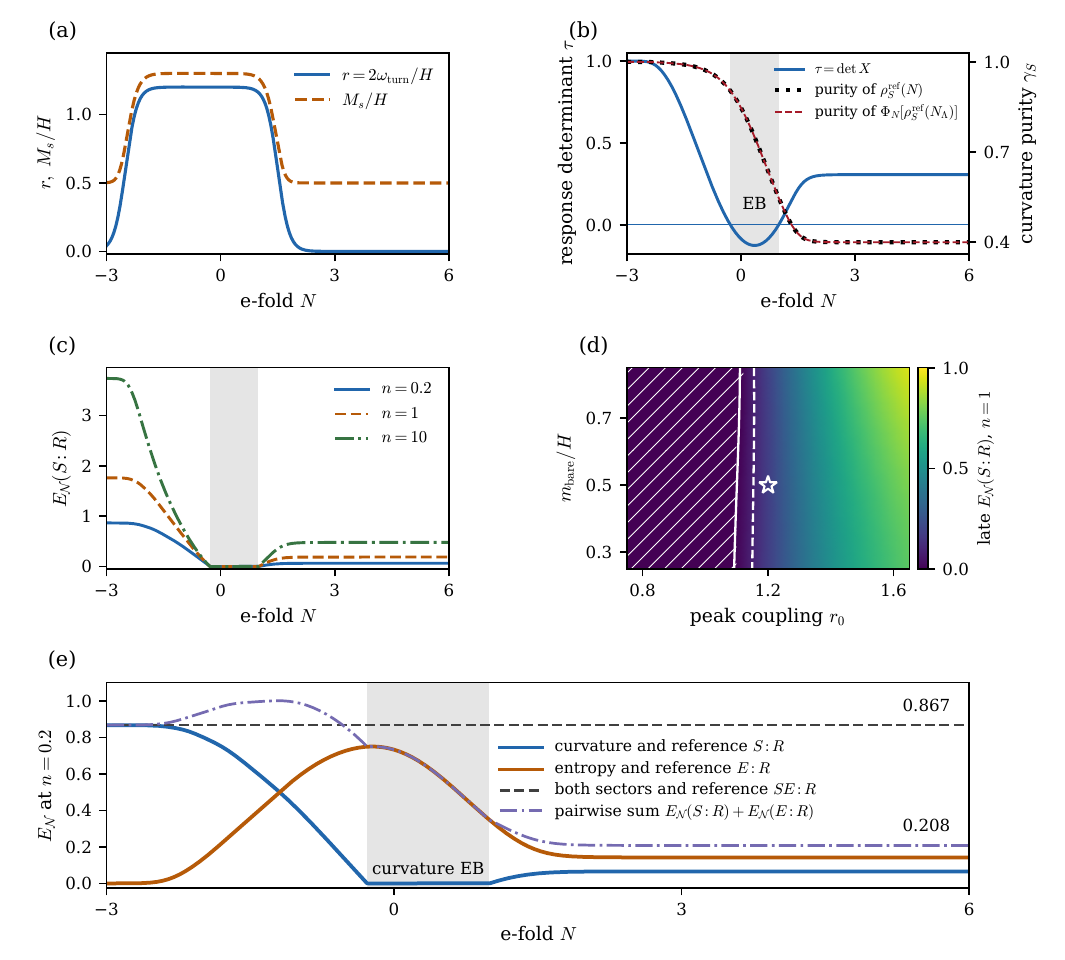}
 \caption{Entanglement loss, transfer, and recovery during a finite turn.
All panels use $\epsilon=10^{-4}$,
$(N_{\rm on},N_{\rm off},w)=(-2.5,1.5,0.3)$, $x_\Lambda=20$, $x_i=250$,
and $N_f=6$. The example in (a)--(c,e) has $r_0=1.2$ and
$m_{\rm bare}/H=0.5$, marked by the star in (d).
(a) Turn coupling $r=2\omega_{\rm turn}/H$ and entropy mass $M_s/H$.
(b) Response determinant $\tau=\det X$ on the left axis. On the right axis,
the dotted curve gives the purity of $\rho_S^{\rm ref}(N)$ and the thin
dashed curve gives the purity of
$\Phi_N[\rho_S^{\rm ref}(N_\Lambda)]$.
Both decrease along the sampled trajectory through entanglement loss and
recovery. (c) Logarithmic negativity between curvature and the reference
for TMSV inputs with $n=\mathcal E/\omega_S=0.2,1,10$.
Shading in (b,c,e) marks $\tau\leq0$ between
$N_1\simeq-0.281$ and $N_2\simeq0.995$, where the curvature channel is EB
by \cref{thm:phase_conjugating_eb}.
(d) Negativity between curvature and the reference at $N_f$ for $n=1$.
The solid contour is $\tau(N_f)=0$ and the dashed contour is
$E_{\mathcal N}(S:R)=0.1$.
Hatching marks parameter values with fewer than two sampled sign changes of $\tau$.
(e) Distribution of entanglement with the reference for the same $n=0.2$ input
and entropy preparation as in (c).
The entropy mode remains entangled with the reference during the EB interval.
The total negativity across $SE:R$ remains constant at
$2\operatorname{arsinh}\sqrt{0.2}\simeq0.867$.
At $N_f$, the pairwise values are $0.0658$ and $0.142$, whose sum is
approximately $0.21$. The joint output retains substantially more entanglement
with the reference than either marginal. The purple dot-dashed curve shows
$E_{\mathcal N}(S:R)+E_{\mathcal N}(E:R)$. Numerical details are given in
Appendix~\ref{app:finite_turn_numerics}.}
 \label{fig:finite_turn}
\end{figure*}

\subsection{Background and dynamics}
\begingroup
\brokenpenalty=10000
Consider a two-field inflationary trajectory with a finite interval of turning and a locally flat field-space metric. Let $\phi_\parallel$ parametrize the background trajectory and let $s$ denote its normal coordinate. Choose a constant displacement per e-fold,
\begin{equation}
 \frac{\dd\phi_\parallel}{\dd N}=u=\sqrt{2\epsilon}\,M_{\rm Pl},
 \qquad H(N)=H_*\e^{-\epsilon N}.
 \label{eq:background_trajectory}
\end{equation}
\endgroup

Here $H_*=H(0)$, and the turn profile is
\begin{equation}
 r(N)=\frac{r_0}{2}
 \left[
 \tanh\frac{N-N_{\rm on}}w-
 \tanh\frac{N-N_{\rm off}}w
 \right].
 \label{eq:finite_turn_profile}
\end{equation}
The parameter $r_0$ sets the turn amplitude, $N_{\rm on}$ and $N_{\rm off}$ specify its onset and end, and $w$ controls the duration of the transitions. The signed field-space curvature of the background trajectory is $\kappa=r/(2u)$. The local metric and potential reconstructed in Appendix~\ref{app:covariant_action} give
\begin{equation}
 \omega_{\rm turn}/H=r/2,
 \qquad M_s^2/H^2=(m_{\rm bare}/H)^2+r^2.
 \label{eq:mass_identity}
\end{equation}
The ratio $m_{\rm bare}/H$ is held constant throughout. Appendix~\ref{app:covariant_action} also constructs a smooth global extension preserving the background and its linear perturbations over the interval studied.

The perturbations obey the coupled Mukhanov--Sasaki action \cref{eq:coupled_ms_action}.  After the canonical rescaling in \cref{eq:R_vector}, set $\R=(q_\zeta,p_\zeta,q_s,p_s)^\transpose$, $c=[(1-\epsilon)x]^{-1}$, and $x=-k\eta$.  The dimensionless Hamiltonian matrix defined by $\dd\R/\dd x=\Omega_4\mathsf H_x\R$ is
\begin{equation}
 \mathsf H_x=-
 \begin{pmatrix}
 1&c&0&0\\
 c&1&-rc&0\\
 0&-rc&1+M_s^2c^2/H^2&c\\
 0&0&c&1
 \end{pmatrix}.
 \label{eq:finite_turn_hamiltonian}
\end{equation}
Eliminating the momenta generates the derivatives of $r(N)$ in the second-order equations.  The constant-turn and de Sitter limits recover \cref{eq:ms_generator}.

\subsection{Entanglement breaking and recovery}
The family $\Phi_N$ uses the entropy marginal prepared at $N_\Lambda$ and propagates to the final time $N$. Set the e-fold origin by $k=a_*H_*$ at $N_*=0$.  For constant $\epsilon$,
\begin{equation}
 x(N)=\frac{\exp[-(1-\epsilon)N]}{1-\epsilon}.
 \label{eq:x_of_n_finite}
\end{equation}
The initial time of the channel is specified by $x_\Lambda=x(N_\Lambda)$, with parameters listed in Fig.~\ref{fig:finite_turn}. The joint curvature--entropy state starts with covariance $\Id_4/2$ at $x_i$. Initialization at finite $x_i$ introduces an $\order(x_i^{-1})$ covariance correction relative to the coupled Bunch--Davies trajectory, as discussed in Appendix~\ref{app:finite_turn_numerics}. Its entropy marginal at $x_\Lambda$ sets the environment preparation, and its evolving curvature marginal determines the plotted state purity.

For the parameters in Fig.~\ref{fig:finite_turn}, the response has two sign-changing zeros $N_1<N_2$ and is negative between them. The sufficient condition $\tau\leq0$ in \cref{thm:phase_conjugating_eb} guarantees entanglement breaking throughout $[N_1,N_2]$. For the slightly mixed entropy marginal, the exact EB interval is determined by \cref{eq:cp_eb_scalar} and can extend beyond these zeros.

The input-energy constraint for the finite turn is defined by the Hamiltonian of a free harmonic oscillator,
\begin{equation}
 H_S=\frac{\omega_S}{2}(q_\zeta^2+p_\zeta^2),
 \qquad h_S=\omega_S\Id_2,
 \label{eq:finite_energy_reference}
\end{equation}
with $\omega_S=k$ in conformal-time units. At the final observation time $N_f$, the output of a TMSV input with $n=\mathcal E/\omega_S=0.2$ has positive logarithmic negativity, establishing that $\Phi_{N_f}$ again preserves entanglement with the reference.

To follow the correlations with $R$ through the turn, we evolve
$\rho_{\rm TMSV}(n)_{SR}\otimes\rho_E^{\rm marg}(N_\Lambda)$
and retain all three modes.
Figure~\ref{fig:finite_turn}(e) shows the logarithmic negativities of the
curvature--reference and entropy--reference marginals for $n=0.2$.
For a bipartition $U:V$, write
$E_{\mathcal N}(U:V)=\ln\|\rho_{UV}^{T_V}\|_1$, where $T_V$ denotes partial
transposition.
The unitary evolution on $SE$ preserves the total entanglement with $R$,
\begin{equation}
 E_{\mathcal N}(SE:R)=2\operatorname{arsinh}\sqrt n.
 \label{eq:reference_total_entanglement}
\end{equation}

The entropy mode carries entanglement with the reference throughout the interval
$N_1\leq N\leq N_2$ where $\tau\leq0$. At $N_1$ and $N_2$,
$E_{\mathcal N}(E:R)$ is approximately $0.749$ and $0.348$, respectively,
and $E_{\mathcal N}(S:R)=0$.
At $N_f=6$, the curvature--reference negativity has recovered to $0.0658$ and
the entropy--reference negativity has decreased to $0.142$.
Their sum is approximately $0.21$, compared with $0.867$ across $SE:R$.
The joint curvature--entropy output therefore retains substantially more
entanglement with the reference than either marginal. Reversing the unitary on
$SE$ recovers the initial TMSV state and its full entanglement with the reference.
The phase-conjugating response for $\tau<0$ requires active Gaussian
mixing in the two-mode unitary. Passive beam-splitter transformations
satisfy $0\leq\det X\leq1$, and local canonical transformations within
each mode preserve this determinant.

The information balance follows from the von Neumann entropy
$S(\rho)=-\Tr(\rho\ln\rho)$ and the mutual information
$I(U:V)=S(\rho_U)+S(\rho_V)-S(\rho_{UV})$.
The chain rule gives
\begin{equation}
 \begin{aligned}
 I(R:SE)&=I(R:S)+I(R:E\mid S)\\
 &=2[(n+1)\ln(n+1)-n\ln n],
 \end{aligned}
 \label{eq:reference_information_chain}
\end{equation}
where $I(R:E\mid S)$ is the conditional mutual information.
At $N_f$, $I(R:S)\simeq0.52$ and $I(R:E\mid S)\simeq0.56$, with
$I(R:SE)\simeq1.08$. This balance counts both quantum and classical
correlations and quantifies the gain from retaining the entropy mode.
Appendix~\ref{app:reference_information} derives the identity by purifying
the entropy preparation.

The family $\Phi_N$ is CP divisible if, for every $N_b\geq N_a\geq N_\Lambda$, there exists a completely positive and trace-preserving (CPTP) map $\mathcal V_{N_b,N_a}$ such that $\Phi_{N_b}=\mathcal V_{N_b,N_a}\circ\Phi_{N_a}$.  Since CPTP post-processing preserves the entanglement-breaking property, this revival rules out CP divisibility.  This is the standard entanglement-based witness of non-Markovianity \cite{Rivas:2010entanglement,Rivas:2014review}.

\begin{samepage}
Let $\sigma_S^{\rm ref}(N)$ be the curvature covariance of the continuously evolved state. Its purity is
\begin{equation}
 \gamma_S(N)=\frac{1}{2\sqrt{\det\sigma_S^{\rm ref}(N)}}.
 \label{eq:curvature_purity}
\end{equation}
\end{samepage}
Figure~\ref{fig:finite_turn}(b) compares this purity with that of the channel output obtained from the product of the two marginals of $\rho_{SE}^{\rm ref}(N_\Lambda)$. The output covariance is $X\sigma_S^{\rm ref}(N_\Lambda)X^\transpose+Y$. Both sampled purities decrease throughout the EB interval and the subsequent recovery of entanglement with the reference system. Appendix~\ref{app:finite_turn_numerics} describes the numerical comparison and the small initial increase in purity. Panel~(d) shows late entanglement recovery over a finite region of parameter space spanned by the entropy mass and turn coupling.

\begin{figure*}[!t]
 \centering
 \includegraphics[width=\textwidth]{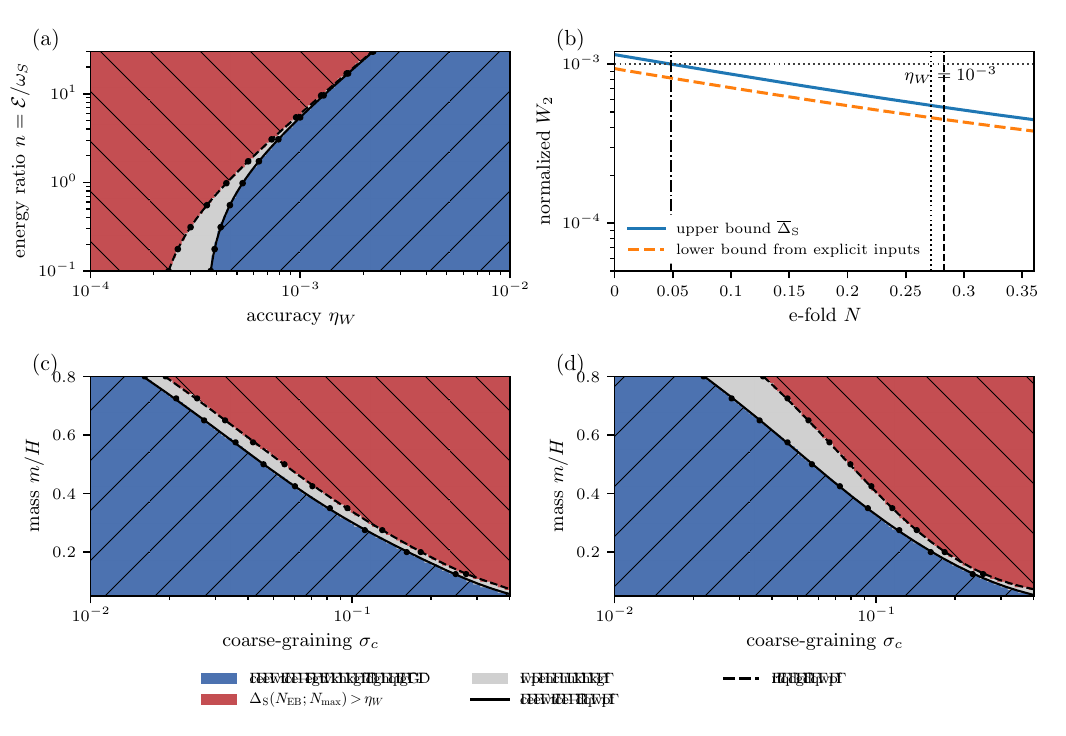}
 \caption{Accuracy of the slow-mode approximation and entanglement breaking in quantum stochastic inflation. Here $\mu=m/H$ is the mass ratio, $\sigma_c$ sets the coarse-graining wavenumber $k_{\sigma_c}=\sigma_c aH$, $n=\mathcal E/\omega_S$, and $\eta_W$ is the normalized Wasserstein tolerance. The error bounds are normalized by the stationary root-mean-square (rms) field amplitude and apply to Gaussian inputs with bounded energy over $0\leq N\leq N_{\max}=15$. Panels (a,b) use $\mu=0.2$ and $\sigma_c=0.1$. (a) Comparison of accuracy and entanglement breaking in $(n,\eta_W)$. (b) Analytic upper bound and lower bound from explicit Gaussian probes for $n=1$, $\eta_W=10^{-3}$. The dash-dotted and dashed lines mark the sufficient accuracy time $N_{\rm acc}$ and the EB time $N_{\rm EB}\simeq0.28$. The dotted line marks the TMSV detection time $N_{\rm TMSV}$, defined in Appendix~\ref{app:qsi_dynamics}. (c,d) Parameter regions in $(\mu,\sigma_c)$ at $\eta_W=10^{-3}$ for fixed $n=1$ and fixed $\mathcal E/H=0.2$, respectively. The accuracy bound defines the solid boundaries of blue regions with guaranteed accuracy before EB. Probe bounds define the dashed boundaries of red regions where explicit Gaussian probes establish $\Delta_{\mathrm S}(N_{\rm EB};N_{\max})>\eta_W$. Gray regions are unclassified. The hatching rises to the right in blue regions and falls to the right in red regions. Black markers indicate sampled boundary points.}
 \label{fig:qsi}
\end{figure*}

\section{Accuracy of scalar stochastic approximations}
\label{sec:qsi}

The accuracy of a scalar stochastic description depends on the decay of the fast mode and its residual noise contribution. Entanglement breaking is governed by the noise accumulated in the full phase-space dynamics. We compare these mechanisms in the Gaussian model of a coarse-grained spectator field in quantum stochastic inflation (QSI) studied in Ref.~\cite{Christie:2026qsi}. The channel acts on the coarse-grained field and total momentum in a patch of fixed physical size. For Gaussian inputs, its Wigner equation defines a two-dimensional Ornstein--Uhlenbeck process. We compare its one- and two-time field distributions with those of a scalar approximation under a fixed input-energy constraint, error tolerance, normalization, and observation interval. The parameters
\begin{equation}
 \mu\equiv m/H,
 \qquad k_{\sigma_c}\equiv\sigma_c aH
 \label{eq:qsi_mass_coarse_graining}
\end{equation}
define the dimensionless mass and coarse-graining wavenumber. Here $m$ is the spectator-field mass, and $\sigma_c$ is the dimensionless coarse-graining parameter.  We restrict the mass to $0<\mu<3/2$, for which the drift matrix has two distinct real eigenvalues.  The symbol $\Phi_N^{\rm patch}$ denotes the Gaussian channel with matrices $X(N)$ and $Y(N)$ given in \cref{eq:qsi_channel}.  We denote its entanglement-breaking time by
\begin{equation}
 N_{\rm EB}\equiv
 \inf\{N\geq0:\Phi_N^{\rm patch}\ \text{is entanglement breaking}\}.
 \label{eq:qsi_eb_time}
\end{equation}
The response determinant is $\det X(N)=\e^{-3N}>0$, and noise from modes crossing the coarse-graining shell drives entanglement breaking. At fixed $(\mu,\sigma_c)$ and small $N$, the noise covariance satisfies $Y(N)=N\mathsf D+\order(N^2)$, where $\mathsf D$ is the diffusion matrix defined in Appendix~\ref{app:qsi_dynamics}. The Wronskian fixes $\det\mathsf D=9/4$, hence $y(N)=3N/2+\order(N^2)$ has an initial slope independent of $(\mu,\sigma_c)$. The noise covariance $Y(N)$ determines the EB time.

Appendix~\ref{app:qsi} compares the leading slow-roll approximation, an approximation retaining the exact slow-mode response with the original field noise, and a projection of both drift and diffusion onto the slow mode. For the main comparison, we project both the drift and diffusion onto the slow mode.

We constrain the initial Gaussian state by the energy ratio $n=\mathcal E/\omega_S$ for the positive quadratic patch Hamiltonian \eqref{eq:qsi_patch_hamiltonian}.  The pair $(\bm d,\Sigma_{\rm in})$ denotes the mean vector and input covariance matrix in the quadratures defined in \cref{eq:qsi_hamiltonian_quadratures}.  In these variables, the allowed inputs form
\begin{align}
 \mathcal G_n={}&\left\{(\bm d,\Sigma_{\rm in}):
 \Sigma_{\rm in}+\frac{\ii}{2}\Omega\succeq0,\right.\nonumber\\[-1mm]
 &\left.\hspace{17mm}\|\bm d\|^2+\Tr\Sigma_{\rm in}\leq2n+1\right\}.
 \label{eq:qsi_gaussian_energy_set}
\end{align}
The approximation retains the slow-mode contributions to the initial response and diffusion. When both stochastic equations are driven by the same Wiener noise, their difference comes from the fast mode. We normalize the one-time 2-Wasserstein distance by the stationary root-mean-square (rms) field amplitude. This coupling bounds the normalized distance by $U_{\mathrm S}(N)$, uniformly over $\mathcal G_n$. The squared bound is
\begin{equation}
 \boxed{U_{\mathrm S}^2(N)=b+(a_n-b)\e^{2\lambda_fN}.}
 \label{eq:qsi_slow_single_exponential}
\end{equation}
Here $\lambda_f=(-3-\sqrt{9-4\mu^2})/2<0$ is the decay exponent of the fast mode, and $a_n$ and $b$ are the initial and asymptotic values of $U_{\mathrm S}^2$, respectively.  Explicit expressions for these coefficients are given in \cref{eq:qsi_slow_coefficients}.

Let $N_{\max}$ be the final observation time and $\Delta_{\mathrm S}(N;N_{\max})$ the maximum normalized error in the one- and two-time field distributions over the allowed Gaussian inputs $\mathcal G_n$ and observation times in $[N,N_{\max}]$. Since $U_{\mathrm S}^2$ is monotonic, its maximum over this interval occurs at an endpoint,
\begin{equation}
 \overline{\Delta}_{\mathrm S}^{\,2}(N;N_{\max})
 =\max\{U_{\mathrm S}^2(N),U_{\mathrm S}^2(N_{\max})\}.
 \label{eq:qsi_slow_endpoint_max}
\end{equation}
This upper bound satisfies $\Delta_{\mathrm S}(N;N_{\max})\leq\overline{\Delta}_{\mathrm S}(N;N_{\max})$. Let $\eta_W$ be the prescribed dimensionless error tolerance. We define $N_{\rm acc}\equiv N_{{\rm acc},\mathrm S}$ as the earliest $N\in[0,N_{\max}]$ for which $\overline{\Delta}_{\mathrm S}(N;N_{\max})\leq\eta_W$. Appendix~\ref{app:qsi} specifies the distributions, the optimization defining $\Delta_{\mathrm S}$, and the expression for the accuracy time \eqref{eq:qsi_slow_accuracy_time}.

An upper bound at or below $\eta_W$ for some $N<N_{\rm EB}$ guarantees the prescribed accuracy over $[N,N_{\max}]$. An allowed coherent or squeezed input whose normalized error exceeds $\eta_W$ for one or two observation times in $[N_{\rm EB},N_{\max}]$ establishes $\Delta_{\mathrm S}(N_{\rm EB};N_{\max})>\eta_W$.

For the example in \cref{fig:qsi}(b), normalization by the stationary field rms gives $N_{\rm acc}<N_{\rm EB}$. Normalization by the standard deviation of the accumulated noise changes the sufficient accuracy time, as shown in \cref{fig:qsi_normalization}. At the same tolerance $\eta_W=10^{-3}$, increasing the input bound to $n=10$ with normalization by the stationary field rms allows a coherent probe with normalized one-time error $1.3\times10^{-3}>\eta_W$ at $N_{\rm EB}$. With tolerance, normalization, and the choice of input-energy constraint held fixed, the maps in \cref{fig:qsi}(c,d) show regions with guaranteed accuracy before EB and regions where probes establish $\Delta_{\mathrm S}(N_{\rm EB};N_{\max})>\eta_W$. By continuity, each classification persists under sufficiently small parameter changes whenever the corresponding inequality is strict.

\section{Discussion}
\label{sec:discussion}

The ultraviolet behavior shows that convergence to the Bunch--Davies covariance can coexist with sensitivity of the reduced dynamics to the initial time. The accumulated curvature--entropy rotation causes this sensitivity and produces a scale-dependent modulation of the envelope of localized features. For fixed oscillator excitation, the thermal probe in Sec.~\ref{sec:uv_memory} produces output quadrature distributions separated by a total variation distance of about $0.26$ for two preparation times.

The physical range of the modulation law follows from the joint conditions in Sec.~\ref{sec:modulation_regime}. The coupling sets both the logarithmic period $2\pi/|r|$ and the relative amplitude $\operatorname{sech}(\pi|r|/2)$, while the entropy mass controls the convergence rate through $\delta$. For a feature with fixed $\lambda$, the additional $1/k$ dependence bounds the modulation amplitude of the envelope of $\delta P_\zeta/P_\zeta$ over a complete logarithmic period. The numerical example exhibits this modulation in the curvature response and specifies the feature duration, cutoff, and wavenumber resolution needed for an observational application. Testing the resulting spectrum requires a nonlinear completion and a likelihood for a specified data set.

The finite-turn example shows how the entropy mode stores information that can later return to curvature. For three chronologically ordered hypersurfaces $0,1,2$, the composition law $\mathsf S_{20}=\mathsf S_{21}\mathsf S_{10}$ gives
\begin{equation}
 A_{20}=A_{21}A_{10}+B_{21}C_{10}.
 \label{eq:response_memory_path}
\end{equation}
The term $B_{21}C_{10}$ describes transfer from curvature to entropy and back. This return of correlations permits curvature--reference entanglement to recover after an EB interval. Such recovery requires failure of CP divisibility, since a CPTP map acting only on the intermediate curvature output would preserve EB. For the sampled trajectories in Sec.~\ref{sec:finite_turn}, the recovery occurs during a continued decrease in the purity of $\rho_S^{\rm ref}(N)$.

For the QSI model, constant drift and diffusion give
\begin{align}
 X(N+h)&=X(h)X(N),\\
 Y(N+h)&=Y(h)+X(h)Y(N)X(h)^\transpose,
 \label{eq:qsi_semigroup_matrices}
\end{align}
for $N,h\geq0$. Complete positivity, established in \mbox{\cref{eq:qsi_channel_cp_integral}}, makes $\Phi_{N+h}^{\rm patch}=\Phi_h^{\rm patch}\circ\Phi_N^{\rm patch}$ a CPTP semigroup. Once the channel becomes entanglement breaking, it therefore remains so at all subsequent times. The decay of the fast mode and its residual noise govern the accuracy of the scalar approximation. Entanglement breaking depends on diffusion accumulated in the full phase-space dynamics. These mechanisms account for the parameter dependence illustrated in Sec.~\ref{sec:qsi}.

Inflationary classicality depends on the preparation, subsystem, and observable under consideration. Ultraviolet covariance convergence characterizes the limiting state, the reduced channel determines the preservation of entanglement with an isolated reference, and stochastic accuracy measures how well an effective description reproduces selected field distributions. Mode mixing, environmental memory, and diffusion govern the evolution of these quantities during inflation. Extending the analysis to non-Gaussian interactions would determine how environmental memory and feature modulation persist beyond the quadratic perturbation theory used here.

\section*{Acknowledgments}
We thank Slava Mukhanov for valuable discussions.
The work of KI was supported by the U.S. Department of Energy, Office of Science, under Contract No. DE-SC0026415, and in part by the NSF under Grant No. OSI-2328774. The work of YO was supported by the Israeli Science Foundation Quantum Science and Technology Grant No. 1265/26, the German Israeli Foundation for Scientific Research \& Development (GIF) Grant No. G-3013-303.7/202, the US-Israel Binational Science Foundation (BSF) Grant No. 2022110, and the Israel Ministry of Science.

AI tools were used in various aspects of research. The authors are responsible for the manuscript.

\section*{Data availability}
An accompanying Lean~4 formalization is available in the authors' GitHub repository \url{https://github.com/IKEDAKAZUKI/Inflation}. It covers the Gaussian-channel criteria, the ultraviolet covariance and response bounds, and the asymptotic modulation law, including estimates for finite scales and for the feature response. The repository also includes numerical data and reproduction codes.

\appendix

\section{Gaussian criteria and singular channels}
\label{app:gaussian}

The condition for complete positivity of the channel in \cref{eq:gaussian_channel} is
\begin{equation}
 Y+\frac\ii2(\Omega-X\Omega X^\transpose)\geq0.
\end{equation}
For a real $2\times2$ matrix, $X\Omega X^\transpose=(\det X)\Omega$, reducing complete positivity to the first inequality in \cref{eq:cp_eb_scalar}. The second is the Gaussian EB criterion obtained from Holevo's noise decomposition \cite{Holevo:2008eb}. The dilation identity \eqref{eq:dilation_identity} follows from the symplectic block relation $\det B=1-\det A$.

The determinant invariants determine the scalar complete-positivity and EB thresholds. A full classification under Gaussian unitaries also requires the ranks of $X$ and $Y$ at singular parameter values \cite{Caruso:2006am,Caruso:2008multi,Weedbrook:2011fla}. At $\tau=0$, $\det B=1$, so $Y$ is full rank and $X$ has rank zero or one. For a dilation with one environment mode, $\tau=1$ gives $\det B=0$, so $B$ and $Y$ have rank zero or one. A general Gaussian channel with $\tau=1$ can also have full-rank noise.

For an EB channel, a Gaussian realization of \cref{eq:measure_prepare} follows from the noise decomposition
\begin{equation}
 Y_{\rm P}=\frac{Y}{1+|\tau|},\qquad
 Y_{\rm M}=\frac{|\tau|Y}{1+|\tau|},\qquad Y=Y_{\rm P}+Y_{\rm M}.
 \label{eq:gaussian_measure_prepare_split}
\end{equation}
The threshold $y\geq(1+|\tau|)/2$ implies $Y_{\rm P}+\ii\Omega/2\succeq0$ and $Y_{\rm M}-\ii X\Omega X^\transpose/2\succeq0$.  These are the covariance condition for a Gaussian state and the positivity condition for a Gaussian observable, respectively \cite{Holevo:2008eb}. The latter defines a POVM with operator characteristic function
\begin{equation}
 \int_{\mathbb R^2}\e^{\ii\bm\xi^\transpose\bm\lambda}M(\dd^2\bm\lambda)
 =\e^{\ii\bm\xi^\transpose X\R_S}
  \e^{-\bm\xi^\transpose Y_{\rm M}\bm\xi/2}.
 \label{eq:gaussian_measurement_characteristic}
\end{equation}
For measurement outcome $\bm\lambda$, prepare a Gaussian state with mean $\bm\lambda$ and covariance $Y_{\rm P}$. Averaging its characteristic function over the outcomes reproduces \cref{eq:ms_channel_characteristic}.  At $\tau=0$, $Y_{\rm M}=0$ and the components of $X\R_S$ commute, so the measurement is their joint spectral measure.

For the input energy ratio $n=\mathcal E/\omega_S$ with $0<n<\infty$, set $v=n+1/2$ and $c=\sqrt{n(n+1)}$. In quadratures where the Hamiltonian defining the input energy is isotropic, the TMSV input has covariance
\begin{equation}
 \sigma_{\rm TMSV}(n)=
 \begin{pmatrix}
  v\Id_2&c\,\diag(1,-1)\\
  c\,\diag(1,-1)&v\Id_2
 \end{pmatrix}.
 \label{eq:tmsv_covariance}
\end{equation}
Taking a Schur complement and using $c^2=v^2-1/4$ gives the TMSV case of the one-sided separability criterion \cite{HoelscherObermaier:2010separability}. Let $V$ be the covariance after applying the single-mode Gaussian channel $\Phi=(X,Y)$ to the system mode of \cref{eq:tmsv_covariance}, and let $\Gamma$ denote partial transposition on the reference. This operation reverses the reference momentum, giving
\begin{equation}
 V^\Gamma+\frac{\ii}{2}\Omega_4
 =\begin{pmatrix}
  vXX^\transpose+Y+\ii\Omega/2 & cX\\
  cX^\transpose & v\Id_2+\ii\Omega/2
 \end{pmatrix}.
 \label{eq:tmsv_ppt_block}
\end{equation}
The lower diagonal block has eigenvalues $n$ and $n+1$, and
\begin{equation}
 \left(v\Id_2+\frac{\ii}{2}\Omega\right)^{-1}
 =\frac{v\Id_2-\ii\Omega/2}{c^2}.
 \label{eq:tmsv_reference_inverse}
\end{equation}
Its Schur complement is therefore
\begin{align}
 &vXX^\transpose+Y+\frac{\ii}{2}\Omega
 -c^2X\left(v\Id_2+\frac{\ii}{2}\Omega\right)^{-1}X^\transpose
 \nonumber\\
 &\hspace{8mm}=Y+\frac{\ii}{2}(\Omega+X\Omega X^\transpose)
 =Y+\frac{\ii}{2}(1+\tau)\Omega.
 \label{eq:tmsv_schur_complement}
\end{align}
Because $Y\succeq0$, the output has positive partial transpose (PPT) precisely when $y\geq|1+\tau|/2$.  For a completely positive channel, the PPT condition is equivalent to
\begin{equation}
 y\geq\frac12\max\{|1-\tau|,|1+\tau|\}
 =\frac{1+|\tau|}{2}.
 \label{eq:tmsv_ppt_eb_threshold}
\end{equation}
PPT is equivalent to separability for a Gaussian state of one system and one reference mode \cite{Simon:2000ppt}. Equation~\eqref{eq:cp_eb_scalar} then proves \cref{eq:finite_energy_eb_equivalence}, including rank-deficient $X$. The condition $n>0$ makes the reference block invertible and the input entangled. At $n=0$ the input is a product vacuum. Input-independent displacements leave separability unchanged.

\section{Proof of Theorem~\ref{thm:uv_state_channel}}
\label{app:uv}

\subsection*{General ultraviolet estimates}

We remove the rapid free oscillations before analyzing the accumulated curvature--entropy mixing. Let $\mathsf G_{\rm raw}(x)$ denote the generator in the original quadratures and define the free propagator $\mathsf U_0$ by
\begin{equation}
 \frac{\dd\mathsf U_0}{\dd x}=\mathsf G_0\mathsf U_0,
 \qquad \mathsf U_0(x_*)=\Id_4,
 \qquad \mathsf G_0=\lim_{x\to\infty}\mathsf G_{\rm raw}(x).
 \label{eq:free_uv_propagator}
\end{equation}
For the constant-turn model, $\mathsf G_{\rm raw}=\mathsf G$ in \cref{eq:ms_generator}. Throughout this ultraviolet family, $\mathsf G_0=-\Omega_4$, so $\mathsf U_0$ consists of independent orthogonal rotations on curvature and entropy. The generator in this interaction picture is
\begin{equation}
 \widetilde{\mathsf G}(x)=
 \mathsf U_0^{-1}(x)
 [\mathsf G_{\rm raw}(x)-\mathsf G_0]
 \mathsf U_0(x).
 \label{eq:interaction_picture_definition}
\end{equation}
For profiles with $r(x)\to r_\infty\neq0$, assume the ultraviolet form
\begin{equation}
 \widetilde{\mathsf G}(x)=
 \frac{r(x)}{2x}\mathsf K_{\rm BS}
 +\frac{\mathsf K_{\rm osc}(x)}{x}
 +\mathsf K_{\rm rem}(x).
 \label{eq:interaction_generator}
\end{equation}
Here $\mathsf K_{\rm osc}$ collects the oscillatory terms of order $x^{-1}$, and $\mathsf K_{\rm rem}$ is the integrable remainder. The ultraviolet error bound $\epsilon_{\rm UV}$ is defined in \cref{eq:tail_functions}. Subscripted quantities $\epsilon_{\rm UV},\epsilon_{\rm in},\epsilon_{\rm BD},\epsilon_E,\ldots$ denote error bounds, and the unsubscripted $\epsilon$ denotes the slow-roll parameter. The logarithmic period is $T=2\pi/|r_\infty|$. For a family of channels with a fixed environment state, $\sigma_E$ is independent of $x_0$.

Bars denote covariances in the free interaction picture. All other covariances use the original rescaled quadratures.  We write $\sigma_{\rm in}(x_0)$ for a family of joint $4\times4$ initial covariances and reserve $\sigma_{\rm BD}(x)$ for the exact coupled Bunch--Davies trajectory.  The nonnegative function $\epsilon_{\rm in}(x_0)$ bounds the distance of the initial covariances from the free vacuum covariance.

Assume that the beam-splitter term in \cref{eq:interaction_generator} is the only nonintegrable resonant contribution, that $\epsilon_{\rm UV}(x_0)\to0$, and that \cref{eq:uv_multiplier_tail} holds. At fixed $x$, the channel invariants for a fixed one-mode entropy environment satisfy
\begin{equation}
 \begin{aligned}
 &|\tau(x;x_0\e^T)-\tau(x;x_0)|\\[-0.3ex]
 &\quad+|y(x;x_0\e^T)-y(x;x_0)|
 \leq C\epsilon_{\rm UV}(x_0).
 \end{aligned}
 \label{eq:uv_one_period_main}
\end{equation}
The noise estimate follows from $y=\nu_E|1-\tau|$. Since $y$ is bounded, the corresponding estimate also holds for $\det Y=y^2$.
For initial covariances satisfying \cref{eq:initialization_tail}, the limiting covariance is $\sigma_\infty(x)=\sigma_{\rm BD}(x)$ and
\begin{equation}
 \|\sigma(x;x_0)-\sigma_{\rm BD}(x)\|
 \leq C_\sigma
 [\epsilon_{\rm UV}(x_0)+\epsilon_{\rm in}(x_0)].
 \label{eq:state_uv_bound}
\end{equation}
The constants are independent of $x_0$. For the constant-turn generator \eqref{eq:ms_generator}, we derive the $\order(x_0^{-1})$ rates in \cref{thm:uv_state_channel} directly below.

\subsection*{Propagator and covariance bounds}

The proof factors out the accumulated beam-splitter rotation and bounds the remaining propagator uniformly in $x_0$. For the explicit generator, let
\begin{equation}
 \mathsf G_1(r_\infty)
 \equiv\lim_{x\to\infty}x[\mathsf G(x)-\mathsf G_0].
\end{equation}
Averaging over one free phase gives
\begin{equation}
 \frac{1}{2\pi}\int_0^{2\pi}\!\dd\theta\,
 \e^{-\theta\mathsf G_0}\mathsf G_1(r_\infty)
 \e^{\theta\mathsf G_0}
 =\frac{r_\infty}{2}\mathsf K_{\rm BS}.
 \label{eq:resonant_average}
\end{equation}
Thus the beam splitter term is the only nonintegrable resonant average in this model.  For a channel invariant $f$, write
\begin{equation}
 \Delta_T f(x;x_0)\equiv f(x;x_0\e^T)-f(x;x_0).
 \label{eq:one_period_difference}
\end{equation}
Define the rotation that removes the resonant term and the associated error bounds by
\begin{align}
 \Theta(u)&=\frac12\int_{x_*}^{u}r(v)\,\dd\ln v,
 \nonumber\\
 \mathsf U_{\rm BS}(u)&=\e^{+\Theta(u)\mathsf K_{\rm BS}},
 \label{eq:uv_dressing}\\
 \mathsf K_{\rm osc}^{\rm rot}(u)&=
 \frac{1}{u}\mathsf U_{\rm BS}^{-1}(u)
 \mathsf K_{\rm osc}(u)\mathsf U_{\rm BS}(u),
 \nonumber\\
 \epsilon_{\rm osc}(x_0)&=
 \sup_{Z\geq x_0}\left\|\int_Z^\infty
 \mathsf K_{\rm osc}^{\rm rot}(u)\,\dd u\right\|,
 \nonumber\\
 \epsilon_{\rm rem}(x_0)&=\int_{x_0}^\infty\!\|\mathsf K_{\rm rem}(u)\|\,\dd u,
 \nonumber\\
 \epsilon_{\rm turn}(x_0)&=\int_{x_0}^\infty\!\frac{|r(u)-r_\infty|}{u}\,\dd u,
 \nonumber\\
 \epsilon_{\rm UV}(x_0)&=\epsilon_{\rm osc}(x_0)+\epsilon_{\rm rem}(x_0)+\epsilon_{\rm turn}(x_0).
 \label{eq:tail_functions}
\end{align}
Under the assumptions specified below, the estimates are uniform over compact observation intervals and suitable families of backgrounds for sufficiently large $x_0$.

Let $\mathsf S_{\rm raw}(x,x_0)$ denote the fundamental solution generated by $\mathsf G_{\rm raw}$, with $\mathsf S_{\rm raw}(x_0,x_0)=\Id_4$.  Its form in the free interaction picture is
\begin{equation}
 \widetilde{\mathsf S}(x,x_0)
 =\mathsf U_0^{-1}(x)\mathsf S_{\rm raw}(x,x_0)\mathsf U_0(x_0),
 \label{eq:raw_to_interaction}
\end{equation}
Removing the resonant rotation from the propagator defines
\begin{equation}
 \widehat{\mathsf S}(x,x_0)
 =\mathsf U_{\rm BS}^{-1}(x)\widetilde{\mathsf S}(x,x_0)\mathsf U_{\rm BS}(x_0).
 \label{eq:dressed_propagator}
\end{equation}
The covariances in the free interaction picture are
\begin{align}
 \bar\sigma_{\rm in}(x_0)
 &=\mathsf U_0^{-1}(x_0)\sigma_{\rm in}(x_0)
   \mathsf U_0^{-\transpose}(x_0),
 \nonumber\\
 \bar\sigma(x;x_0)
 &=\mathsf U_0^{-1}(x)\sigma(x;x_0)
   \mathsf U_0^{-\transpose}(x).
 \label{eq:covariance_pictures}
\end{align}
With the positive sign in $\mathsf U_{\rm BS}=\exp(\Theta\mathsf K_{\rm BS})$, the transformed propagator obeys
\begin{equation}
 \partial_x\widehat{\mathsf S}
 =\left[\mathsf U_{\rm BS}^{-1}\widetilde{\mathsf G}\mathsf U_{\rm BS}
       -\frac{r(x)}{2x}\mathsf K_{\rm BS}\right]\widehat{\mathsf S}.
 \label{eq:dressing_cancellation}
\end{equation}
The resonant term cancels, and $\widehat{\mathsf S}(x,x_0)=\Id_4$ when the oscillatory and remainder terms vanish. In general, the transformed generator is
\begin{equation}
 \mathsf K_{\rm rot}(u)=\mathsf K_{\rm osc}^{\rm rot}(u)+\mathsf K_{\rm rem}^{\rm rot}(u),
 \label{eq:dressed_kernel}
\end{equation}
where $\mathsf K_{\rm osc}^{\rm rot}$ is defined in \cref{eq:tail_functions} and
\begin{equation}
 \mathsf K_{\rm rem}^{\rm rot}(u)
 =\mathsf U_{\rm BS}^{-1}(u)\mathsf K_{\rm rem}(u)\mathsf U_{\rm BS}(u).
 \label{eq:rotated_remainder}
\end{equation}
Both $\mathsf G_0$ and $\mathsf K_{\rm BS}$ are antisymmetric. Their fundamental solutions $\mathsf U_0$ and $\mathsf U_{\rm BS}$ are therefore real orthogonal matrices and have unit Euclidean operator norm.

When $x<x_0$, the propagator obeys the Volterra equation
\begin{equation}
 \widehat{\mathsf S}(x,x_0)
 =\Id_4-\int_x^{x_0}\!\dd u\,
 \mathsf K_{\rm rot}(u)\widehat{\mathsf S}(u,x_0).
 \label{eq:volterra_finite}
\end{equation}
Define the integrated oscillatory term by
\begin{align}
 \mathsf P_{\rm rot}(Z)
 &=\int_Z^\infty\!\dd u\,\mathsf K_{\rm osc}^{\rm rot}(u),
 \nonumber\\
 \sup_{Z\ge x_0}\|\mathsf P_{\rm rot}(Z)\|
 &=\epsilon_{\rm osc}(x_0).
 \label{eq:dressed_primitive}
\end{align}
Let $I\Subset(0,\infty)$ be a nonempty compact interval and let $K$ label backgrounds satisfying the dynamical and ultraviolet hypotheses above. Set $x_{\min}=\inf I$. Assume a common nonnegative envelope $g_K\in L^1([x_{\min},\infty))$ and constant $c_K$ satisfying, for every $p\in K$,
\begin{align}
 &\|\mathsf P_{\rm rot}(u)\|
 \bigl(\|\mathsf K_{\rm osc}^{\rm rot}(u)\|
       +\|\mathsf K_{\rm rem}^{\rm rot}(u)\|\bigr)
 \leq g_K(u),
 \nonumber\\[-0.3ex]
 &\int_{x_0}^{\infty}g_K(u)\,\dd u
 \leq c_K[\epsilon_{\rm osc}(x_0)+\epsilon_{\rm rem}(x_0)].
 \label{eq:uv_multiplier_tail}
\end{align}
We also require the following bounds for $u\geq a>0$, uniformly over $K$, where the normalized matrices $F_p$ are constructed below,
\[
 \begin{aligned}
 e_p(u)&:=\epsilon_{{\rm osc},p}(u)+\epsilon_{{\rm rem},p}(u)
          \leq E(u),\\
 E(u)&\longrightarrow0,\\
 \|F_p(u)^{-1}-\Id_4\|&\leq A_K e_p(u),\\
 \sup_{p\in K,\,x\in I}\|W_p(x)\|&\leq B_{I,K},\\
 \sigma_{E,p}&\succeq0,\qquad \det\sigma_{E,p}\leq D_K.
 \end{aligned}
\]
Here $W_p=\mathsf U_{0,p}\mathsf U_{{\rm BS},p}F_p$, and $A_K\geq1$ and $B_{I,K},D_K\geq0$ are finite constants. Each $\sigma_{E,p}$ is independent of $x_0$.

The construction below establishes the inverse estimate with bounds uniform over $K$. The bound on $W_p$ controls propagation to the observation interval $I$. Under these assumptions,
\[
 \begin{gathered}
 \exists C\geq0,\ x_{0,*}>0\quad
 \forall p\in K,\ x\in I,\ x_0\geq x_{0,*},\\
 |\Delta_{T_p}\tau_p|+|\Delta_{T_p}y_p|
 \leq C\epsilon_{{\rm UV},p}(x_0),
 \end{gathered}
\]
where $T_p=2\pi/|r_{\infty,p}|$ and $\Delta_{T_p}$ is defined by \cref{eq:one_period_difference} for each background $p$.
The same conclusion holds with $y_p$ replaced by $\det Y_p$.

The limit $\epsilon_{\rm osc}(x)\to0$ allows us to choose $x_L>\sup I$ such that $\|\mathsf P_{\rm rot}(u)\|\leq1/2$ for $u\geq x_L$, uniformly on $K$.  Hence $\Id_4-\mathsf P_{\rm rot}(u)$ is invertible there.  For $x_L\leq x\leq x_0$, factor
\begin{equation}
 \widehat{\mathsf S}(x,x_0)
 =[\Id_4-\mathsf P_{\rm rot}(x)]\mathsf Z(x,x_0).
 \label{eq:near_identity_factorization}
\end{equation}
Since $\mathsf P_{\rm rot}'=-\mathsf K_{\rm osc}^{\rm rot}$, the transformed propagator satisfies
\begin{align}
 \mathsf Z'&=\mathsf L\mathsf Z,
 \nonumber\\[-0.3ex]
 \mathsf L={}&[\Id_4-\mathsf P_{\rm rot}]^{-1}
 \bigl[-\mathsf K_{\rm osc}^{\rm rot}\mathsf P_{\rm rot}
 +\mathsf K_{\rm rem}^{\rm rot}(\Id_4-\mathsf P_{\rm rot})\bigr],
 \label{eq:near_identity_generator}
\end{align}
with terminal value $\mathsf Z(x_0,x_0)=[\Id_4-\mathsf P_{\rm rot}(x_0)]^{-1}$.  The inverse has norm at most $2$, and
\begin{equation}
 \|\mathsf L(u)\|
 \leq2g_K(u)+3\|\mathsf K_{\rm rem}^{\rm rot}(u)\|.
 \label{eq:near_identity_integrability}
\end{equation}
Thus $\mathsf L\in L^1([x_L,\infty))$ uniformly on $K$.  Its normalized fundamental matrix is the unique solution
\begin{equation}
 \mathsf Z_\infty(x)=\Id_4-\int_x^\infty
 \mathsf L(u)\mathsf Z_\infty(u)\,\dd u.
 \label{eq:normalized_integrable_solution}
\end{equation}
The Volterra integral equation and Gronwall's inequality bound $\mathsf Z_\infty$ and its inverse. In particular,
\begin{equation}
 \|\mathsf Z_\infty(x)-\Id_4\|
 \leq\exp\!\left[\int_x^\infty\|\mathsf L(u)\|\,\dd u\right]-1.
 \label{eq:integrable_tail_estimate}
\end{equation}
Set $F(x)=(\Id_4-\mathsf P_{\rm rot}(x))\mathsf Z_\infty(x)$ for $x\geq x_L$ and extend it by the differential equation to $I$.  It solves $F'=\mathsf K_{\rm rot}F$, is invertible, and satisfies $F(x)\to\Id_4$ as $x\to\infty$.  Uniqueness of the fundamental solution gives the exact identity
\begin{equation}
 \widehat{\mathsf S}(x,x_0)=F(x)F(x_0)^{-1}.
 \label{eq:normalized_fundamental_factorization}
\end{equation}
Equations~\eqref{eq:uv_multiplier_tail}, \eqref{eq:near_identity_integrability}, and \eqref{eq:integrable_tail_estimate} imply
\begin{equation}
 \|F(x_0)-\Id_4\|
 \leq C_K[\epsilon_{\rm osc}(x_0)+\epsilon_{\rm rem}(x_0)].
 \label{eq:normalized_fundamental_tail}
\end{equation}
For sufficiently large $x_0$, the inverse estimate
$\|F(x_0)^{-1}-\Id_4\|\leq2\|F(x_0)-\Id_4\|$
therefore yields
\begin{equation}
 \begin{aligned}
 \|\widehat{\mathsf S}(x,x_0)-F(x)\|
 &\leq\|F(x)\|\|F(x_0)^{-1}-\Id_4\|\\
 &\leq C_{I,K}[\epsilon_{\rm osc}(x_0)+\epsilon_{\rm rem}(x_0)].
 \end{aligned}
 \label{eq:dressed_convergence}
\end{equation}
Thus $F$ is the uniform limit of the transformed propagator on $I\times K$ as $x_0\to\infty$. It is symplectic, being the limit of symplectic matrices, and solves
\begin{equation}
 F(x)=\Id_4-\int_x^\infty\mathsf K_{\rm rot}(u)F(u)\,\dd u,
 \label{eq:volterra_infinite}
\end{equation}
with the oscillatory integral interpreted as an improper integral.

Over one logarithmic period $T=2\pi/|r_\infty|$, replacing the accumulated angle of $r(u)$ by that of $r_\infty$ changes the rotation by at most $C_{I,K}\epsilon_{\rm turn}(x_0)$. The limiting factor is
\begin{equation}
 \exp[+\pi\,\sgn(r_\infty)\mathsf K_{\rm BS}]=-\Id_4.
\end{equation}
This transformation rotates each mode by $\pi$ and leaves the channel invariants unchanged. The bound on the response determinant in \cref{eq:uv_one_period_main} then follows from \cref{eq:dressed_convergence}. The amplitude of the asymptotic oscillation can vanish for particular background parameters or at particular observation times. We prove below that the asymptotic response can be nonconstant.

The map $\mathsf S\mapsto\det A$ is polynomial and therefore Lipschitz on the bounded family of propagators. For a fixed one-mode environment, the identity $y=\nu_E|1-\tau|$ gives
\begin{equation}
 |\Delta_T y|\leq\nu_E|\Delta_T\tau|,
 \qquad \nu_E=\sqrt{\det\sigma_E}\leq\sqrt{D_K}.
 \label{eq:uv_one_mode_noise_bound}
\end{equation}
Boundedness of $y$ also controls $|\Delta_T\det Y|=|\Delta_T(y^2)|$. Rank information needed for the full classification under Gaussian unitaries is described in Appendix~\ref{app:gaussian}.

Define the limiting covariance first in the free interaction picture and then in the original rescaled quadratures by
\begin{align}
 \bar\sigma_\infty(x)
 &\equiv\mathsf U_{\rm BS}(x)F(x)
 \frac{\Id_4}{2}
 F(x)^\transpose\mathsf U_{\rm BS}^\transpose(x),
 \nonumber\\
 \sigma_\infty(x)
 &\equiv\mathsf U_0(x)\bar\sigma_\infty(x)\mathsf U_0^\transpose(x).
 \label{eq:state_uv_limit}
\end{align}
Write $\bar\sigma_{\rm in}(x_0)=\Id_4/2+\delta\bar\sigma_{\rm in}(x_0)$.  The factorization in \cref{eq:dressed_propagator,eq:covariance_pictures} gives
\begin{align}
 \bar\sigma(x;x_0)={}&
 \mathsf U_{\rm BS}(x)\widehat{\mathsf S}(x,x_0)\mathsf U_{\rm BS}^{-1}(x_0)
 \nonumber\\[-1mm]
 &\times
 \left(\frac{\Id_4}{2}+\delta\bar\sigma_{\rm in}(x_0)\right)
 \mathsf U_{\rm BS}^{-\transpose}(x_0)
 \nonumber\\[-1mm]
 &\times
 \widehat{\mathsf S}^{\transpose}(x,x_0)\mathsf U_{\rm BS}^{\transpose}(x).
 \label{eq:state_factorization_proof}
\end{align}
The curvature--entropy rotation is orthogonal and leaves $\Id_4/2$ invariant. Subtracting the limiting covariance in \cref{eq:state_uv_limit}, we control the difference using \cref{eq:dressed_convergence} and the uniform bounds on quadratic products of propagators over $I\times K$. Orthogonal conjugation by $\mathsf U_0(x)$ preserves this estimate, establishing \cref{eq:state_uv_bound} in the original rescaled quadratures.

For the entropy marginal prepared from the coupled Bunch--Davies state, define the change in its symplectic eigenvalue over one logarithmic period by
\begin{equation}
 \epsilon_E(x_0)
 =|\nu_E^{\rm marg}(x_0\e^T)-\nu_E^{\rm marg}(x_0)|.
 \label{eq:physical_environment_tail_main}
\end{equation}
For this marginal, set $\epsilon_{\rm BD}(x_0)=\|\sigma_{\rm BD}(x_0)-\Id_4/2\|$ and let $C_{SE}(x_0)$ be the curvature--entropy cross covariance of the same joint state. The pure joint Gaussian state satisfies $\det\sigma_E^{\rm marg}+\det C_{SE}=1/4$. The entropy marginal satisfies the uncertainty relation $\nu_E^{\rm marg}\geq1/2$. Hence $0\leq\nu_E^{\rm marg}-1/2\leq|\det C_{SE}|\leq\|C_{SE}\|^2\leq\epsilon_{\rm BD}^2$, and
\begin{align}
 0\leq\nu_E^{\rm marg}(x_0)-1/2&\leq \epsilon_{\rm BD}(x_0)^2,\\
 \epsilon_E(x_0)&\leq\max\{\epsilon_{\rm BD}(x_0)^2,\epsilon_{\rm BD}(x_0\e^T)^2\}.
 \label{eq:preparation_entropy_tail}
\end{align}

To estimate the change in the invariants of $\Phi^{\rm marg}$, set $x_1=x_0$ and $x_2=x_0\e^T$ and write $\tau_j=\tau(x;x_j)$ and $\nu_j=\nu_E^{\rm marg}(x_j)$. Applying $y=\nu_E|1-\tau|$ at these two initial values gives
\begin{equation}
 \left|\nu_2|1-\tau_2|-\nu_1|1-\tau_1|\right|
 \leq \nu_2|\tau_2-\tau_1|
 +|1-\tau_1||\nu_2-\nu_1|.
 \label{eq:physical_tail_proof}
\end{equation}
Using \cref{eq:uv_one_period_main,eq:physical_environment_tail_main} and the boundedness of $\nu_j$ and $\tau_j$, we obtain
\begin{equation}
 \begin{aligned}
 &|\tau(x;x_0\e^T)-\tau(x;x_0)|\\[-0.3ex]
 &\quad+|y^{\rm marg}(x;x_0\e^T)-y^{\rm marg}(x;x_0)|\\[-0.3ex]
 &\qquad\leq C'[\epsilon_{\rm UV}(x_0)+\epsilon_E(x_0)],
 \end{aligned}
 \label{eq:uv_marginal_environment_main}
\end{equation}
For each background and fixed $x$, $C'$ is independent of $x_0$ above a fixed threshold.

For the constant-turn Mukhanov--Sasaki generator \eqref{eq:ms_generator}, the oscillatory entries of the transformed generator reduce to finite sums of
\begin{equation}
 \frac{\e^{\pm2\ii u}u^{\ii\beta}}{u}
 \label{eq:ms_oscillatory_tail}
\end{equation}
with real $\beta$ uniformly bounded on compact sets of model parameters. Integration by parts gives
\begin{equation}
 \int_{x_0}^{\infty}\e^{\pm2\ii u}u^{\ii\beta-1}\,\dd u
 =-\frac{\e^{\pm2\ii x_0}x_0^{\ii\beta-1}}{\pm2\ii}
 +\order(x_0^{-2}),
 \label{eq:oscillatory_boundary_sign}
\end{equation}
uniformly for $\beta$ in a bounded set.  Thus $\epsilon_{\rm osc}(x_0)=\order(x_0^{-1})$ uniformly.

For this generator, $r(u)=r_\infty$, so $\epsilon_{\rm turn}(x_0)=0$. The remainder satisfies $\mathsf K_{\rm rem}^{\rm rot}(u)=\order(u^{-2})$, hence $\epsilon_{\rm rem}(x_0)=\order(x_0^{-1})$. The oscillatory estimate then implies $\epsilon_{\rm UV}(x_0)=\order(x_0^{-1})$.

In particular, the estimates $\mathsf P_{\rm rot}(u)=\order(u^{-1})$, $\mathsf K_{\rm osc}^{\rm rot}(u)=\order(u^{-1})$, and the remainder bound imply $\|\mathsf L(u)\|=\order(u^{-2})$ through \cref{eq:near_identity_generator}. Hence $\int_{x_0}^\infty\|\mathsf L(u)\|\,\dd u=\order(x_0^{-1})$.

Equation~\eqref{eq:integrable_tail_estimate}, the identity $F=(\Id_4-\mathsf P_{\rm rot})\mathsf Z_\infty$, and the inverse estimate above imply $F(x_0)^{\pm1}=\Id_4+\order(x_0^{-1})$. The factorization \eqref{eq:normalized_fundamental_factorization} then yields $\|\widehat{\mathsf S}(x,x_0)-F(x)\|=\order(x_0^{-1})$, uniformly for $x\in I$ and parameters in a compact set. Applying the preceding arguments for the covariance and channel invariants establishes the rates in Theorem~\ref{thm:uv_state_channel}.

Let $\mathsf F_{\rm BD}(x)$ be the $4\times2$ matrix of positive-frequency solutions of \cref{eq:ms_generator}.  We use the symplectic normalization
\begin{equation}
 \mathsf F_{\rm BD}^{\dagger}\Omega_4\mathsf F_{\rm BD}=-\ii\Id_2,
 \qquad
 \mathsf F_{\rm BD}^{\transpose}\Omega_4\mathsf F_{\rm BD}=0.
 \label{eq:bd_symplectic_normalization}
\end{equation}
Define
\begin{equation}
 \widehat{\mathsf F}_{\rm BD}(x)
 =\mathsf U_{\rm BS}^{-1}(x)\mathsf U_0^{-1}(x)
  \mathsf F_{\rm BD}(x).
 \label{eq:bd_dressed_mode_matrix}
\end{equation}
At $x=\infty$, the positive-frequency condition fixes
\begin{equation}
 \mathsf F_+=\frac1{\sqrt2}
 \begin{pmatrix}
  1&0\\[-0.3ex]
  -\ii&0\\[-0.3ex]
  0&1\\[-0.3ex]
  0&-\ii
 \end{pmatrix},
 \qquad
 \operatorname{Re}(\mathsf F_+\mathsf F_+^\dagger)=\frac12\Id_4.
 \label{eq:free_positive_frequency_matrix}
\end{equation}
In terms of the normalized fundamental matrix, the positive-frequency solutions satisfy
\begin{equation}
 \widehat{\mathsf F}_{\rm BD}(x_0)=F(x_0)\mathsf F_+.
 \label{eq:bd_mode_volterra}
\end{equation}
The direct $\order(x_0^{-1})$ estimate for $F(x_0)-\Id_4$ therefore implies
\begin{equation}
 \left\|\widehat{\mathsf F}_{\rm BD}(x_0)-\mathsf F_+\right\|
 \leq\frac{C}{x_0}
 \label{eq:bd_mode_rate}
\end{equation}
for a constant $C$ independent of sufficiently large $x_0$, uniformly on the compact parameter set. The orthogonality of $\mathsf U_0$ and $\mathsf U_{\rm BS}$ then implies
\begin{align}
 \left\|\sigma_{\rm BD}(x_0)-\frac12\Id_4\right\|
 &=\left\|\operatorname{Re}\!
 [\widehat{\mathsf F}_{\rm BD}(x_0)
  \widehat{\mathsf F}_{\rm BD}^\dagger(x_0)]
  -\frac12\Id_4\right\|
 \nonumber\\[-0.3ex]
 &\leq\frac{C_{\rm BD}}{x_0}.
 \label{eq:bd_tail_rate_proof}
\end{align}
Thus $\epsilon_{\rm BD}(x_0)=\order(x_0^{-1})$. The symplectic eigenvalue satisfies $0\leq\nu_E^{\rm marg}(x_0)-1/2\leq C_{\rm BD}^2/x_0^2$, and $\epsilon_E(x_0)\leq C_{\rm BD}^2/x_0^2$, by the pure-state estimate \eqref{eq:preparation_entropy_tail}. Substituting these estimates into \cref{eq:physical_tail_proof} establishes the $\order(x_0^{-1})$ bound on the invariants of $\Phi^{\rm marg}$.
The exact covariance is
\begin{equation}
 \sigma_{\rm BD}(x)=\operatorname{Re}
 [\mathsf F_{\rm BD}(x)\mathsf F_{\rm BD}(x)^\dagger]
 =\sigma_\infty(x).
 \label{eq:exact_bd_covariance}
\end{equation}
Indeed, \cref{eq:bd_mode_volterra,eq:normalized_fundamental_factorization} imply $\mathsf S(x,x_0)\mathsf F_{\rm BD}(x_0)=\mathsf F_{\rm BD}(x)$ after restoring the free and beam splitter rotations.  Forming the covariance as in \cref{eq:exact_bd_covariance} proves \cref{eq:exact_bd_surface_consistency}.  The family of initial covariances $\sigma_{\rm in}(x_0)=\Id_4/2$ differs from this exact trajectory at finite $x_0$ and converges to it by \cref{eq:uv_constant_state}.

The factor $\mathsf U_0(x_0)$ in \cref{eq:raw_to_interaction} retains rapid free rotations as $x_0\to\infty$. Local curvature and entropy \mbox{rotations} leave $(\tau,y)$ unchanged, so the logarithmic periodicity concerns these invariants. The entries of the original propagator also contain the free phases.

Fix any nonzero constant coupling $r$ and a finite bare mass ratio in \cref{eq:ms_generator}.  For this family, the distance $d(x)=\|F(x)-\Id_4\|$ tends to zero by the estimates above.  Write $\phi=\Theta(x_0)-\Theta(x)$ for the angle accumulated between the initial and observation times.  After removing local free rotations, the asymptotic phase family is
\begin{equation}
 \mathsf M_x(\phi)
 =\e^{\Theta(x)\mathsf K_{\rm BS}}F(x)
  \e^{-[\Theta(x)+\phi]\mathsf K_{\rm BS}}.
 \label{eq:asymptotic_phase_family}
\end{equation}
Orthogonality gives, uniformly in $\phi$,
\begin{equation}
 \|\mathsf M_x(\phi)-\e^{-\phi\mathsf K_{\rm BS}}\|\leq d(x).
 \label{eq:phase_family_comparison}
\end{equation}
The upper-left block of $\e^{-\phi\mathsf K_{\rm BS}}$ is $\cos\phi\,\Id_2$.  Thus the curvature block $A_x(0)$ differs from $\Id_2$ by norm at most $d(x)$, and $\|A_x(\pi/2)\|\leq d(x)$.  If $d(x)<1$, the straight path from $\Id_2$ to $A_x(0)$ is nonsingular, so its determinant is positive and its singular values are at least $1-d(x)$.  Hence
\begin{equation}
 \det A_x(0)\geq[1-d(x)]^2,\quad
 |\det A_x(\pi/2)|\leq d(x)^2.
 \label{eq:phase_determinant_bounds}
\end{equation}
Fix $x>0$ such that $d(x)<1/2$.  Subtraction proves \cref{eq:nontrivial_orbit_main}.  To specify the two sequences of initial values, set
\begin{equation}
 x_{0,j}^{(\phi)}
 =x\exp\!\left[\frac{2}{r}
       \bigl(\phi+j\pi\,\sgn r\bigr)\right],
 \qquad \phi\in\{0,\pi/2\}.
 \label{eq:phase_subsequences}
\end{equation}
Both sequences tend to infinity as $j\to\infty$ and exceed $x$ for sufficiently large $j$. The possible factor $(-1)^j$ in the response block leaves its determinant invariant. The convergence of the transformed propagator implies that $\tau(x;x_{0,j}^{(\phi)})$ tends to $\det A_x(\phi)$. The two subsequences therefore have different limits for the channel invariants and admit no common Gaussian-channel limit. The corresponding evolved covariances approach the same limit by \cref{eq:uv_constant_state}. The invariant period in the beam-splitter angle $\phi$ is $\pi$. The plotted phase $\varphi$ in Fig.~\ref{fig:state_process} is twice this angle up to a fixed origin.

Figure~\ref{fig:state_process} illustrates this periodic response.

For constant $0\leq\epsilon<1$, $\mathcal H=-\alpha/\eta$ with $\alpha=(1-\epsilon)^{-1}$.  Thus $x^{-1}\mapsto\alpha x^{-1}$ and $(M_s^2/H^2)x^{-2}\mapsto\alpha^2(M_s^2/H^2)x^{-2}$.  For constant nonzero $r$, the resonant phase and invariant period become
\begin{equation}
 \Theta_\epsilon(x_0;x)=\frac{\alpha r}{2}\ln\frac{x_0}{x},
 \qquad T_\epsilon=\frac{2\pi}{\alpha|r|}=(1-\epsilon)T_0,
 \label{eq:slow_roll_resonant_phase}
\end{equation}
where $T_0=2\pi/|r|$.  The difference from the de Sitter phase is
\begin{equation}
 \Theta_\epsilon-\Theta_0
 =\frac{(\alpha-1)r}{2}\ln\frac{x_0}{x}.
 \label{eq:slow_roll_phase_difference}
\end{equation}
The difference grows logarithmically over an unbounded ultraviolet interval. Using the full corrected phase removes this secular term. For each fixed $\epsilon$, the rescaled coefficients have the same oscillatory and integrable tail structure, including $\|\mathsf L(u)\|=\order(u^{-2})$. The same estimate of the integral tail therefore applies with resonant coupling $\alpha r$ and period $T_\epsilon$. The Lean formalization and Theorem~\ref{thm:sech_modulation} use the de Sitter generator \eqref{eq:ms_generator}.

\FloatBarrier

\subsection{Explicit channel limits and a thermal probe}
\label{app:uv_memory}

Fix the phase origin $x_*=x$ in both free and beam-splitter rotations. Then $\mathsf U_0(x)=\mathsf U_{\rm BS}(x)=\Id_4$, and the normalized matrix $F(x)$ is symplectic. We adjust the sequences $x_{0,j}^{(\phi)}$ in \cref{eq:phase_subsequences} to fix the free phase as well. For $\phi\in\{0,\pi/2\}$ and positive integers $j$, set
\begin{equation}
 \widehat{x}_{0,j}^{(\phi)}
 =x+\pi j+2\pi\left\lfloor
       \frac{x_{0,j}^{(\phi)}-x-\pi j}{2\pi}+\frac12
       \right\rfloor.
 \label{eq:uv_phase_locked_sequences}
\end{equation}
Rounding changes each preparation time by at most $\pi$ and gives $\mathsf U_0(\widehat{x}_{0,j}^{(\phi)})=(-1)^j\Id_4$. Both adjusted sequences tend to infinity, and
\[
 \frac r2\ln\frac{\widehat{x}_{0,j}^{(\phi)}}x
 =\phi+\pi j\,\sgn r+\order\!\left((\widehat{x}_{0,j}^{(\phi)})^{-1}\right).
\]
The factors $(-1)^j$ from the beam-splitter and free rotations cancel. The exact factorization of the propagator therefore gives
\begin{equation}
 \mathsf S(x,\widehat{x}_{0,j}^{(\phi)})
 =F(x)\e^{-\phi\mathsf K_{\rm BS}}
  +\order\!\left((\widehat{x}_{0,j}^{(\phi)})^{-1}\right).
 \label{eq:uv_full_channel_subsequences}
\end{equation}
Write $F(x)=\left(\begin{smallmatrix}A&B\\C&D\end{smallmatrix}\right)$. The curvature blocks are $(A,B)$ at $\phi=0$ and $(B,-A)$ at $\phi=\pi/2$. A fixed vacuum entropy preparation then gives \cref{eq:uv_limiting_channels}. These limiting symplectic dilations define physical Gaussian channels.

The same thermal input with covariance $(n+1/2)\Id_2$ gives \cref{eq:uv_thermal_covariance_gap}. The estimate $\|F(x)-\Id_4\|=d(x)<1/2$ implies
\[
 AA^\transpose\succeq[1-d(x)]^2\Id_2,
 \qquad
 BB^\transpose\preceq d(x)^2\Id_2.
\]
Their difference is at least $[1-2d(x)]\Id_2$. For any unit quadrature direction, the larger variance exceeds the smaller one by at least $n[1-2d(x)]$, and the smaller variance is at most
\[
 \frac{[1+d(x)]^2}{2}
       +\left(n+\frac12\right)d(x)^2.
\]
Thus
\begin{equation}
 \kappa\geq1+
 \frac{n[1-2d(x)]}
 {\tfrac12[1+d(x)]^2+(n+\tfrac12)d(x)^2}>1.
 \label{eq:uv_variance_ratio_bound}
\end{equation}
For $n=1$ and $d(x)\leq1/4$, this yields $\kappa\geq11/7$.

The centered normal densities with variances $v_0>v_1$ intersect at $q_\zeta=\pm a$, where
\[
 a^2=\frac{v_0v_1\ln(v_0/v_1)}{v_0-v_1}.
\]
The optimal decision rule for the quadrature measurement assigns $|q_\zeta|<a$ to the narrower distribution and $|q_\zeta|\geq a$ to the broader one. Integrating the difference of the densities over these regions yields \cref{eq:uv_homodyne_distance}, which increases with $\kappa$. Combining this expression with \cref{eq:uv_variance_ratio_bound} establishes a strictly positive lower bound on output distinguishability. Along either adjusted sequence, the variance errors are $\order((\widehat{x}_{0,j}^{(\phi)})^{-1})$. By continuity of the normal distributions, the homodyne distance approaches the same positive limit at fixed excitation energy $nk$ with respect to the conformal-time oscillator Hamiltonian.

For the numerical values in Sec.~\ref{sec:uv_memory}, we integrate \cref{eq:ms_generator} with the eighth-order explicit Runge--Kutta method DOP853. Matrix inversion gives the propagator from each preparation time to the observation time. Tightening the integration tolerances changes the homodyne distances for the two preparation pairs by less than $10^{-8}$. The numerical estimate of the channel limits along the two preparation sequences gives $D_{\rm hom}\simeq0.259$. Results at finite preparation times are obtained directly from the computed propagators. The repository's \href{https://github.com/IKEDAKAZUKI/Inflation/blob/HEAD/docs/Numerics.md}{numerical methods guide} describes the available code and data, computational settings, and convergence checks.

\subsection{Numerical evaluation of the ultraviolet response}
\label{app:uv_numerics}

We integrate the full $4\times4$ fundamental matrix of \mbox{\cref{eq:ms_generator}} with DOP853. For a common reference point $x_*$, we obtain each propagator from $\mathsf S(x_{\rm late},x_{\rm feat})=\mathsf S(x_{\rm late},x_*)\mathsf S(x_{\rm feat},x_*)^{-1}$. The curvature response vectors give $f$ and $A_f$ through \cref{eq:feature_signal,eq:Af_single}.

For Fig.~\ref{fig:state_process}(a), evolution from an earlier vacuum preparation approximates the ultraviolet limiting covariance. In panel (b), we fit one logarithmic period to $\{1,\cos\varphi,\sin\varphi,x_0^{-1}\}$. Repeating this fit at earlier preparation times assesses the correction from finite $x_0$.

For Fig.~\ref{fig:response}(a), we sample $f$ logarithmically and fit to $\{1,\cos(r\ln x_{\rm feat}),\sin(r\ln x_{\rm feat}),x_{\rm feat}^{-1}\}$. The dashed curve shows the harmonic part. A fit restricted to larger feature scales tests the sensitivity to the fitting range. For panel (b), we approximate $\sigma_{\rm BD}(x_{\rm feat})$ by evolving the joint vacuum from an earlier time and evaluate the first-order coefficient in \cref{eq:feature_exact} over the displayed interval. The error due to finite initialization is controlled by \cref{eq:uv_constant_state}.

To fit the signal maxima, we use the coupling and mass of Fig.~\ref{fig:response}(a,b) and $x_{\rm late}=10^{-3}$. In windows of length $\pi$, we assign the maximum of the absolute first-order coefficient $|-2\alpha_p b_{\rm feat}/V_\zeta|$ to the window midpoint and fit these values to $\{1,\cos(r\ln x_{\rm feat}),\sin(r\ln x_{\rm feat})\}$. The fitted mean, amplitude, and maximum absolute residual are approximately $0.5$, $0.04$, and $10^{-3}$, respectively. Preparing $\Id_4/2$ directly at the feature scale changes the fitted amplitude by less than $1\%$.

Finite sampling, initialization errors, and analytic $\order(x_{\rm feat}^{-1})$ ultraviolet corrections affect the estimated peak heights. The theoretical mean $\bar f=1/2$ in \cref{eq:feature_uv_envelope} describes the leading ultraviolet behavior of $f$ at fixed $x_{\rm late}>0$.

Figure~\ref{fig:response}(c) evaluates \cref{eq:Af_single} at $x_{\rm feat}=2000$ across the displayed couplings and masses. The criterion
\[
 \bigl|A_f(10^{-2},x_{\rm feat})-A_f(10^{-3},x_{\rm feat})\bigr|<10^{-3}
\]
measures the absolute change between two observation times. Filled and open symbols indicate whether this condition holds. The error relative to the iterated limit in \cref{eq:sech_law} is bounded by \cref{eq:sech_finite_scale_bound}, at fixed model parameters and $0<\gamma<\delta$.

\subsection{Finite scales and experimental resolution}
\label{app:modulation_regime}

For the common observation time in \cref{eq:feature_common_observation}, the right-hand side of \cref{eq:sech_finite_scale_bound} is bounded over the entire interval by $C_1/x_{\min}+C_2(\e^{-\Delta N}x_{\max})^\gamma$. This proves \cref{eq:feature_uniform_accuracy}. For example, allocating half the allowed error to each term requires
\begin{equation}
 \begin{aligned}
 x_{\min}&\geq 2C_1/\varepsilon_A,\\
 \Delta N&\geq\ln x_{\max}
 +\gamma^{-1}\ln(2C_2/\varepsilon_A),
 \end{aligned}
 \label{eq:feature_convergence_allocation}
\end{equation}
provided the scale thresholds in the finite-scale estimate are satisfied. The corresponding condition is omitted when its constant vanishes. Equation~\eqref{eq:feature_period_contrast} follows from $|r|\geq2\pi n_{\rm per}/\ln(x_{\max}/x_{\min})$ and the monotonic decrease of $\operatorname{sech}(\pi|r|/2)$ for $|r|>0$. Requiring a minimum relative contrast $a_{\min}\in(0,1)$ gives the interval
\begin{equation}
 \frac{2\pi n_{\rm per}}{\ln(x_{\max}/x_{\min})}
 \leq |r|\leq\frac{2}{\pi}\operatorname{arcosh}(a_{\min}^{-1}).
 \label{eq:feature_turn_interval}
\end{equation}
The period and amplitude requirements are compatible when the upper bound is at least as large as the lower bound. To include the finite-scale error in the required modulation amplitude, replace $a_{\min}$ with $a_{\min}+\varepsilon_A<1$.

For fixed $\lambda$, the strength satisfies $|g(k_{\max})|=|g(k_{\min})|x_{\min}/x_{\max}$. The period requirement bounds this ratio by $\exp(-2\pi n_{\rm per}/|r|)$ and proves \cref{eq:feature_absolute_period_bound}. The logarithmic derivative of its turn-dependent factor vanishes at the unique positive solution of
\begin{equation}
 |r|^2\tanh(\pi|r|/2)=4n_{\rm per}.
 \label{eq:feature_optimal_turn}
\end{equation}
Uniqueness follows because the left-hand side is strictly increasing for $|r|>0$. The factor tends to zero as $|r|\to0$ and $|r|\to\infty$, so the stationary point is its global maximum. For one and two periods the respective maximizing couplings are $|r|\simeq2.00$ and $2.83$. Finite observational windows or further physical restrictions on the turn rate can only reduce these leading-order maxima.

The numerical example in Sec.~\ref{sec:modulation_regime} uses DOP853 for the generator \eqref{eq:ms_generator}. We construct a basis of classical solutions by setting the fundamental matrix to $\Id_4$ at a common reference point and integrating towards the ultraviolet and the late-time endpoint. The propagator follows from the matrix factorization used for Fig.~\ref{fig:response}. Before evaluating \cref{eq:Af_single}, we multiply its first row by $x_{\rm late}$ to reduce its magnitude. This common factor cancels from the amplitude ratio. Logarithmic sampling over the benchmark interval is supplemented by denser sampling near its lower boundary, where the rapidly oscillating finite-scale correction is largest.

The largest sampled error $|2A_f-a_\infty(r)|$ is approximately $0.018$, or $9.4\%$ of the asymptotic amplitude, and occurs near the lower boundary of the feature interval. Tightening the integration tolerances changes $2A_f$ by less than $10^{-10}$ on the grid. Advancing the common observation time by $\ln 10$ e-folds changes $2A_f$ by less than $3\times10^{-5}$. These numerical checks complement the uniform analytic bound.

We fit $f$ on the logarithmic grid by least squares, using the functions $1$, $\cos(r\ln x_{\rm feat})$, and $\sin(r\ln x_{\rm feat})$. The fitted mean is approximately $0.500$, twice the harmonic amplitude is $0.188$, and the maximum residual in $f$ is $0.0051$. The fit averages over the rapid oscillations in the finite-scale correction.

The rapid oscillation in the feature response also constrains a physical measurement. At leading ultraviolet order its phase is $2x_{\rm feat}$ plus a slowly varying term. Replacing the impulse by a normalized Gaussian in conformal time with rms duration $\Delta\eta$ multiplies the linear oscillatory response by $\exp[-2(k\Delta\eta)^2]$, to leading order in the variation of the background during the feature. This factor is the Fourier transform of the Gaussian at frequency $2k$. With $a_{\rm feat}$ the scale factor at the feature and $\Delta t=a_{\rm feat}\Delta\eta$, one has $k\Delta\eta=x_{\rm feat}H\Delta t$ in de Sitter space. The numerical example with $H\Delta t=10^{-5}$ retains at least $\exp(-0.02)\simeq0.98$ of the oscillation amplitude. A model that includes the nonlinear interactions must support the required feature duration and energy injection consistently with the assumed background.

A narrow Gaussian averaging window in $\ln k$ with rms width $\sigma_{\ln k}$ likewise suppresses the leading oscillatory response by $\exp[-2x_{\rm feat}^2\sigma_{\ln k}^2]$. This estimate uses the local linearization of the phase across the window. Retaining $90\%$ of the oscillation amplitude at $x_{\rm feat}=10^4$ requires $\sigma_{\ln k}\leq10^{-4}\sqrt{-\ln(0.9)/2}\simeq2.3\times10^{-5}$. A likelihood analysis should use the survey's transfer kernel in place of this illustrative Gaussian window.

\section{Covariant derivation of the coupled Mukhanov--Sasaki action}
\label{app:covariant_action}

\subsection{Local background and quadratic action}

In tubular coordinates around the background trajectory, the metric and local potential are
\begin{equation}
 \dd\ell^2=[1-\kappa(\phi_\parallel)s]^2\dd\phi_\parallel^2+\dd s^2,
 \label{eq:tubular_metric}
\end{equation}
\begin{equation}
 V=V_0(\phi_\parallel)+V_1(\phi_\parallel)s+\frac12V_2(\phi_\parallel)s^2.
 \label{eq:local_potential}
\end{equation}
The trajectory lies at $s=0$ and has signed curvature $\kappa=r/(2u)$. The coefficients
\begin{align}
 V_0&=(3-\epsilon)M_{\rm Pl}^2H^2,
 &V_1&=-\frac12uH^2r,
 \nonumber\\
 V_2&=H^2\left[\left(\frac{m_{\rm bare}}H\right)^2+\frac{r^2}{4}\right]
 \label{eq:potential_coefficients}
\end{align}
realize the background \eqref{eq:background_trajectory} and the turn profile \eqref{eq:finite_turn_profile}.

For the metric in \cref{eq:tubular_metric}, the Christoffel symbol satisfies $\Gamma^s_{\phi_\parallel\phi_\parallel}=\kappa$ on $s=0$.  The normal acceleration $\kappa u^2H^2$ is canceled by $V_1$, while $V_{0,\phi_\parallel}=-u(3-\epsilon)H^2$ solves the tangential equation.

Solving the lapse and shift constraints for two canonical fields in a flat target space and decomposing into adiabatic and entropic perturbations yields, for each real Fourier sector,
\begin{align}
 S_2=\frac12\int\!\dd\eta\,\bigg\{&z^2
 \left(\zeta'+\frac{a\varrho}{\sqrt{2\epsilon}M_{\rm Pl}}Q_s\right)^2
 -z^2k^2\zeta^2
 \nonumber\\
 &+a^2\left[(Q_s')^2-(k^2+a^2M_s^2)Q_s^2\right]\bigg\},
 \label{eq:covariant_reduced_action}
\end{align}
where $z=a\sqrt{2\epsilon}M_{\rm Pl}$ and $\varrho=2\omega_{\rm turn}$ in our convention.  Constant $\epsilon$ implies $z'/z=\mathcal H$.  Here $M_s^2=m_{\rm bare}^2+\varrho^2$ is the mass coefficient outside the completed square.  Expanding that square adds $a^4\varrho^2Q_s^2$, leaving the bare mass coefficient $M_s^2-\varrho^2=m_{\rm bare}^2$.  Substitution of $v_\zeta=z\zeta$ and $v_s=aQ_s$ yields \cref{eq:coupled_ms_action}.  With $\varrho=0$ and $Q_s=0$, integration by parts recovers the single-field Mukhanov--Sasaki action \cref{eq:single_ms_action}.

Differentiating the Lagrangian in \cref{eq:coupled_ms_action} with respect to the field velocities $v_\zeta'$ and $v_s'$ gives the canonical momenta in \cref{eq:ms_canonical_momenta}. Its Legendre transform is the Hamiltonian in \cref{eq:coupled_ms_hamiltonian}.
After the rescaling $q_\zeta=\sqrt{k}v_\zeta$, $p_\zeta=\pi_\zeta/\sqrt{k}$ and the corresponding rescaling of the entropy pair, the identities $\dd/\dd x=-k^{-1}\dd/\dd\eta$, $aH/k=[(1-\epsilon)x]^{-1}$, and $a\varrho/k=r[(1-\epsilon)x]^{-1}$ yield the dimensionless generator $\Omega_4\mathsf H_x$ in \cref{eq:finite_turn_hamiltonian}.  Differentiating the momenta in \cref{eq:ms_canonical_momenta} produces the $r'$ and $\mathcal H'$ terms in the second-order equations.

\subsection{Smooth global completion}

The local reconstruction in \cref{eq:tubular_metric,eq:local_potential} can be embedded in a globally regular model while preserving the background and its linear perturbations on the interval used in the calculation.  Choose a tubular neighborhood $U_{\rm in}$ whose closure lies in a larger neighborhood $U_{\rm out}$ around the finite trajectory segment.  Let $\chi(\phi_\parallel,s)$ be a smooth bump function that equals one on $U_{\rm in}$ and vanishes outside $U_{\rm out}$.  The extended metric is
\begin{equation}
 \dd\ell^2=(1-\chi\kappa s)^2\dd\phi_\parallel^2+\dd s^2,
 \label{eq:global_metric_completion}
\end{equation}
and the potential interpolates smoothly between \cref{eq:local_potential} in $U_{\rm in}$ and a smooth potential bounded from below outside $U_{\rm out}$.  The tube can be chosen so that $1-\chi\kappa s>1/2$.  Near the trajectory, the extended metric and potential agree with the local construction, including all derivatives entering the quadratic action.

\subsection{Consistency with the covariant multifield equations}
\label{app:mass_check}

The following relations fix the mass conventions used in the finite-turn model. Let $\omega_{\rm turn}=\kappa\dot\phi_\parallel=rH/2$ and let $N^a$ be the unit normal to the trajectory. The covariant Hessian is $V_{;NN}=N^aN^b\nabla_a\nabla_bV$. Since $\Gamma^{\phi_\parallel}_{ss}=\Gamma^s_{ss}=0$, it equals $V_2$ on $s=0$. The metric \eqref{eq:tubular_metric} is locally a flat plane in curvilinear coordinates, so its field-space scalar curvature vanishes. For this locally flat model, the entropy-mass coefficient in the action with an explicit derivative coupling is
\begin{equation}
 m_{\rm bare}^2=V_{;NN}-\omega_{\rm turn}^2.
 \label{eq:entropy_mass_action_convention}
\end{equation}
In the adiabatic heavy-field regime, integrating out the entropy mode gives the effective sound speed $c_s$ of the curvature perturbation through $c_s^{-2}=1+4\omega_{\rm turn}^2/m_{\rm bare}^2$ \cite{Achucarro:2010heavy}. Completing the square in \cref{eq:covariant_reduced_action} gives
\begin{equation}
 M_s^2=m_{\rm bare}^2+4\omega_{\rm turn}^2=V_{;NN}+3\omega_{\rm turn}^2.
 \label{eq:entropy_mass_superhorizon_convention}
\end{equation}
The same $M_s^2$ governs the superhorizon entropy equation \cite{Gordon:2000hv}.

\subsection{Numerical evolution of the finite turn}
\label{app:finite_turn_numerics}

For the finite-turn profile, $r(x)=\order(x^{-p})$ in the ultraviolet, where $p=2/[w(1-\epsilon)]$. For the parameters in Fig.~\ref{fig:finite_turn}, $p>1$, so the mixing term $r(x)/x$ is absolutely integrable and contributes a correction smaller than $x_i^{-1}$. The leading correction to the free ultraviolet covariance is $\order(x_i^{-1})$. The covariance estimate derived from the Volterra equation in Appendix~\ref{app:uv} applies with the asymptotic beam-splitter rotation equal to the identity and yields the error due to initialization at $x_i$ quoted in Sec.~\ref{sec:finite_turn}.

For the benchmark trajectory, we integrate the fundamental matrix generated by \cref{eq:finite_turn_hamiltonian} with DOP853. The continuously evolved covariance starts at $\Id_4/2$ at $x_i$. At $x_\Lambda$, its entropy marginal fixes the environment state of the channel $\Phi_N$ defined in Sec.~\ref{sec:finite_turn}. To obtain the channel output compared in \cref{fig:finite_turn}(b), we keep the curvature covariance at this time and discard its correlations with the entropy mode. We then propagate both the original joint covariance and the covariance with its curvature--entropy cross blocks set to zero to $N_f$.

The two purity curves in \cref{fig:finite_turn}(b) agree to within $5\times10^{-4}$ on the sampled trajectory. A small increase in the channel output purity precedes the decrease through the EB interval discussed in the main text.

For Fig.~\ref{fig:finite_turn}(e), order the modes as $S,E,R$ and use the
initial covariance
\begin{equation}
 \begin{gathered}
 V_{SER}(N_\Lambda)=
 \begin{pmatrix}
  v\Id_2&0&c_nZ\\
  0&\sigma_E(N_\Lambda)&0\\
  c_nZ&0&v\Id_2
 \end{pmatrix},\\
 v=n+\tfrac12,\quad c_n=\sqrt{n(n+1)},\quad
 Z=\diag(1,-1).
 \end{gathered}
 \label{eq:reference_three_mode_input}
\end{equation}
Here $\sigma_E(N_\Lambda)$ is the same entropy marginal that defines
$\Phi_N$. Its symplectic eigenvalue satisfies
$\nu_E-\tfrac12\simeq2.7\times10^{-7}$ for the benchmark parameters.
The full evolution is
\begin{equation}
 \begin{aligned}
 V_{SER}(N)&=\mathcal S_N V_{SER}(N_\Lambda)\mathcal S_N^\transpose,\\
 \mathcal S_N&=\mathsf S(N,N_\Lambda)\oplus\Id_2.
 \end{aligned}
 \label{eq:reference_three_mode_evolution}
\end{equation}
The $SR$ and $ER$ reduced covariances are the corresponding principal submatrices of $V_{SER}(N)$.
For each displayed bipartition, we reverse the momentum of $R$ and
evaluate
\begin{equation}
 E_{\mathcal N}=\sum_j\max\{0,-\ln(2\widetilde\nu_j)\},
 \label{eq:reference_multimode_negativity}
\end{equation}
where $\widetilde\nu_j$ are the symplectic eigenvalues of the partially
transposed covariance. This reduces to \cref{eq:logarithmic_negativity}
for the two-mode marginals. The unitary on $SE$ preserves the trace norm of the state after partial
transposition of $R$, which proves \cref{eq:reference_total_entanglement}
for the mixed entropy preparation used here.

The channel from the initial curvature mode to the final entropy mode
has response $C$ and noise $D\sigma_E(N_\Lambda)D^\transpose$, using
the blocks in \cref{eq:symplectic_blocks}. Symplecticity gives
\begin{equation}
 \tau_E=\det C=1-\tau,
 \qquad y_E=\nu_E|\det D|=\nu_E|\tau|.
 \label{eq:entropy_output_invariants}
\end{equation}
During $\tau\leq0$, this map preserves TMSV entanglement whenever
$(\nu_E-\tfrac12)|\tau|<1$, by
\cref{eq:cp_eb_scalar,eq:finite_energy_eb_equivalence}.
The benchmark satisfies this inequality throughout the sampled EB
interval, providing a channel criterion for the positive entropy--reference
negativity in Fig.~\ref{fig:finite_turn}(e).

Large local squeezing at late times makes direct covariance
products poorly conditioned. Before forming those products, we remove
local output squeezing by a symplectic change of coordinates.
For a two-row block of the propagator, let
$S_i=U_i\diag(s_1,s_2)V_i^\transpose$ be a singular-value decomposition
with $\det U_i=1$. The local symplectic matrix
\[
 \diag\!\left(\sqrt{s_2/s_1},\sqrt{s_1/s_2}\right)U_i^\transpose
\]
maps the block to $\sqrt{s_1s_2}\,V_i^\transpose$ and leaves the
logarithmic negativities invariant. We compute the symplectic eigenvalues from the
Hermitian matrix $\ii L^\transpose\Omega_{2m}L$, where
$\Omega_{2m}=\bigoplus_{j=1}^m\Omega$ for $m=2,3$ modes and
$LL^\transpose$ is the Cholesky factorization of the partially transposed
covariance.
On the sampled trajectory, both the drift in the total negativity of \cref{eq:reference_total_entanglement} and the change in each plotted negativity under tighter integration tolerances remain below $10^{-10}$.

\subsection{Reference correlations and environmental purification}
\label{app:reference_information}

Purify the entropy preparation with an auxiliary mode $P$.
The initial four-mode state is the product of the pure TMSV state on $SR$
and a pure state on $EP$. The unitary acts on $SE$, leaving
$\rho_{RP}=\rho_R\otimes\rho_P$ unchanged.
Purity of the full state gives
$S(\rho_{RSE})=S(\rho_P)$ and
$S(\rho_{SE})=S(\rho_{RP})=S(\rho_R)+S(\rho_P)$.
Consequently $I(R:SE)=2S(\rho_R)$, which proves
\cref{eq:reference_information_chain} because the reference is thermal
with occupation $n$. The conditional mutual information is
\begin{equation}
 \begin{aligned}
 I(R:E\mid S)={}&S(\rho_{RS})+S(\rho_{SE})\\
 &-S(\rho_S)-S(\rho_{RSE}).
 \end{aligned}
 \label{eq:reference_conditional_information}
\end{equation}
The same purity relations imply
\begin{equation}
 \begin{aligned}
 I(R:S)+I(R:E)+I(R:P\mid E)&=2S(\rho_R),\\
 0\leq I(R:P\mid E)&\leq2S(\rho_P).
 \end{aligned}
 \label{eq:reference_purification_balance}
\end{equation}
The upper bound follows from
$I(R:P\mid E)=S(P\mid E)-S(P\mid ER)$ and
$|S(P\mid U)|\leq S(\rho_P)$, where
$S(P\mid U)=S(\rho_{PU})-S(\rho_U)$.
For the benchmark, $I(R:P\mid E)\simeq3.5\times10^{-7}$ at $N_f$.
The two pairwise mutual informations therefore nearly sum to
$2S(\rho_R)$. Reduced Gaussian entropies are evaluated from their symplectic spectra
after the local symplectic transformation described in
Appendix~\ref{app:finite_turn_numerics}. The information identities are also
checked under tighter integration tolerances.

\section{Stochastic-inflation channel and numerical bounds}
\label{app:qsi}

\subsection{Dynamics and scalar approximations}
\label{app:qsi_dynamics}

The fixed physical patch volume is $V_{\rm phys}=6\pi^2/(\sigma_c^3H^3)$, and we use Hubble units with $H=1$ throughout this appendix.  The dimensionless spectator mass is $\mu=m/H$.  Denote the coarse-grained patch field and total momentum by $q_{\rm av}$ and $p_{\rm tot}$, with $[q_{\rm av},p_{\rm tot}]=\ii$ \cite{Christie:2026qsi}.  We apply the fixed symplectic rescaling
\begin{equation}
 Q=\sqrt{V_{\rm phys}}\,q_{\rm av},
 \qquad P=\frac{p_{\rm tot}}{\sqrt{V_{\rm phys}}}.
 \label{eq:qsi_volume_quadratures}
\end{equation}
The deterministic equations $\dd q_{\rm av}/\dd N=p_{\rm tot}/V_{\rm phys}$ and $\dd p_{\rm tot}/\dd N=-3p_{\rm tot}-\mu^2V_{\rm phys}q_{\rm av}$ determine the drift below.  We write $\R_{\rm patch}=(Q,P)^\transpose$, denote its covariance matrix by $\Sigma_{\rm patch}$, and express all channel matrices in these rescaled quadratures.  All times, including the observation times $u$ and $v$, are measured in e-folds.  The first and second moments of the patch state obey
\begin{align}
 \frac{\dd\langle\R_{\rm patch}\rangle}{\dd N}
 &=\mathsf A\langle\R_{\rm patch}\rangle,
 \\[-0.3ex]
 \frac{\dd\Sigma_{\rm patch}}{\dd N}
 &=\mathsf A\Sigma_{\rm patch}
 +\Sigma_{\rm patch}\mathsf A^\transpose+\mathsf D,
 \nonumber\\[-0.3ex]
 \mathsf A&=\begin{pmatrix}0&1\\-\mu^2&-3\end{pmatrix}.
 \label{eq:qsi_lyapunov}
\end{align}
Here $\mathsf D$ is the diffusion matrix generated by modes crossing the coarse-graining shell.  The Gaussian channel has matrices
\begin{equation}
 X(N)=\e^{\mathsf A N},
 \qquad
 Y(N)=\int_0^N\!\dd s\,\e^{\mathsf A s}\mathsf D\e^{\mathsf A^\transpose s}.
 \label{eq:qsi_channel}
\end{equation}
For $0<\mu<3/2$, the slow and fast decay exponents and the left eigenvector that extracts the slow-mode amplitude are
\begin{equation}
 \lambda_{s,f}=\frac{-3\pm\sqrt{9-4\mu^2}}{2},
 \qquad
 \bm\ell_s^\transpose=\frac{(-\lambda_f,1)}{\lambda_s-\lambda_f}.
 \label{eq:qsi_slow_projector}
\end{equation}
The upper and lower signs correspond to $\lambda_s$ and $\lambda_f$, respectively.  The quadratures
\begin{equation}
 \bm z=(z_q,z_p)^\transpose
 =(\sqrt\mu\,Q,P/\sqrt\mu)^\transpose
 \label{eq:qsi_hamiltonian_quadratures}
\end{equation}
put the positive Hamiltonian used to define the patch input energy in the form
\begin{equation}
 H_{\rm patch}=\frac{\mu}{2}(z_q^2+z_p^2),
 \qquad \omega_S=\mu,
 \label{eq:qsi_patch_hamiltonian}
\end{equation}
which defines the energy set in \cref{eq:qsi_gaussian_energy_set}.  To test entanglement preservation, we apply the full patch channel at time $u$ to the system mode of a TMSV state with $\mathcal E/\omega_S=n$.

For a negativity detection threshold $\eta_{\mathcal N}>0$, define
\begin{equation}
 \begin{aligned}
 N_{\rm TMSV}=\inf\{N\geq0:\ &E_{\mathcal N}(N')\leq\eta_{\mathcal N}\\
 &\text{for all }N'\geq N\}.
 \end{aligned}
 \label{eq:qsi_tmsv_detection_time}
\end{equation}
For this one-mode Gaussian semigroup, \cref{eq:finite_energy_eb_equivalence} places the first exact zero of the TMSV negativity at $N_{\rm EB}$ for every $n>0$. For the parameters in \cref{fig:qsi}(b), $N_{\rm TMSV}\simeq0.27$ at $n=1$ and detection threshold $\eta_{\mathcal N}=10^{-2}$, shortly before $N_{\rm EB}\simeq0.28$.

Set $k_{\sigma_c}=\sigma_c aH$ and $\nu=\sqrt{9/4-\mu^2}$.  Let $u_k$ be the Bunch--Davies field mode.  The shell amplitudes used below are
\begin{equation}
 \phi=a^{3/2}u_{k_{\sigma_c}},
 \qquad
 \pi=a^{3/2}\left.\frac{\partial u_k}{\partial N}\right|_{k=k_{\sigma_c}},
 \label{eq:qsi_shell_amplitudes}
\end{equation}
where the derivative is taken at fixed comoving $k$ before evaluation at the shell.  These definitions remove the common $a^{-3/2}$ amplitude from the field mode and its e-fold derivative.  In terms of the Hankel function of the first kind,
\begin{align}
 \phi
 &=\frac{\sqrt\pi}{2}\e^{\ii\pi(2\nu+1)/4}H_\nu^{(1)}(\sigma_c),
 \nonumber\\
 \pi
 &=-\frac{\sqrt\pi}{2}\e^{\ii\pi(2\nu+1)/4}
 \nonumber\\[-1mm]
 &\quad\times\left[\sigma_c H_{\nu-1}^{(1)}(\sigma_c)
 +(3/2-\nu)H_\nu^{(1)}(\sigma_c)\right].
\end{align}
After factoring out the shell measure $\sigma_c^3/(2\pi^2)$, the noise amplitudes in $(q_{\rm av},p_{\rm tot})$ are $(\phi,V_{\rm phys}\pi)$.  Equation~\eqref{eq:qsi_volume_quadratures} maps them to $\sqrt{V_{\rm phys}}(\phi,\pi)$.  Since $V_{\rm phys}\sigma_c^3/(2\pi^2)=3$, the diffusion matrix in $(Q,P)$ is
\begin{equation}
 \mathsf D=3
 \begin{pmatrix}
 |\phi|^2&\operatorname{Re}(\phi^*\pi)\\
 \operatorname{Re}(\phi^*\pi)&|\pi|^2
 \end{pmatrix}.
 \label{eq:qsi_conditioned_diffusion}
\end{equation}

The Wronskian fixes $\det(\mathsf D/3)=1/4$.  The symplectic rescaling leaves $\det X$, $\det Y$, and EB unchanged.  Since $\mathsf A\Omega+\Omega\mathsf A^\transpose=-3\Omega$, these relations imply $\mathsf D+3\ii\Omega/2\succeq0$.  Integrating this positivity condition, we obtain
\begin{equation}
 \begin{aligned}
 Y(N)&+\frac{\ii}{2}[\Omega-X(N)\Omega X(N)^\transpose]\\
 &=\int_0^N\e^{\mathsf A s}
 \left(\mathsf D+\frac{3\ii}{2}\Omega\right)
 \e^{\mathsf A^\transpose s}\,\dd s\succeq0.
 \end{aligned}
 \label{eq:qsi_channel_cp_integral}
\end{equation}
The diffusion inherited from the quantum modes makes the patch evolution completely positive for every $N\geq0$. With time-independent drift and diffusion, \cref{eq:qsi_channel} defines a semigroup satisfying $\Phi^{\rm patch}_{N+M}=\Phi^{\rm patch}_N\circ\Phi^{\rm patch}_M$ for $N,M\geq0$. Entanglement breaking persists under this composition once reached.

The vector $\bm e_Q=(1,0)^\transpose$ selects the field quadrature, and $Y_{QQ}$ is the corresponding diagonal entry of the noise covariance $Y$.  The noise contribution to the variance of $z_q=\sqrt\mu\,Q$ is $\mu Y_{QQ}(N)$, whose late-time limit is the stationary variance of this field variable,
\begin{equation}
 V_\infty\equiv\lim_{N\to\infty}\mu Y_{QQ}(N).
 \label{eq:qsi_stationary_variance}
\end{equation}
Let $\bm z_0\equiv\bm z(N=0)$.  The symplectic matrix $\mathsf S_H=\diag(\mu^{-1/2},\mu^{1/2})$ satisfies $\mathsf S_H\bm z_0=\R_{\rm patch}(0)$.  The subscript ${\rm ex}$ denotes the exact two-dimensional patch dynamics.  The field response is
\begin{equation}
 \bm r_{\rm ex}(N)^\transpose
 =\sqrt\mu\,\bm e_Q^\transpose\e^{\mathsf A N}\mathsf S_H.
 \label{eq:qsi_exact_response}
\end{equation}
We compare three scalar approximations, indexed by $p\in\{\mathrm L,\mathrm M,\mathrm S\}$. The leading slow-roll approximation $\mathrm L$ uses the drift exponent $-\mu^2/3$. Approximation $\mathrm M$ retains the exact slow-mode response and the original field noise. The slow-mode approximation $\mathrm S$ projects both the response and diffusion onto the slow mode. Each obeys
\begin{equation}
 \dd q_p=\lambda_p q_p\,\dd N+\bm c_p^\transpose\mathsf L\,\dd\bm W,
 \qquad \mathsf D=\mathsf L\mathsf L^\transpose.
 \label{eq:qsi_scalar_reduction}
\end{equation}
The initial condition is $q_p(0)=\bm r_p(0)^\transpose\bm z_0$.  Here $q_p$ is the scalar field variable of approximation $p$, $\bm W$ is a standard two-component Wiener process, and $\mathsf L$ is any factor in the displayed decomposition.  The parameters are
\begin{subequations}
\label{eq:qsi_protocols}
\begin{align}
 \mathrm L:\quad
 &(\lambda_{\mathrm L},\bm r_{\mathrm L}(0)^\transpose)=(-\mu^2/3,(1,0)),
 \nonumber\\[-1mm]
 &\bm c_{\mathrm L}^\transpose=\sqrt\mu(1,0),\\
 \mathrm M:\quad
 &(\lambda_{\mathrm M},\bm r_{\mathrm M}(0)^\transpose)
 =(\lambda_s,\sqrt\mu\,\bm\ell_s^\transpose\mathsf S_H),
 \nonumber\\[-1mm]
 &\bm c_{\mathrm M}^\transpose=\sqrt\mu(1,0),\\
 \mathrm S:\quad
 &(\lambda_{\mathrm S},\bm r_{\mathrm S}(0)^\transpose)
 =(\lambda_s,\sqrt\mu\,\bm\ell_s^\transpose\mathsf S_H),
 \nonumber\\[-1mm]
 &\bm c_{\mathrm S}^\transpose=\sqrt\mu\,\bm\ell_s^\transpose.
\end{align}
\end{subequations}
The response row of approximation $p$ and its difference from the exact response are
\begin{align}
 \bm r_p(N)^\transpose
 &=\e^{\lambda_p N}\bm r_p(0)^\transpose,
 \\[-0.3ex]
 \delta\bm r_p(N)
 &=\bm r_{\rm ex}(N)-\bm r_p(N).
 \label{eq:qsi_response_difference}
\end{align}

Fix $N\leq u\leq v\leq N_{\max}$.  In this paragraph we suppress the pair $(u,v)$.  The exact and approximate bivariate response matrices are
\begin{equation}
 \mathsf M_{\rm ex}
 =\begin{pmatrix}\bm r_{\rm ex}(u)^\transpose\\
                  \bm r_{\rm ex}(v)^\transpose\end{pmatrix},
 \qquad
 \mathsf M_p
 =\begin{pmatrix}\bm r_p(u)^\transpose\\
                  \bm r_p(v)^\transpose\end{pmatrix}.
 \label{eq:qsi_two_time_response_matrices}
\end{equation}
For the exact dynamics, the noise covariance has diagonal entries $\mu Y_{QQ}(u)$ and $\mu Y_{QQ}(v)$ and off-diagonal entry
\begin{equation}
 [\mathsf K_{\rm ex}]_{12}
 =\mu\,\bm e_Q^\transpose Y(u)\e^{\mathsf A^\transpose(v-u)}\bm e_Q.
 \label{eq:qsi_exact_two_time}
\end{equation}
The noise covariance of the scalar approximation is
\begin{equation}
 \begin{aligned}
 [\mathsf K_p]_{11}&=Y_p(u),
 & [\mathsf K_p]_{22}&=Y_p(v),\\
 [\mathsf K_p]_{12}&=Y_p(u)\e^{\lambda_p(v-u)},
 &Y_p(u)&=D_p\frac{1-\e^{2\lambda_p u}}{-2\lambda_p},
 \end{aligned}
 \label{eq:qsi_reduced_two_time}
\end{equation}
where $D_p=\bm c_p^\transpose\mathsf D\bm c_p$.  Let $\mathcal N(\bm m,C)$ denote the Gaussian distribution with mean $\bm m$ and covariance $C$.  An input $(\bm d,\Sigma_{\rm in})\in\mathcal G_n$ produces the bivariate distributions
\begin{align}
 \mathbb P_{\rm ex}(u,v)
 &=\mathcal N\!\left(\mathsf M_{\rm ex}\bm d,
 \mathsf M_{\rm ex}\Sigma_{\rm in}\mathsf M_{\rm ex}^\transpose
 +\mathsf K_{\rm ex}\right),
 \nonumber\\
 \mathbb P_p(u,v)
 &=\mathcal N\!\left(\mathsf M_p\bm d,
 \mathsf M_p\Sigma_{\rm in}\mathsf M_p^\transpose
 +\mathsf K_p\right).
 \label{eq:qsi_bivariate_laws}
\end{align}
The multi-time distributions are generated by the full Ornstein--Uhlenbeck process associated with the Wigner Fokker--Planck equation and by its scalar approximations.  Their one-time marginals are $\mathbb P_{\rm ex}(u)$ and $\mathbb P_p(u)$.  Using $V_\infty$ from \cref{eq:qsi_stationary_variance}, the normalized distances are
\begin{equation}
 \begin{aligned}
 \mathcal D_{1,p}(u)
 &=\frac{W_2(\mathbb P_{\rm ex}(u),\mathbb P_p(u))}{\sqrt{V_\infty}},\\
 \mathcal D_{2,p}(u,v)
 &=\frac{W_2(\mathbb P_{\rm ex}(u,v),\mathbb P_p(u,v))}{\sqrt{2V_\infty}},
 \end{aligned}
 \label{eq:qsi_normalized_distances}
\end{equation}
and their maximum over the allowed inputs and remaining observation interval is
\begin{align}
 \Delta_p(N;N_{\max})={}&
 \sup_{(\bm d,\Sigma_{\rm in})\in\mathcal G_n}
 \sup_{N\leq u\leq v\leq N_{\max}}
 \nonumber\\[-1mm]
 &\max\{\mathcal D_{1,p}(u),\mathcal D_{2,p}(u,v)\}.
 \label{eq:qsi_true_discrepancy}
\end{align}

\subsection{Error bounds and accuracy times}
\label{app:qsi_bounds}

Gaussian distributions $\mathcal N(\bm m_i,C_i)$ obey the standard Bures--Wasserstein formula \cite{Dowson:1982frechet,Gelbrich:1990wasserstein}
\begin{align}
 W_2^2={}&\|\bm m_1-\bm m_2\|^2
 +\Tr\!\left[C_1+C_2\right.
 \nonumber\\[-1mm]
 &\left.\qquad-2(C_2^{1/2}C_1C_2^{1/2})^{1/2}\right].
 \label{eq:qsi_bivariate_wasserstein}
\end{align}

We bound the supremum over $\mathcal G_n$ by driving the full process and its scalar approximation with the same Wiener increments $\dd\bm W$. Under this synchronous coupling, the difference between their noise contributions has variance
\begin{align}
 I_p(N)={}&\mu Y_{QQ}(N)+Y_p(N)-2J_p(N),
 \nonumber\\
 J_p(N)={}&\sqrt\mu\,\bm e_Q^\transpose
 (\mathsf A+\lambda_p\Id_2)^{-1}
 [\e^{(\mathsf A+\lambda_p\Id_2)N}-\Id_2]
 \mathsf D\bm c_p.
 \label{eq:qsi_coupling_error}
\end{align}
Every $(\bm d,\Sigma_{\rm in})\in\mathcal G_n$ has total second moment bounded by $2n+1$.  Synchronous coupling therefore yields
\begin{align}
 &W_2^2\!\left(\mathbb P_{\rm ex}(u,v),\mathbb P_p(u,v)\right)
 \nonumber\\[-0.3ex]
 &\quad\leq (2n+1)\left\|
 \begin{pmatrix}\delta\bm r_p(u)^\transpose\\\delta\bm r_p(v)^\transpose\end{pmatrix}
 \right\|^2+I_p(u)+I_p(v).
 \label{eq:qsi_w2_certificate}
\end{align}
Here $\delta\bm r_p$ is defined in \cref{eq:qsi_response_difference}. The bound remains finite as the observation times coincide, $u\to v$.  The normalized one-time distance is bounded by $U_p(N)$, where
\begin{equation}
 U_p^2(N)=
 \frac{(2n+1)\|\delta\bm r_p(N)\|^2+I_p(N)}{V_\infty}.
 \label{eq:qsi_one_time_upper}
\end{equation}
Dividing \cref{eq:qsi_w2_certificate} by $2V_\infty$ gives
\begin{align}
 \mathcal D_{2,p}^2(u,v)
 &\leq\frac{U_p^2(u)+U_p^2(v)}2
 \nonumber\\[-1mm]
 &\leq\max\{U_p^2(u),U_p^2(v)\}.
 \label{eq:qsi_u2_reduction}
\end{align}
The upper bound over the remaining observation interval is
\begin{equation}
 \overline{\Delta}_p(N;N_{\max})
 \equiv\sup_{u\in[N,N_{\max}]}U_p(u).
 \label{eq:qsi_generic_upper_discrepancy}
\end{equation}
For approximation $p$, define the sufficient accuracy time
\begin{equation}
 N_{{\rm acc},p}=\inf\bigl\{N\in[0,N_{\max}]:
 \overline{\Delta}_p(N;N_{\max})\leq\eta_W\bigr\}.
 \label{eq:qsi_accuracy_time_definition}
\end{equation}
We take $\inf\varnothing=+\infty$.  Setting $p=\mathrm S$ recovers the bound used in \cref{eq:qsi_slow_endpoint_max}, with $N_{\rm acc}\equiv N_{{\rm acc},\mathrm S}$.

The left eigenvector associated with the fast mode
\begin{equation}
 \bm\ell_f^\transpose=\bm e_Q^\transpose-\bm\ell_s^\transpose
 =\frac{(\lambda_s,-1)}{\lambda_s-\lambda_f}
 \label{eq:qsi_fast_left}
\end{equation}
yields the decomposition $\bm e_Q^\transpose\e^{\mathsf A N}=\e^{\lambda_sN}\bm\ell_s^\transpose+\e^{\lambda_fN}\bm\ell_f^\transpose$.  For the slow-mode approximation, the errors in the response and noise contributions under synchronous coupling arise entirely from the fast mode,
\begin{align}
 \delta\bm r_{\mathrm S}(N)^\transpose
 &=\sqrt\mu\,\e^{\lambda_fN}\bm\ell_f^\transpose\mathsf S_H,
 \nonumber\\
 I_{\mathrm S}(N)
 &=\frac{\mu\bm\ell_f^\transpose\mathsf D\bm\ell_f}{-2\lambda_f}
 (1-\e^{2\lambda_fN}).
 \label{eq:qsi_fast_error}
\end{align}
Define the nonnegative coefficients
\begin{align}
 a_n&=\frac{(2n+1)\mu\|\bm\ell_f^\transpose\mathsf S_H\|^2}{V_\infty},
 \nonumber\\
 b&=\frac{\mu\bm\ell_f^\transpose\mathsf D\bm\ell_f}{-2\lambda_f V_\infty}.
 \label{eq:qsi_slow_coefficients}
\end{align}
Substitution into \cref{eq:qsi_one_time_upper} gives \cref{eq:qsi_slow_single_exponential}. Its derivative has the sign of $\lambda_f(a_n-b)$, so $U_{\mathrm S}^2$ is monotone in $N$ and its maximum occurs at an endpoint, as in \cref{eq:qsi_slow_endpoint_max}.

If $U_{\mathrm S}^2(N_{\max})>\eta_W^2$, the admissible set is empty.  If both squared endpoint values at $0$ and $N_{\max}$ are at or below $\eta_W^2$, $N_{{\rm acc},\mathrm S}=0$.  Otherwise the bound is decreasing and its crossing within the observation window is
\begin{equation}
 N_{{\rm acc},\mathrm S}=\frac{1}{2\lambda_f}
 \log\frac{\eta_W^2-b}{a_n-b},
 \qquad b<\eta_W^2<a_n.
 \label{eq:qsi_slow_accuracy_time}
\end{equation}
The crossing at $N_{\max}$ is included.

For approximations $\mathrm L$ and $\mathrm M$, $U_p^2$ is a finite sum of exponentials.  Continuous-time bounds can be obtained by interval enclosures of those terms.  The displayed maps use the exact endpoint maximum \cref{eq:qsi_slow_endpoint_max} for the slow-mode approximation, evaluated on a finite parameter grid.

\subsection{Lower bounds and multitime distributions}
\label{app:qsi_probes_multitime}

Explicit input states provide lower bounds on the approximation error. For each sampled one-time or joint distribution, let $\Delta\mathsf M_p$ be the difference between the exact and approximate response matrices. Among these matrices, choose one with the largest operator norm and let $\bm v_*$ be a unit right singular vector for its largest singular value. The corresponding coherent probe is
\begin{equation}
 \bm d=\sqrt{2n}\,\bm v_*,
 \qquad \Sigma_{\rm in}=\frac12\Id_2.
 \label{eq:qsi_coherent_probe}
\end{equation}
For the selected distribution, this direction maximizes the Euclidean norm of the difference between the exact and approximate means at fixed $n$.
For a phase-space rotation angle $\theta$, the squeezed probes have $\bm d=\bm0$ and
\begin{equation}
 \begin{aligned}
 \Sigma_{\rm in}&=\frac12\mathsf O(\theta)
 \diag(\e^{2s_n},\e^{-2s_n})\mathsf O(\theta)^\transpose,\\
 s_n&=\frac12\operatorname{arccosh}(2n+1),
 \end{aligned}
 \label{eq:qsi_squeezed_probes}
\end{equation}
where
\begin{equation}
 \mathsf O(\theta)=
 \begin{pmatrix}\cos\theta&-\sin\theta\\\sin\theta&\cos\theta\end{pmatrix}.
 \label{eq:qsi_probe_rotation}
\end{equation}

Each input state $(\bm d,\Sigma_{\rm in})$ saturates $\|\bm d\|^2+\Tr\Sigma_{\rm in}=2n+1$. The largest normalized $W_2$ value over the sampled inputs and observation times is a lower bound on $\Delta_p(N;N_{\max})$. The accompanying numerical settings specify the probe angles and observation times. A value above $\eta_W$ at $N=N_{\rm EB}$ therefore establishes $\Delta_p(N_{\rm EB};N_{\max})>\eta_W$. The example in Sec.~\ref{sec:qsi} uses the one-time error of a coherent probe at $N_{\rm EB}$.

For $J$ observation times with $N\leq N_1\leq\cdots\leq N_J\leq N_{\max}$, the joint distributions are $\mathbb P_{\rm ex}(N_1,\ldots,N_J)$ for the full process and $\mathbb P_p(N_1,\ldots,N_J)$ for approximation $p$.  Let $\Delta\mathsf M_p^{(J)}$ be the matrix whose $j$th row is $\delta\bm r_p(N_j)^\transpose$.  Driving all components with the same underlying Wiener process bounds the squared Wasserstein distance by
\begin{align}
 &W_2^2\!\left(\mathbb P_{\rm ex}(N_1,\ldots,N_J),
                  \mathbb P_p(N_1,\ldots,N_J)\right)
 \nonumber\\
 &\quad\leq (2n+1)\|\Delta\mathsf M_p^{(J)}\|^2
 +\sum_{j=1}^J I_p(N_j)
 \nonumber\\
 &\quad\leq\sum_{j=1}^J
 [(2n+1)\|\delta\bm r_p(N_j)\|^2+I_p(N_j)]
 \nonumber\\
 &\quad\leq JV_\infty
 \sup_{u\in[N,N_{\max}]}U_p^2(u),
 \label{eq:qsi_mtime_proof}
\end{align}
where $\|\Delta\mathsf M_p^{(J)}\|^2\leq
\|\Delta\mathsf M_p^{(J)}\|_F^2$ was used.  Hence
\begin{align}
 &W_2\!\left(\mathbb P_{\rm ex}(N_1,\ldots,N_J),
              \mathbb P_p(N_1,\ldots,N_J)\right)
 \nonumber\\[-0.3ex]
 &\quad\leq \sqrt{JV_\infty}\,
 \sup_{u\in[N,N_{\max}]}U_p(u).
 \label{eq:qsi_mtime_bound}
\end{align}
\begin{figure}[!htbp]
 \centering
 \includegraphics[width=\columnwidth]{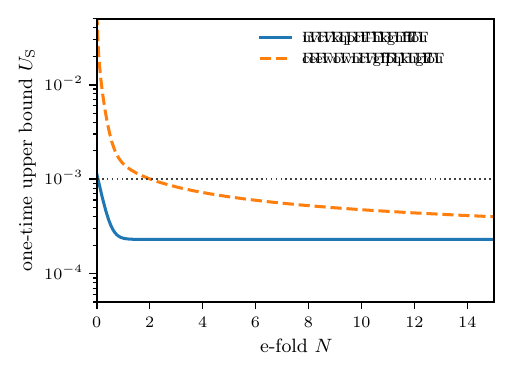}
 \caption{Normalization dependence of the one-time upper bound for the slow-mode approximation at $\mu=0.2$, $\sigma_c=0.1$, $n=1$, and $N_{\max}=15$.  At tolerance $\eta_W=10^{-3}$, normalization by the stationary field rms gives a crossing near $0.05$ e-folds, as obtained from \cref{eq:qsi_slow_accuracy_time}. Using the standard deviation of the accumulated noise gives a crossing near $2$ e-folds, found by scanning the maximum bound over each remaining observation interval.}
 \label{fig:qsi_normalization}
\end{figure}

For each finite set of observation times, the unnormalized Wasserstein error has an upper bound proportional to $\sqrt J$.

\subsection{Normalization dependence}
\label{app:qsi_normalization}

Figure~\ref{fig:qsi_normalization} compares two normalizations of the approximation error.  The parameter maps use the stationary root-mean-square field amplitude, as in \cref{eq:qsi_normalized_distances}.  The alternative uses the accumulated noise variance at time $N$,
\begin{equation}
 V_{\rm noise}(N)\equiv\mu Y_{QQ}(N).
 \label{eq:qsi_instantaneous_variance}
\end{equation}
The total field variance is the sum of the propagated input variance $\bm r_{\rm ex}^\transpose\Sigma_{\rm in}\bm r_{\rm ex}$ and the diffusion contribution $V_{\rm noise}(N)$.

We normalize the one- and two-time distances by $\sqrt{V_{\rm noise}(u)}$ and $\sqrt{V_{\rm noise}(u)+V_{\rm noise}(v)}$, respectively.  The squared one-time bound has the numerator of \cref{eq:qsi_one_time_upper} and denominator $V_{\rm noise}(N)$.  We use this convention for $N>0$ and set the bound at $N=0$ to $+\infty$ because $V_{\rm noise}(0)=0$.  The corresponding crossing time is estimated numerically.

\FloatBarrier

\section{Proof of the asymptotic modulation law}
\label{app:sech}

We prove \cref{thm:sech_modulation} for the constant-turn generator \eqref{eq:ms_generator}. The asymptotic modulation amplitude is determined by the ratio of two connection coefficients of the adjoint solution in the ultraviolet limit. Throughout this appendix,
\[
 m=\frac{m_{\rm bare}}H,\qquad
 \mathcal M^2=m^2+r^2=\frac{M_s^2}{H^2},\qquad
 \rho=\frac r2,
\]
with fixed $r\neq0$ and $m\geq0$. In particular, $\mathcal M^2>0$.
We use $\ell=x_{\rm late}$ and $t=x_{\rm feat}$ within the proof. The relative modulation amplitude is $2A_f(\ell,t)$, with $A_f$ defined by \cref{eq:Af_single}.

\subsection{Modulation amplitude and adjoint equation}

For a nonzero real row vector $w=(a,b,c,d)$, define
\begin{equation}
 \mathcal A(w)=
 \frac{\sqrt{(a^2+b^2-c^2-d^2)^2+4(ac+bd)^2}}
 {a^2+b^2+c^2+d^2}.
 \label{eq:sech_row_invariant}
\end{equation}
The relative modulation in \cref{eq:Af_single} is $2A_f(\ell,t)=\mathcal A(\bm e_q^\transpose\mathsf S(\ell,t))$. The two-dimensional Gram identity expresses its square as
\begin{equation}
 \mathcal A(w)^2=
 1-\frac{4(ad-bc)^2}{(a^2+b^2+c^2+d^2)^2}.
 \label{eq:sech_gram}
\end{equation}
Thus $0\leq\mathcal A\leq1$. On nonzero rows, $\mathcal A$ is continuous, locally Lipschitz, and invariant under nonzero real rescaling. Arrange $w$ as the matrix $\left(\begin{smallmatrix}a&b\\c&d\end{smallmatrix}\right)$. Its squared Frobenius norm and squared determinant are invariant under left or right orthogonal multiplication. The common free rotation and the beam-splitter rotation of Sec.~\ref{sec:uv} therefore preserve $\mathcal A$.

The adjoint equation $w'=-w\mathsf G$ implies
\begin{equation}
 \begin{gathered}
 b=a/x-a',\qquad c=d'+d/x,\\
 a''+a+\frac r x d=0,\\
 d''+\left(1+\frac{\mathcal M^2-2}{x^2}\right)d+\frac r x a=0.
 \end{gathered}
 \label{eq:sech_adjoint}
\end{equation}
After eliminating $d$, $a$ satisfies the fourth-order equation
\begin{equation}
 \begin{aligned}
 0={}&x^2a^{(4)}+2xa^{(3)}
 +(2x^2+\mathcal M^2-2)a''\\
 &+2xa'+(x^2+m^2-2)a.
 \end{aligned}
 \label{eq:sech_fourth}
\end{equation}
The coefficient of $x^{n-2}$ produced by $a=x^n$ is
\begin{equation}
 n(n-1)\bigl[n(n-3)+\mathcal M^2\bigr].
 \label{eq:sech_indicial}
\end{equation}
This coefficient is positive for every odd integer $n\geq3$, so an odd analytic solution is uniquely determined by its linear coefficient. We construct the solution with $a_0'(0)=1$, whose first terms are
\begin{equation}
 \begin{aligned}
 a_0(x)&=x-\frac{m^2}{6\mathcal M^2}x^3+\order(x^5),\\
 b_0(x)&=\frac{m^2}{3\mathcal M^2}x^2+\order(x^4),\\
 c_0(x)&=-\frac{3r}{\mathcal M^2}x+\order(x^3),\\
 d_0(x)&=-\frac r{\mathcal M^2}x^2+\order(x^4).
 \end{aligned}
 \label{eq:sech_regular}
\end{equation}

\subsection{Integral representation of the adjoint solution}

Let $h$ solve
\begin{equation}
 \begin{gathered}
 (1-\xi^2)h''-2\xi h'
 +\left(2-\mathcal M^2+\frac{r^2}{1-\xi^2}\right)h=0,\\
 h(0)=0,\qquad h'(0)=1,\qquad -1<\xi<1.
 \end{gathered}
 \label{eq:sech_legendre}
\end{equation}
This is the associated Legendre equation with degree satisfying $\nu(\nu+1)=2-\mathcal M^2$ and order $\ii r$ \cite{NIST:DLMF}. Its coefficients and initial data imply that $h$ is real and odd. At $\xi=1$, the Frobenius indices are $\pm\ii\rho$. Their difference is noninteger for real $r\neq0$, so the convergent endpoint expansion is
\begin{equation}
 \begin{aligned}
 h(1-s)={}&\mathfrak cs^{\ii\rho}H_+(s)
 +\overline{\mathfrak c}s^{-\ii\rho}H_-(s),\\
 &H_\pm(0)=1,\qquad H_-(s)=\overline{H_+(s)}
 \end{aligned}
 \label{eq:sech_endpoint}
\end{equation}
for real positive $s$ near zero, with $H_\pm$ analytic at zero. The initial condition $h'(0)=1$ ensures $\mathfrak c\neq0$. Oddness fixes the expansion at the other endpoint, so $h$ is bounded on $(-1,1)$ and $h'=\order((1-|\xi|)^{-1})$.

The integral
\begin{equation}
 \mathcal B(x)=\int_{-1}^{1}h(\xi)\sin(x\xi)\,\dd\xi
 \label{eq:sech_integral}
\end{equation}
is absolutely convergent and defines an odd entire function. Define
\begin{equation}
 \begin{gathered}
 \mathcal J=x^2\partial_x^2+2x\partial_x+x^2+\mathcal M^2-2,\\
 a_*(x)=\frac{\mathcal J\mathcal B(x)}{r^2},\qquad
 d_*(x)=-\frac{x\mathcal B(x)}r.
 \end{gathered}
 \label{eq:sech_transform}
\end{equation}
To verify these formulas, set $A(\xi)=1-\xi^2$, multiply \mbox{\cref{eq:sech_legendre}} by $A$, and integrate against $\e^{\ii x\xi}$. Two integrations by parts have vanishing boundary terms because
\[
 \begin{gathered}
 A^2h'=\order(1-|\xi|),\qquad AA'h=\order(1-|\xi|),\\
 A^2h=\order((1-|\xi|)^2).
 \end{gathered}
\]
The resulting equation for $\mathcal B$ is
\begin{equation}
 \begin{aligned}
 0={}&x^2\mathcal B^{(4)}+6x\mathcal B^{(3)}
 +(2x^2+\mathcal M^2+4)\mathcal B''\\
 &+6x\mathcal B'+(x^2+m^2)\mathcal B.
 \end{aligned}
 \label{eq:sech_transformed_ode}
\end{equation}
Its left-hand side equals $(\partial_x^2+1)\mathcal J\mathcal B-r^2\mathcal B$. Therefore $a_*''+a_*=\mathcal B$. Substituting the expressions in \cref{eq:sech_transform} verifies the equations for $a_*$ and $d_*$ in \cref{eq:sech_adjoint}. The first two relations then determine $b_*,c_*$, completing the adjoint solution $w_*=(a_*,b_*,c_*,d_*)$. Differentiating \cref{eq:sech_transformed_ode} at zero gives
\[
 \begin{gathered}
 (\mathcal M^2+10)\mathcal B'''(0)+(m^2+6)\mathcal B'(0)=0,\\
 \mathcal N:=a_*'(0)=\frac{\mathcal M^2\mathcal B'(0)}{r^2}.
 \end{gathered}
\]
Here $\mathcal N$ is the normalization constant for the adjoint solution.

\subsection{Relation to the late-time curvature perturbation}

For a forward solution $\R=(q_\zeta,p_\zeta,q_s,p_s)^\transpose$, introduce the rescaled phase-space vector
\[
 z=(xq_\zeta,x^2p_\zeta,xq_s,x^2p_s)^\transpose.
\]
Then
\begin{equation}
 \begin{gathered}
 xz'=(K_0+x^2K_2)z,\\
 K_0=\begin{pmatrix}
 0&-1&r&0\\0&3&0&0\\0&0&0&-1\\0&-r&\mathcal M^2&3
 \end{pmatrix},\qquad
 K_2=\begin{pmatrix}
 0&0&0&0\\1&0&0&0\\0&0&0&0\\0&0&1&0
 \end{pmatrix}.
 \end{gathered}
 \label{eq:sech_late_residue}
\end{equation}
The eigenvalues of $K_0$ are
\begin{equation}
 0,\quad 3,\quad
 \frac32\pm\sqrt{\frac94-\mathcal M^2}.
 \label{eq:sech_late_exponents}
\end{equation}
The zero eigenvalue is nondegenerate, with right eigenvector $\bm e_q$. In the time variable $s_0=-\ln x$, the equation becomes $\dd z/\dd s_0=-K_0z-\e^{-2s_0}K_2z$. Its unperturbed evolution has one constant mode and three decaying modes, since the other eigenvalues of $K_0$ have positive real part. The unperturbed evolution operator is bounded and decays exponentially on the complementary spectral subspace.

Variation of constants and Gronwall's inequality imply that $z$ remains bounded and its projection onto the zero eigenspace has an integrable derivative. This projection converges as the three stable components decay, giving
\begin{equation}
 z(x)\longrightarrow C\bm e_q,\qquad
 C=\lim_{x\to0^+}xq_\zeta(x).
 \label{eq:sech_late_projection}
\end{equation}
The argument includes the repeated stable eigenvalue at $\mathcal M^2=9/4$.

Define the rescaling matrix $D(x)=\diag(x,x^2,x,x^2)$. Applying \cref{eq:sech_late_projection} to the columns of the normalized fundamental matrix $W$ yields $D(x)W(x)\to\bm e_qL$ for a row vector $L$. The Taylor identities for $\mathcal B$ at $x=0$ and the definitions in \cref{eq:sech_adjoint,eq:sech_transform} imply
\[
 \begin{gathered}
 w_*(x)D(x)^{-1}\longrightarrow\mathcal N\lambda_0,\\
 \lambda_0=\left(1,\frac{m^2}{3\mathcal M^2},
                      -\frac{3r}{\mathcal M^2},-\frac r{\mathcal M^2}\right).
 \end{gathered}
\]
Since $\lambda_0\bm e_q=1$, the conserved row $w_*(x)W(x)$ equals $\mathcal NL$. The nonzero ultraviolet limit of $\|w_*\|^2$ in \cref{eq:sech_row_norm_det} and invertibility of $W$ give $w_*(x)W(x)\neq0$. Hence $\mathcal N\neq0$ and $L\neq0$.

The adjoint solution $w_0=w_*/\mathcal N$ has the normalization in \cref{eq:sech_regular} and satisfies $w_0(x)=LW(x)^{-1}$. Its pairing with a forward solution is $w_0(x)\R(x)=C$. Applying this identity to the four standard initial vectors proves
\begin{equation}
 \lim_{\ell\to0^+}\ell\bm e_q^\transpose\mathsf S(\ell,x)=w_0(x).
 \label{eq:sech_late_functional}
\end{equation}

\subsection{Ultraviolet connection coefficients}

For a smooth compactly supported cutoff $\chi$ equal to one near zero, the endpoint Fourier expansion is
\begin{equation}
 \int_0^\infty\chi(s)s^{\alpha-1}\e^{-\ii xs}\,\dd s
 \sim\Gamma(\alpha)\e^{-\ii\pi\alpha/2}x^{-\alpha},
 \label{eq:sech_endpoint_fourier}
\end{equation}
where $\operatorname{Re}\alpha>0$ and $x\to+\infty$. This is the Fourier form of Watson's lemma, obtained from the damped gamma integral and endpoint expansion \cite{NIST:DLMF}. Here $\alpha=1\pm\ii\rho$. Applying it to \cref{eq:sech_endpoint}, the $\xi=1$ contribution to $\widehat h(x)=\int_{-1}^{1}\e^{\ii x\xi}h(\xi)\,\dd\xi$ is
\begin{equation}
 \begin{aligned}
 E_+(x)=-\ii\e^{\ii x}\bigl[&\mathfrak c\Gamma(1+\ii\rho)
     \e^{\pi\rho/2}x^{-1-\ii\rho}\\
 &+\overline{\mathfrak c}\Gamma(1-\ii\rho)
     \e^{-\pi\rho/2}x^{-1+\ii\rho}\bigr]
 +o(x^{-1}).
 \end{aligned}
 \label{eq:sech_endpoint_contribution}
\end{equation}
The other endpoint contributes $-\overline{E_+(x)}$, by oddness and reality. Since $\mathcal B=-\ii\widehat h$, this determines its leading term.

Derivatives of $\mathcal B$ are obtained by inserting powers of $\xi$ into the same integral. The adjoint solution involves the derivative combinations
\[
 \begin{aligned}
 \mathcal B+\mathcal B''
 &=\int_{-1}^{1}(1-\xi^2)h(\xi)\sin(x\xi)\,\dd\xi,\\
 \mathcal B'+\mathcal B'''
 &=\int_{-1}^{1}\xi(1-\xi^2)h(\xi)\cos(x\xi)\,\dd\xi.
 \end{aligned}
\]
With $s=1-\xi$, the weights become $s(2-s)$ and $s(2-3s+s^2)$. Smooth cutoffs isolate the two endpoints, and repeated integration by parts makes the remaining interior integral decay faster than any inverse power of $x$.

At each endpoint, the factor $1-\xi^2$ raises the leading power of $s$ by one. The expansion \eqref{eq:sech_endpoint_fourier} has remainders $o(x^{-2})$ for these derivative combinations and $o(x^{-1})$ for $\mathcal B$ and $\mathcal B'$.

The differential operator acting on each leading term satisfies
\begin{equation}
 \begin{aligned}
 \mathcal J(\e^{\ii x}x^q)
 =\e^{\ii x}x^q\bigl[&2\ii(q+1)x\\
 &+q(q+1)+\mathcal M^2-2\bigr].
 \end{aligned}
 \label{eq:sech_operator_phase}
\end{equation}
It follows that, with $\phi_\pm=x\pm\rho\ln x$,
\begin{equation}
 \begin{aligned}
 a_*&=2\operatorname{Re}\bigl(C_+\e^{\ii\phi_+}
                   +C_-\e^{\ii\phi_-}\bigr)+o(1),\\
 d_*&=2\operatorname{Re}\bigl(C_+\e^{\ii\phi_+}
                   -C_-\e^{\ii\phi_-}\bigr)+o(1),
 \end{aligned}
 \label{eq:sech_coulomb_asymptotics}
\end{equation}
where
\begin{equation}
 C_-=-\frac{\mathfrak c\Gamma(1+\ii\rho)}r\e^{\pi\rho/2},\qquad
 C_+=\frac{\overline{\mathfrak c}\Gamma(1-\ii\rho)}r\e^{-\pi\rho/2}.
 \label{eq:sech_connection_coefficients}
\end{equation}
The gamma function has no zeros and respects complex conjugation. Both coefficients are nonzero, and
\begin{equation}
 \frac{|C_-|}{|C_+|}=\e^{\pi r/2}.
 \label{eq:sech_connection_ratio}
\end{equation}
The mass dependence of $|C_+/\mathcal N|$ and $|C_-/\mathcal N|$ is contained in the common factor $|\mathfrak c|/|\mathcal N|$, which cancels in their ratio. The phases of $C_\pm/\mathcal N$ may depend on $m$.

Set $P=|C_+|$, $Q=|C_-|$, and absorb the phases of the coefficients into $\Phi_\pm$. The leading terms of the adjoint solution are
\begin{equation}
 \begin{aligned}
 a_*&=2P\cos\Phi_++2Q\cos\Phi_-,\\
 b_*&=2P\sin\Phi_++2Q\sin\Phi_-,\\
 c_*&=-2P\sin\Phi_++2Q\sin\Phi_-,\\
 d_*&=2P\cos\Phi_+-2Q\cos\Phi_-.
 \end{aligned}
 \label{eq:sech_row_asymptotics}
\end{equation}
Each line has an $o(1)$ remainder. Since the leading row is bounded,
\begin{equation}
 \begin{aligned}
 \|w_*\|^2&\longrightarrow8(P^2+Q^2)>0,\\
 a_*d_*-b_*c_*&\longrightarrow4(P^2-Q^2).
 \end{aligned}
 \label{eq:sech_row_norm_det}
\end{equation}
Substituting in \cref{eq:sech_gram} gives
\begin{equation}
 \begin{aligned}
 \lim_{x\to\infty}\mathcal A(w_0(x))
 &=\frac{2PQ}{P^2+Q^2}\\
 &=\frac{2\e^{\pi r/2}}{1+\e^{\pi r}}
 =\operatorname{sech}\!\left(\frac{\pi|r|}{2}\right).
 \end{aligned}
 \label{eq:sech_regular_amplitude}
\end{equation}

\subsection{Order of limits and finite-scale corrections}

With the normalization used in Appendix~\ref{app:uv}, the ultraviolet factorization of $W$ is
\begin{equation}
 \begin{gathered}
 W(t)=\mathsf U_0(t)\mathsf U_{\rm BS}(t)F(t),\\
 F(t)=\Id_4+\order(t^{-1}).
 \end{gathered}
 \label{eq:sech_uv_factorization}
\end{equation}
The rotations $\mathsf U_0$ and $\mathsf U_{\rm BS}$ preserve $\mathcal A$, so
\begin{equation}
 \begin{aligned}
 2A_f(\ell,t)
 &=\mathcal A\bigl(\ell\bm e_q^\transpose W(\ell)F(t)^{-1}\bigr),\\
 \lim_{t\to\infty}2A_f(\ell,t)
 &=\mathcal A\bigl(\ell\bm e_q^\transpose W(\ell)\bigr).
 \end{aligned}
 \label{eq:sech_inner_limit}
\end{equation}
The rows are nonzero because $W$ is invertible. Equation~\eqref{eq:sech_late_functional} implies
\begin{equation}
 \begin{aligned}
 L&=\lim_{\ell\to0^+}\ell\bm e_q^\transpose W(\ell)\\
 &=w_0(x)W(x)\neq0,\qquad x>0.
 \end{aligned}
 \label{eq:sech_constant_row}
\end{equation}
The product $w_0(x)W(x)$ is independent of $x$. Using the ultraviolet factorization,
\[
 w_0(t)=LF(t)^{-1}\mathsf U_{\rm BS}(t)^{-1}\mathsf U_0(t)^{-1},
\]
we obtain $\mathcal A(w_0(t))\to\mathcal A(L)$. Equation~\eqref{eq:sech_regular_amplitude} now proves \cref{eq:sech_law} with the specified order of limits.

For the finite-scale estimate, put
\begin{equation}
 \delta=\frac32-\operatorname{Re}\sqrt{\frac94-\mathcal M^2}>0,
 \label{eq:sech_decay_exponent}
\end{equation}
using the principal square root. For any $0<\gamma<\delta$, set $\tau_\gamma=3-2\gamma>0$ and $d_\gamma=\mathcal M^2-3\gamma+\gamma^2>0$. In the stable coordinates
\[
 v=(z_2,\ z_3-rz_2/\mathcal M^2,\ z_4+3rz_2/\mathcal M^2)^\transpose,
\]
the constant generator is $A_s=\diag(-3,A)$, with $A=\left(\begin{smallmatrix}0&1\\-\mathcal M^2&-3\end{smallmatrix}\right)$. A positive Lyapunov matrix is
\[
 \begin{gathered}
 P_\gamma=\diag\!\left(\frac1{2(3-\gamma)},\widehat P_\gamma\right),\\
 \widehat P_\gamma=\frac1{2\tau_\gamma d_\gamma}
 \begin{pmatrix}
 \mathcal M^4+d_\gamma+(\gamma-3)^2&\mathcal M^2\gamma-\gamma+3\\
 \mathcal M^2\gamma-\gamma+3&d_\gamma+\gamma^2+1
 \end{pmatrix}.
 \end{gathered}
\]
The determinant of $\widehat P_\gamma$ is $[(\mathcal M^2+1)^2+\tau_\gamma^2]/(4\tau_\gamma^2d_\gamma)>0$, and
\[
 (A_s+\gamma\Id_3)^\transpose P_\gamma
 +P_\gamma(A_s+\gamma\Id_3)=-\Id_3.
\]
Since the full solution is bounded, Young's inequality absorbs the $\e^{-2s_0}$ perturbation in the evolution of $E=v^\transpose P_\gamma v$ and yields
\[
 E'\leq-2\gamma E+C\e^{-4s_0},\qquad
 \|v(s_0)\|\leq C'\e^{-\gamma s_0}.
\]
Since $\lambda_0K_0=0$ and $z$ is bounded, the component along the zero eigenspace satisfies
\[
 \frac{\dd}{\dd s_0}(\lambda_0z)
 =-\e^{-2s_0}\lambda_0K_2z
 =\order(\e^{-2s_0}).
\]
With $\gamma<\delta\leq3/2$, these estimates imply $\ell\bm e_q^\transpose W(\ell)=L+\order(\ell^\gamma)$, including $\mathcal M^2=9/4$. The ultraviolet estimate for $F^{-1}$ and the local Lipschitz regularity of $\mathcal A$ at $L\neq0$ then yield
\begin{equation}
 \left|2A_f(\ell,t)-\operatorname{sech}\!\left(\frac{\pi|r|}{2}\right)\right|
 \leq C_1t^{-1}+C_2\ell^\gamma
 \label{eq:sech_finite_scale_bound}
\end{equation}
for every $0<\ell\leq\ell_0$ and $t\geq t_0$. At fixed $r,m,\gamma$, the constants $C_1,C_2\geq0$ and thresholds $\ell_0,t_0>0$ are independent of $\ell,t$. 

The estimate follows from
\[
 \begin{aligned}
 \|L_\ell F(t)^{-1}-L\|
 &\leq\|L_\ell-L\|\,\|F(t)^{-1}\|\\
 &\quad+\|L\|\,\|F(t)^{-1}-\Id_4\|,\\
 L_\ell&=\ell\bm e_q^\transpose W(\ell).
 \end{aligned}
\]
For small positive $\mathcal M^2$, $\delta=\mathcal M^2/3+\order(\mathcal M^4)$, explaining the slower convergence of the modulation amplitude for light entropy modes.

\subsection{Normalization and phase of the power-spectrum modulation}
\label{app:feature_error}

Let $w=\bm e_q^\transpose\mathsf S(\ell,t)=(\bm\alpha^\transpose,\bm\beta^\transpose)$, with $\ell=x_{\rm late}$ and $t=x_{\rm feat}$. Since the propagator is invertible, $w\neq0$. Write $\sigma_{\rm BD}(t)=\Id_4/2+\delta\sigma(t)$ and $\epsilon_{\rm BD}(t)=\|\delta\sigma(t)\|$. The unperturbed variance satisfies
\[
 \left|V_\zeta-\tfrac12\|w\|^2\right|
 \leq\epsilon_{\rm BD}(t)\|w\|^2,
 \qquad
 V_\zeta\geq[\tfrac12-\epsilon_{\rm BD}(t)]\|w\|^2.
\]
The estimate \eqref{eq:bd_tail_rate_proof} makes the normalization strictly positive for all sufficiently large $t$, independently of $\ell$. Substituting $\sigma_{\rm BD}(t)=\Id_4/2+\delta\sigma(t)$ into \cref{eq:feature_exact} then bounds the error in \cref{eq:feature_signal} by
\[
 \frac{C(|g|+g^2)}{t},
\]
uniformly for $\ell>0$ and real $g$ at fixed model parameters. On a prescribed interval $|g|\leq G$, this is bounded by $C_G|g|/t$.

At $\bm\alpha=0$, the exact response to the impulsive interaction vanishes because $\alpha_p=0$. Taking $f=0$ and $\vartheta=0$ extends \cref{eq:feature_signal} to this case. On an interval where the leading complex curvature response is bounded away from zero, its continuous phase has the form $\vartheta=\pm t+\vartheta_{\rm slow}+\order(t^{-1})$, where $\vartheta_{\rm slow}$ varies logarithmically. The free rotation fixes the sign, and every continuous phase branch gives the same trigonometric signal. For fixed $r\neq0$ and sufficiently small $\ell$, $2A_f^\infty(\ell)<1$ by \cref{thm:sech_modulation}. The leading envelope $1/2+A_f^\infty(\ell)\cos(r\ln t+\psi_\ell)$ is therefore bounded below by a positive constant.

\FloatBarrier
\renewcommand{\bibsection}{\section*{References}}
\AddToHook{env/thebibliography/begin}{\interlinepenalty=10000\relax}
\bibliography{references}

\end{document}